\documentclass[twocolumn,trackchanges]{aastex701}
\usepackage[horizontal=false,skipempty=true]{credits}
\usepackage{lipsum}
\usepackage{amsmath}
\usepackage{fontenc}

\begin{document}

\title{Precision Galaxy Cluster Luminosity Functions:

Unveiling a Persistent Faint-End Upturn across Hercules}

\correspondingauthor{Anthony M. Englert}
\email{astroenglert@Gmail.com}

\author[orcid=0000-0003-2314-5336]{Anthony M. Englert}
\affiliation{Department of Physics, Brown University, 182 Hope Street, Box 1843, Providence, RI 02912, USA}
\affiliation{Department of Physics and Astronomy, University of California, Davis, Davis CA, USA}
\email[hide]{astroenglert@Gmail.com}

\author[orcid=0000-0003-0751-7312]{Ian Dell'Antonio}
\affiliation{Department of Physics, Brown University, 182 Hope Street, Box 1843, Providence, RI 02912, USA}
\email[hide]{ian_dellantonio@brown.edu}

\author[orcid=0000-0003-2416-1557]{Douglas Clowe}
\affiliation{Department of Physics and Astronomy, Ohio University, 1 Ohio University, Athens, OH 45701, USA}
\email[hide]{clowe@ohio.edu}

\author[orcid=0000-0003-0936-7223]{Zacharias Escalante}
\affiliation{Department of Physics, Brown University, 182 Hope Street, Box 1843, Providence, RI 02912, USA}
\email[hide]{zacharias_escalante@brown.edu}

\author[orcid=0000-0001-5422-1958]{Shenming Fu}
\affiliation{NSF-DOE Vera C. Rubin Observatory / SLAC National Accelerator Laboratory, 2575 Sand Hill Road, Menlo Park, CA 94025, USA}
\affiliation{Kavli Institute for Particle Astrophysics and Cosmology, Stanford University, Stanford, CA 94305, USA}
\email[hide]{shenming.fu.astro@gmail.com}

\author[orcid=0009-0003-9547-0952]{Eric Habjan}
\affiliation{Department of Physics, Northeastern University, 110 Forsyth St, Boston, MA 02115}
\email[hide]{erichabjan@gmail.com}

\author[orcid=0000-0003-4774-4288]{Soren Helhoski}
\affiliation{Department of Physics, Brown University, 182 Hope Street, Box 1843, Providence, RI 02912, USA}
\email[hide]{soren_helhoski@brown.edu}

\author[orcid=0000-0002-9883-7460]{Jacqueline McCleary}
\affiliation{Department of Physics, Northeastern University, 110 Forsyth St, Boston, MA 02115}
\email[hide]{j.mccleary@northeastern.edu}

\author[orcid=0000-0001-7847-0393]{Mireia Montes}
\affiliation{Institute of Space Sciences (ICE, CSIC), Campus UAB, Carrer de Can Magrans, s/n, 08193 Barcelona, Spain.}
\email[hide]{mireia.montes.quiles@gmail.com}

\author[orcid=0000-0003-3397-6838]{Jessica Nelson}
\affiliation{Department of Physics, Brown University, 182 Hope Street, Box 1843, Providence, RI 02912, USA}
\email[hide]{jessica_n_nelson@brown.edu}

\author[orcid=0000-0002-9365-7989]{Marc Postman}
\affiliation{Space Telescope Science Institute, 3700 San Martin Drive, Baltimore, MD 21218, USA}
\email[hide]{postman@stsci.edu}

\author[orcid=0000-0002-9254-144X]{Jubee Sohn}
\affiliation{Astronomy Program, Department of Physics and Astronomy, Seoul National University, 1 Gwanak-ro, Gwanak-gu, Seoul 08826, Republic of Korea}
\affiliation{SNU Astronomy Research Center, Seoul National University, 1 Gwanak-ro, Gwanak-gu, Seoul 08826, Republic of Korea}
\email[hide]{jbsohn@astro.snu.ac.kr}

\author[0000-0002-3722-322X]{Lillian E. Wright}
\email[hide]{lewright@snu.ac.kr}
\affiliation{Astronomy Program, Department of Physics and Astronomy, Seoul National University, 1 Gwanak-ro, Gwanak-gu, Seoul 08826, Republic of Korea}


\begin{abstract}

The next generation of wide-area surveys will provide new opportunities to infer the luminosity function of galaxy clusters from broadband data alone. In this work, we develop a formalism for inferring the cluster luminosity function and discuss the key systematics that must be modeled for precision science. We show that variations in the depth, driven by systematics such as the pointing strategy and physical phenomena such as the intracluster light, must be corrected for to carry out an accurate background subtraction. This formalism is applied to deep observations of the Hercules Supercluster, revealing a persistent faint-end upturn in the red galaxies ($\alpha_f = -1.84^{+0.20}_{-0.21}$) and tentative evidence of a faint-end upturn in the blue galaxies ($\alpha_f = -1.91^{+0.15}_{-0.16}$). This is consistent with a rich population of red and blue dwarf galaxies which have built up in the outskirts of each cluster in the complex.


\end{abstract}

\keywords{\uat{Luminosity function}{942} --- \uat{Galaxy clusters}{584} --- \uat{Superclusters}{1657} --- \uat{Wide-field telescopes}{1800}}



\section{Introduction} \label{sec:intro}

Galaxy clusters are complex, multi-component objects consisting of a host dark matter halo, an intracluster medium, and a population of galaxies \citep{kravtsov_formation_2012}. Each of these components has grown hierarchically through a mixture of accretion from the field and major mergers \citep[e.g.][]{2025ApJ...989L...2E,watson_deep_2026}, producing tight scaling relations between observables \citep{mantz_weighing_2016,mulroy_locuss_2019}. 
This leads to the formation of a unique, and diverse, population of galaxies across the cluster.

This includes a rich population of quiescent galaxies on the red-sequence (RS) and a less abundant population of star-forming galaxies which lie on the blue-cloud (BC) in a color-magnitude diagram (CMD). 
Several phenomena, such as ram-pressure stripping and galaxy-galaxy mergers, tend to quench star-formation in BC galaxies as they approach the center of the cluster, pushing them vertically in a CMD onto the red-sequence \citep{kodama_down-sizing_2004,de_lucia_build-up_2007,valentinuzzi_red-sequence_2011}. 
This produces well-defined gradients in the star-formation rate and blue-galaxy fraction as a function of intracluster radius \citep{balogh_origin_2000,lagana_star-formation_2018}. Consistent with this paradigm, quantities such as the blue-galaxy fraction scale with respect to the local density \citep{valentinuzzi_red-sequence_2011,moretti_galaxy_2015}.

The next step in hierarchical structure formation, galaxy superclusters, provide a natural laboratory for studying the impact of local density on the galaxy population of clusters.
Superclusters form at the intersection of multiple filaments in the cosmic web, but have yet to fully virialize; as a result there can be large variations in the local galaxy density across a given complex \citep{einasto_galaxy_2025}.
Several studies have exploited this and confirmed that observables such as the blue-fraction, the faint-end slope, and giant-to-dwarf ratio scale with local density in these environments as well \citep{mercurio_shapley_2006,merluzzi_access_2010,hatamkhani_k_2024}. 

A fundamental quantity used to describe the population of galaxies in a cluster is its luminosity function. The luminosity function of galaxies on the BC is well-described by a single Schechter \citep{schechter_analytic_1976} function whilst galaxies on the RS are better described by a Schechter function plus an upturn which grows at $M_r \sim -18$ \citep{moretti_galaxy_2015,lan_galaxy_2016}. There is a rich, and somewhat controversial \citep[e.g.][]{boue_optical_2008,agulli_deep_2016}, history of measuring the luminosity function with spectroscopic methods, which directly confirm cluster membership, and broadband methods, which use a statistical background correction. 

The tension between these methods is driven by the fundamental limitation of each approach. Spectroscopic surveys are limited by their depth; for example, at low-redshifts $z\lesssim0.1$, spectroscopic completeness rapidly shrinks beyond $m_r \sim 20$ as background galaxies begin to outnumber the cluster members 10:1 \citep{sohn_velocity_2017}. Broadband surveys are complete to significantly fainter magnitudes ($m_r \sim 23-25$, Sec. \ref{sec:ssi}), but require accurately correcting for the background population which eventually grows to outnumber cluster members 100:1; this becomes particularly challenging as cosmic-variance also drives deviations in the mean source density from field-to-field \citep{somerville_cosmic_2004,moster_cosmic_2011}.

The Vera C. Rubin Observatory's Legacy Survey of Space \& Time (LSST) will, over the next decade, provide deep broadband data covering all galaxy clusters in the southern sky. Through the added volume, Rubin science will be \emph{systematics-limited} rather than \emph{volume-limited}. Therefore, to carry out science with all of the clusters Rubin will observe, we must ask, ``What is needed to accurately estimate the cluster luminosity function from broadband data?''.

In this paper, we do exactly that using Rubin precursor observations of the Hercules Supercluster introduced in \citet[][henceforth LVIII]{LVIII}. We will outline a formalism for inferring cluster luminosity functions and will address the systematics which impact its inference at the percent-level. After this, we apply the formalism to study the LF and galaxy population across the Hercules Supercluster.

The remainder of this work is structured as follows. In Sec. \ref{sec:data}, we review the observations of the Hercules Supercluster and discuss how to extract the RS and BC from the data. Next, in Sec. \ref{sec:plf}, we introduce the formalism for inferring the cluster LF and outline the key systematics that become relevant at the percent-level. Sec. \ref{sec:sys} explicitly computes each systematic using our dataset, and, in Sec. \ref{sec:herc}, we apply this formalism to study the galaxy population across Hercules.

Throughout, we assume a concordance flat-$\Lambda$CDM cosmology ($h = 0.7$, $\Omega_m$ = 0.3) and assume that structures in Hercules are located at $z=0.04$. This produces a distance scale of $\sim 0.79 \text{ kpc} \text{ arcsec}^{-1}$ at Hercules and a distance-modulus of $m - M \simeq 36.2$. 

\section{Observations} \label{sec:data}

\begin{deluxetable*}{c|c|c|c|c|c|c|c}[t]
    \centering
    \tablehead{
    \colhead{Field} & \colhead{RA (deg)} & \colhead{DEC (deg)}& \colhead{\emph{u}} & \colhead{\emph{g}} & \colhead{\emph{r}} & \colhead{\emph{i}} & \colhead{\emph{z}}
    }
    \startdata
    1 & 241.75144 & 16.06458 & 5100 & 2114 & 4088 & 3310 & 1724 \\
    2 & 241.31246 & 17.74852 & 5100 & 2135 & 4086 & 3310 & 2026 \\
    3 & 239.92792 & 16.62 & 5100 & 2034 & 4112 & 3310 & 2080 \\
    4 & 240.54984 & 15.91987 & 5100 & 2300 & 4200 & 3400 & 2300 \\
    \enddata
    \caption{Table of pointings and exposure times (in seconds) for the Hercules Supercluster (Fig. \ref{fig:hercules_pointing}). Observations at pointing \#4 were originally conducted by the LoVoCCS Collaboration \citep{LVI}; the proposals included in this work are provided in Table \ref{tab:props}.}
    \label{tab:point}
\end{deluxetable*}

Observations of Abell 2147, the second most-massive member of the Hercules Supercluster, were initially collected by the Local Volume Complete Cluster Survey (LoVoCCS) Collaboration\footnote{\url{https://sites.google.com/brown.edu/lovoccs/about}} \citep{LVI}. We collected additional observations which cover the $\sim 16 \text{ deg}^2$ core of the complex which includes Abell 2147, Abell 2151, Abell 2152, and Monteiro-Oliveira et al.'s ``Clump A'' and ``Clump B'' \citep[][henceforth MO]{monteiro-oliveira_unveiling_2022}. We begin this analysis from two datasets produced by \texttt{lovoccs\_pipe}\footnote{\url{https://github.com/astroenglert/lovoccs_pipe/}} \citep{LVIII}, the sky-corrected coadds (\texttt{deepCoadd\_skycorr}) and the de-reddened, zero-point corrected catalogs (\texttt{Object Catalogs}).

\begin{figure}
    \centering
    \includegraphics[width=0.98\linewidth]{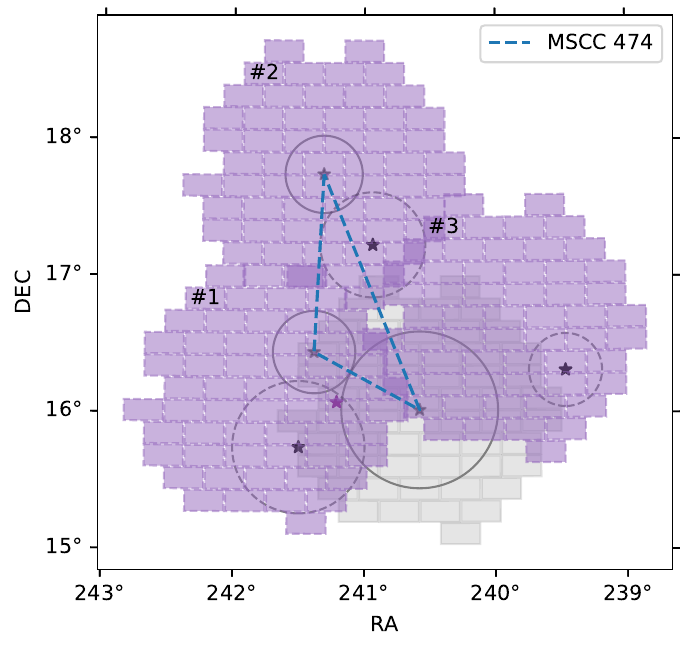}
    \caption{A sketch of the Hercules Supercluster (MSCC 474 \citealt{chow-martinez_two_2014}) with Abell clusters starred; the circles extend to their respective $r_{200}$ \citep{monteiro-oliveira_unveiling_2022}. The numbered magenta regions are observations from our follow-up program, NOIRLab 2025A-632499, the gray region is the original pointing from the LoVoCCS collaboration.}
    \label{fig:hercules_pointing}
\end{figure}

\subsection{Building a Photometric Catalog} \label{sec:photomcat}

The initial catalog produced by \texttt{lovoccs\_pipe} is optimized for weak gravitational lensing, which requires precision photometry and shape measurements for sources a few arcseconds in size; this comes at the cost of accurate photometry for large galaxies on the order of several \emph{arcminutes} in size. There are two issues that must be solved to recover accurate bright-object photometry: first, flux in the wings of bright galaxies is lost to the background model \citep{watkins_strategies_2024,2025ApJ...989L...2E,kang_forecasting_2026,golini_how_2026} and second, those bright galaxies are typically shredded into non-physical sources.


To mitigate these problems, we build an additional catalog optimized for the photometry of bright objects using Source Extractor \citep[SExtractor][]{1996A&AS..117..393B}. We pass SExtractor the sky-corrected coadds and variances, then set $\texttt{DETECT\_MINAREA} = 10^3$ and $\texttt{DETECT\_THRESH} = 5$ before detecting sources in the $r$-band and carrying out forced photometry on the four remaining bands ($ugiz$). The position angle (\texttt{THETA\_IMAGE}) and semi-major/semi-minor axes (\texttt{A\_IMAGE} \& \texttt{B\_IMAGE}) are used to add ellipses to the original masks from LVIII, which are then applied to the original catalog from \texttt{lovoccs\_pipe}. This solves both problems as the sky-corrected coadd restores the flux removed from large galaxies \citep{aihara_second_2019} and the elliptical masks will cover regions particularly susceptible to shredding.


The sky-corrected coadd has an identical input visit list and weights, with the primary difference being the partially-restored low-surface brightness features. Therefore, we correct the bright-object photometry using the zero-point derived in LVIII and use the Planck 2013 extinction maps to de-redden the result \citep{planck_collaboration_planck_2014}. A small fraction of objects, which \emph{have not been shredded}, are detected in both the LVIII and the SExtractor catalog; we use these to compare the photometry and find that SExtractor's \texttt{FLUX\_AUTO} is consistent with the \texttt{cmodel} magnitudes \citep{abazajian_second_2004}. Thus, we build a joint ``photometric catalog'' by combining the bright and faint object catalogs using the \texttt{FLUX\_AUTO} and \texttt{cmodel} magnitudes respectively.

\subsection{Isolating the Red-Sequence} \label{sec:rs}

Quiescent red-galaxies exhibit well-defined gradients in their age, metallicity, and luminosity, which manifests itself as a linear feature in a CMD; it is easy to detect by-eye in photometric data, particularly for rich clusters \citep[e.g.][]{valentinuzzi_red-sequence_2011}. Techniques for robustly detecting this feature without a priori knowledge adopt one of three approaches:

\begin{enumerate}
    \item Binning the CMD and fitting a linear-feature to bins with enough galaxies \citep{LVI,LVII}.
    \item Cutting the CMD to a region where the feature is particularly dense, then running a least-squares fit \citep{hashimoto_dwarf_2018,hashimoto_dwarf_2022}.
    \item Generating a synthetic cluster by statistically ``subtracting'' galaxies from the CMD, then running a least-squares fit \citep{kodama_reconstructing_2001,pimbblet_campanasaat_2002,valentinuzzi_red-sequence_2011}.
\end{enumerate}

Inspired by the latter of these methods, we generate synthetic clusters and combine them with a linear fitting algorithm which is robust in the presence of outliers. The starting point for this is conducting the statistical subtraction of galaxies from the CMD; it is helpful to think of this process as generating a ``Monte-Carlo Cluster'' (MCCluster). Given the number density of galaxies in the field ($n_f$) and in the cluster ($n_c$), the probability that a point in the CMD is a field galaxy can be estimated

\begin{equation}\label{equ:mccluster}
    p_f(c,m) = \frac{n_f(c,m)}{n_f(c,m) + n_c(c,m)}.
\end{equation}

We opt to use $c=g-r$ and $m=m_r$ for this due to their negligible $K$-correction at $z\sim0.04$ ($\lesssim 50\text{ mmag}$). 
We compute each density by defining field galaxies as those which are $>1.5\text{ Mpc}$ from the known members (A2147, A2151, A2152, Clump A, and Clump B) of Hercules and ``field + cluster'' galaxies ($n_f(c,m) + n_c(c,m)$) as those within $<1.5\text{ Mpc}$ of each member; these counts are then normalized by the un-masked area in each region to estimate their number density.
Rather than binning the CMD, for each ``field + cluster'' galaxy, we select all points within a box of dimensions $0.1\times0.5$ in $(g-r,m_r)$ space and used Equation \ref{equ:mccluster} to compute a per-galaxy probability from the corresponding densities.
To generate an MCCluster, we generate a random number, $x_i$, for each ``field + cluster'' galaxy and classify it as a member if $p_f(c_i,m_i) < x_i$.

Even after generating an MCCluster, the CMD is polluted by outliers and the BC, so a linear fitting algorithm which is robust to outliers is necessary; we opt to use Random Sample Consensus (RANSAC) for this purpose \citep{FISCHLER1987726}. First, an MCCluster is culled to all sources within $<0.5\text{ Mpc}$ of each known member to increase the density of RS galaxies and a set of broad cuts are applied to isolate the RS+BC: $0 < g-r < 1$ and $13 < m_r < 19$. For each iteration of the RANSAC, we define outliers as points with $| \Delta( g-r) | > 0.1$ from a candidate linear-model; this is repeated for 100 iterations per MCCluster. Finally, once a sample of ``inliers'' is produced by the RANSAC, we run a least-squares fit.

\begin{figure}
    \centering
    \includegraphics[width=\linewidth]{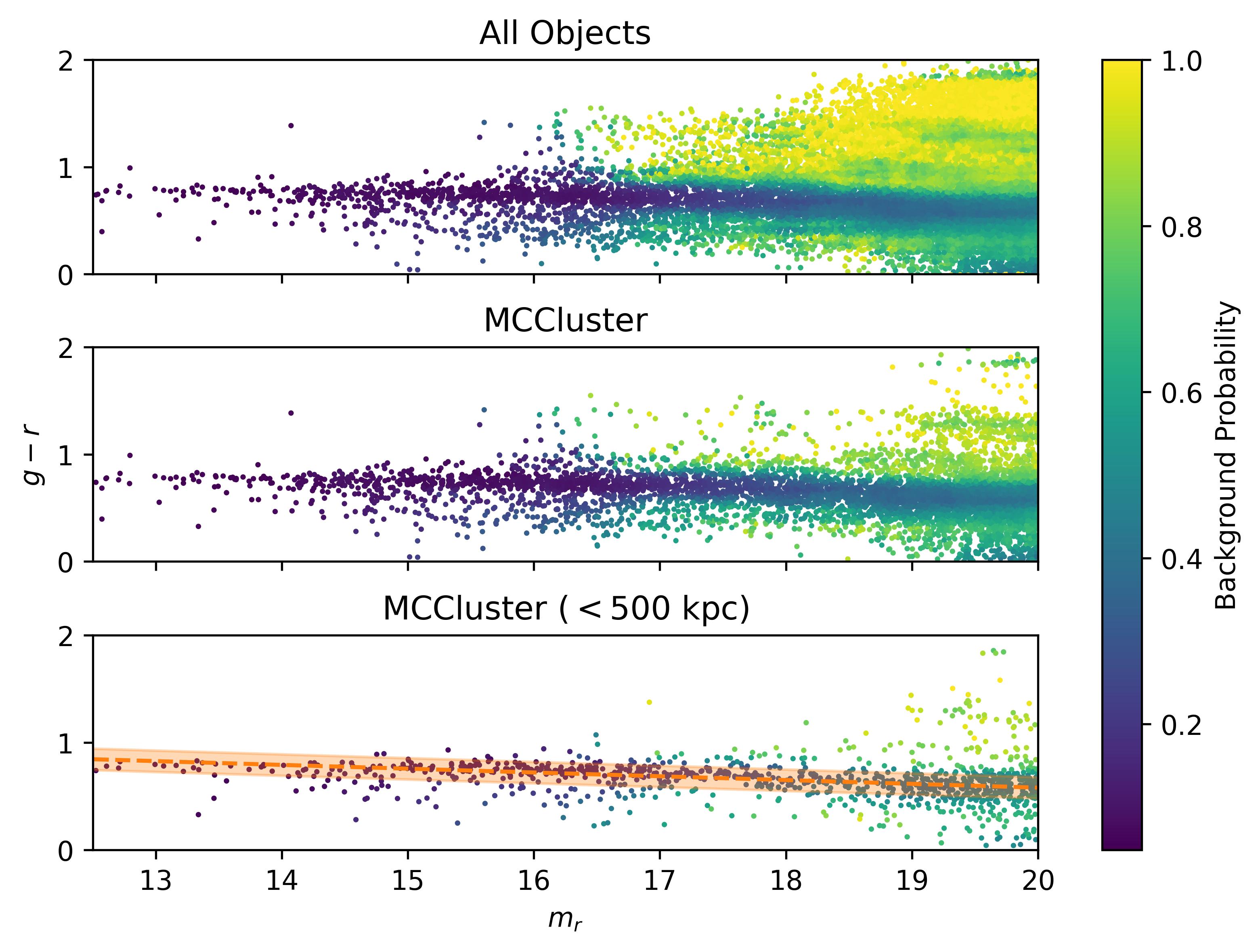}
    \caption{The process of building a ``Monte-Carlo Cluster'' (MCCluster). \emph{Upper:} We start by computing the probability that a given object is in the field. \emph{Middle:} A uniform random variable is generated for each point and used to generate a synthetic cluster. \emph{Lower:} We cull to the inner $500\text{ kpc}$ and use a RANSAC to extract the red-sequence.}
    \label{fig:mccluster}
\end{figure}

We generate 500 MCClusters and apply the RANSAC to each one, the resulting slope and intercepts are then averaged to produce a final model for the RS; the full procedure, from computing the probabilities to extracting the RS, is shown in Fig. \ref{fig:mccluster}. We find that the RS is well-fit by

\begin{equation}
    g-r = (-0.03 \pm 0.01) \times (m_r - 20) + (0.62 \pm 0.04).
\end{equation}

\begin{figure}
    \centering
    \includegraphics[width=\linewidth]{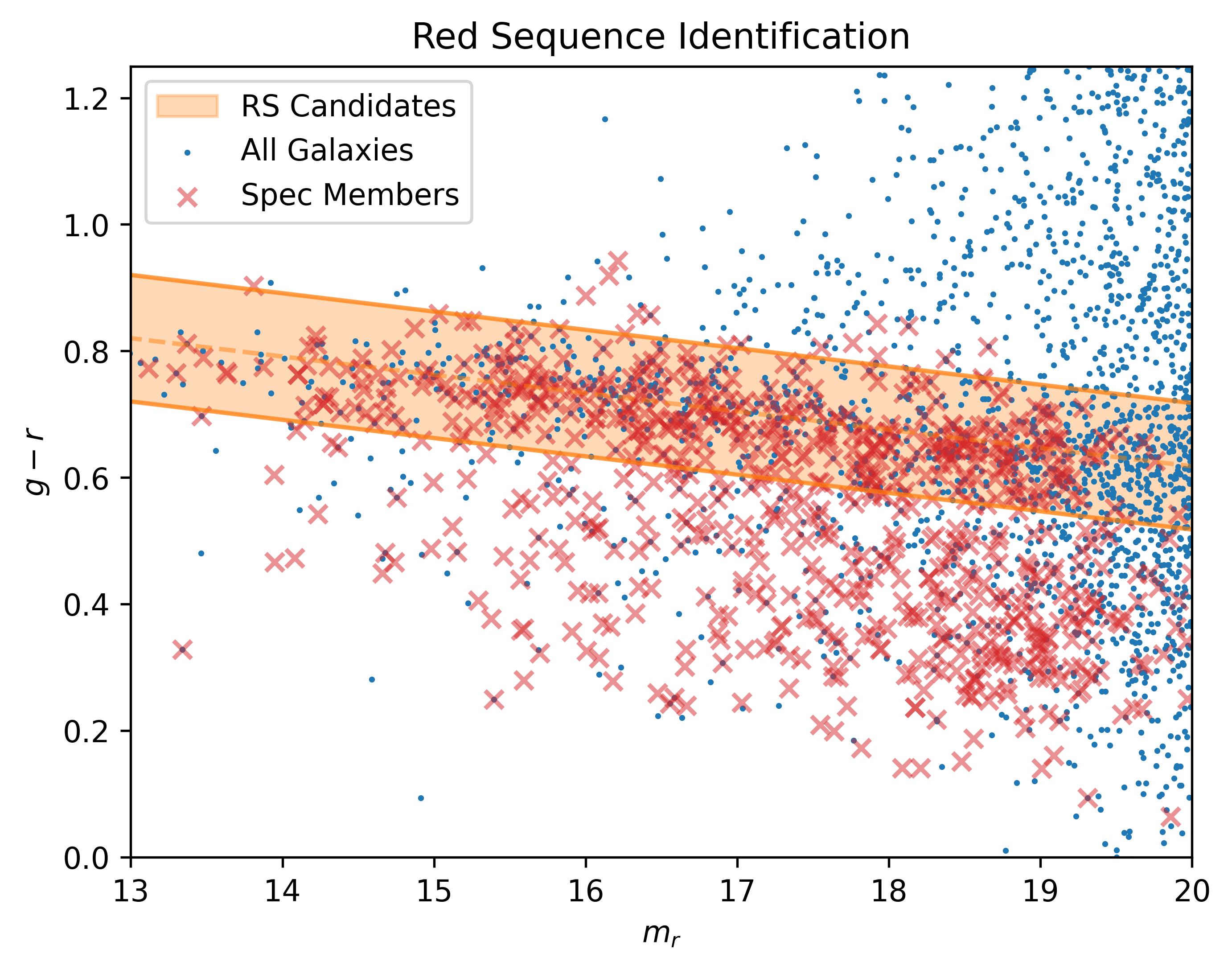}
    \caption{The extracted red-sequence compared to spectroscopically confirmed cluster members. Notice that there are few cluster members \emph{redder than the red-sequence}, which will be used as a null-test for our formalism (Sec. \ref{sec:null}). Note that there are no cluster members bluer than $g-r = 0$.}
    \label{fig:rsspec}
\end{figure}

We confirm the accuracy of this approach by matching the photometric catalog to archival spectra from the Dark Energy Spectroscopic Instrument \citep{desi_collaboration_data_2026} and the Sloan Digital Sky Survey \citep[][Fig. \ref{fig:rsspec}]{alam_eleventh_2015}, which confirms that the procedure isolates the RS. Henceforth, we define RS galaxies as those within $| \Delta( g - r) | < 0.1$ from the red-sequence, BC galaxies as those which are $0.1$-magnitudes \emph{bluer} than the RS but with $g - r > 0$, and ALL galaxies as those which are either in the RS or BC.

This procedure is built to be scalable so that it can be applied to a large sample of clusters, such as those assembled by the LoVoCCS Collaboration. In principle, there is additional information from the three remaining bands ($uiz$) which can be used to produce an improved model in a higher-dimensional CMD. In practice, we found that this sacrificed completeness in favor of purity and opted to use a single color to keep the completeness of cluster members above $90\%$. We experimented using the photometric redshifts from LVIII, but ran into similar issues with the purity and completeness of the resulting sample; due to this and the risk of introducing non-trivial color-dependent selection biases, we do not use photometric redshifts in this work.

\subsection{Distribution of Red and Blue Galaxies} \label{sec:dist}

Next, we turn to the problem of reconstructing the distribution of galaxies across the supercluster. To avoid the effects of incompleteness (Sec. \ref{sec:ssi}), we select bright galaxies with $m_r < 20$ and a signal-to-noise ratio $S/N > 10$, then isolate either the BC or RS as outlined above. 
We reconstruct the number density of cluster members by building a kernel-density estimate from the catalog

\begin{equation}
    \hat{n}(\theta) = \sum_{i=1}^N K(\left|\theta - \theta_i\right|).
\end{equation}

At each position on sky ($\theta$), the sum is evaluated over all $N$ galaxies in the catalog (in either the RS or BC) and we use a Gaussian kernel ($K$) with a $\text{FWHM} = 150\text{ kpc}$. 
Even after applying color-cuts to isolate the RS and BC, the reconstruction will be offset by some mean-density from field galaxies. We correct for this by using the mean number-density of field galaxies (culled to the appropriate $S/N$ and magnitude) from the previous section.

\begin{figure}
    \centering
    \includegraphics[width=\linewidth]{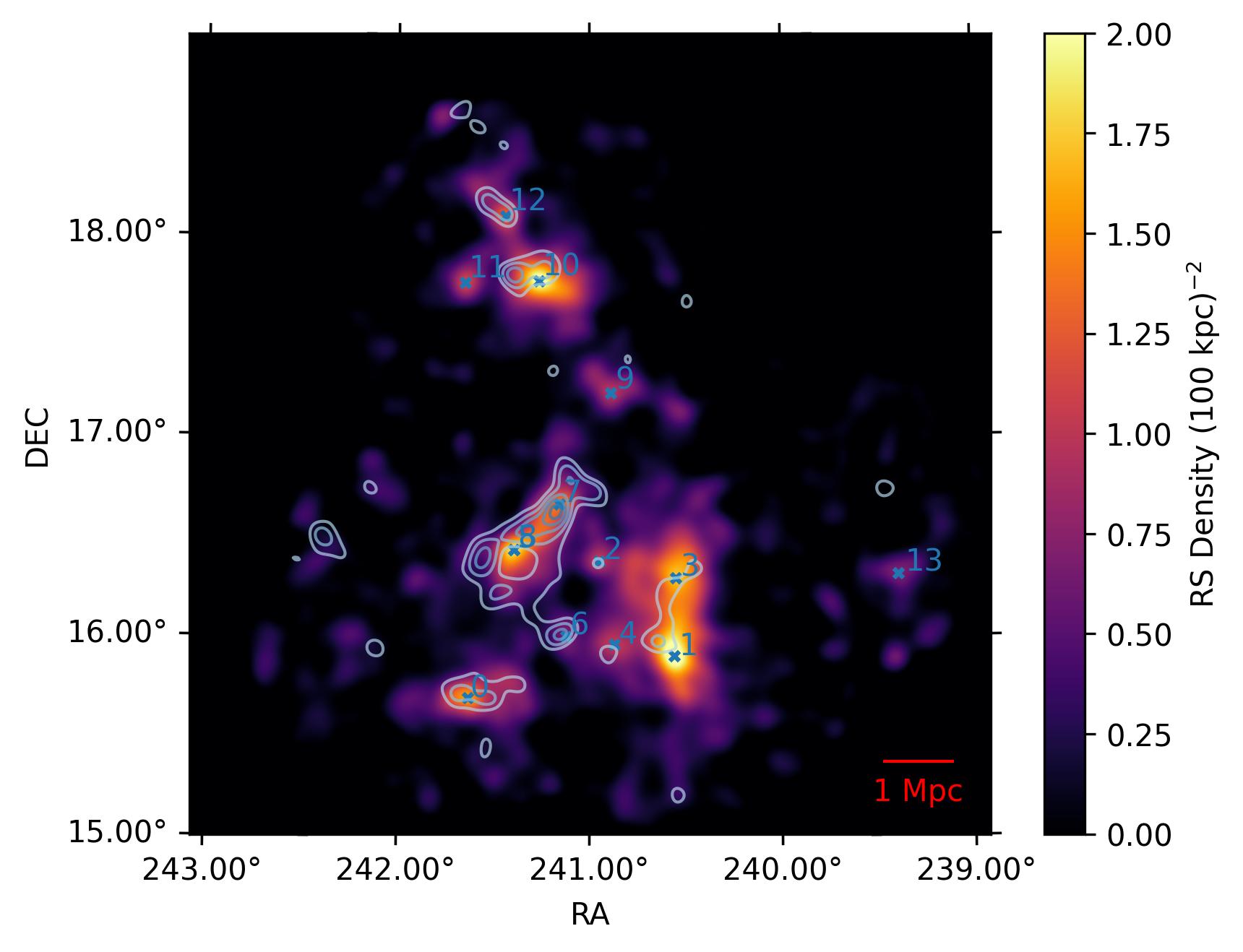}
    \caption{The reconstructed density of RS and BC galaxies across the complex. The contours show the BC density from $0.5 - 1.25~(100\text{ kpc})^{-2}$ and the labeled peaks are shown in Table \ref{tab:rspeaks}.}
    \label{fig:rsdens}
\end{figure}

\begin{deluxetable}{ccccc}
    \tablecaption{Clumps in Hercules \label{tab:lv}}
    \tablehead{
    \colhead{ID} & \colhead{Name} & \colhead{RA [deg]} & \colhead{DEC [deg]} & \colhead{Notes \& Citations} 
    }
    \startdata
    0  & Clump A & 241.63  & 15.68 & Mem (MO) \\
    1  & A2147S & 240.56  & 15.89 & Mem (MO) \\
    2  & A2147E & 240.94  & 16.37 & Mem \\
    3  & A2147N & 240.55  & 16.28 & Mem (MO) \\
    4  & BKG1 & 240.87  & 15.95 & Bkg (LVIII) \\
    5  & BKG2 & 241.39  & 16.42 & Bkg (BL) \\
    6  & BKG3 & 241.12  & 15.99 & Bkg (LVIII) \\
    7  & A2152 & 241.16  & 16.65 & Mem (MO) \\
    8  & A2152S & 241.39  & 16.42 & Mem (MO) \\
    9  & A2151S & 240.89  & 17.21 & Mem (BI) \\
    10  & A2151C & 241.26  & 17.77 & Mem (BI) \\
    11  & A2151E & 241.65  & 17.76 & Mem (BI) \\
    12  & A2151N & 241.44  & 18.09 & Mem (BI)\\
    13  & Clump B & 239.39  & 16.30 & Mem (MO) \\
    \enddata 
    \tablecomments{Clumps detected in Fig. \ref{fig:rsdens}. Three clumps are in the background (Bkg) while the rest are members (Mem) of the supercluster; galaxies within $1.5\text{ Mpc}$ (scaled to $z\sim0.1$) of background structures are masked. Substructures in A2151 were originally discovered by \citet[][BI]{bird_subcluster_1995}, A2152S was recognized as a projection of two nearby clusters by \citet[][BL]{blakeslee_lensing_2001}, while A2147E is new to this work. }
    \digitalasset
\label{tab:rspeaks}
\end{deluxetable}

The reconstructions are rendered in Fig. \ref{fig:rsdens}; we have also constructed a catalog of peaks in the RS map to compare against LVIII and MO (Table \ref{tab:rspeaks}). We recover all previously discovered structures, including the $z\sim 0.1$ background structure identified in LVIII and a new group, A2147E, on the outskirts of A2147N.
Henceforth, all objects within $\sim 14\text{ arcmin}$ of a background cluster ($1.5\text{ Mpc}$ at $z=0.1$ projected on-sky) will be masked; this prunes a significant portion of A2152S, as the foreground and background clusters are separated by $\sim 1\text{ arcmin}$ on-sky.
Interestingly, we see an excess of \emph{blue galaxies} surrounding A2151, A2152, and nearby Clump A; this can be explicitly quantified by measuring the blue-fraction, which will be discussed in Sec. \ref{sec:var}. 

\section{Precision Luminosity Functions} \label{sec:plf}

The problem of inferring the luminosity function of a cluster from broadband data can be summarized as follows. The fundamental observable in a given region on sky $\Omega$, within a range of magnitudes $(m,m+\Delta m)$, is the number of galaxies, which we can normalize by an area $\Omega'$ and the bin-width $\Delta m$ to produce a density proportional to the luminosity function

\begin{equation}\label{eq:dens}
    \hat{\phi}(m|\Omega) = \frac{\hat{N}(m|\Omega)}{\Omega' \times \Delta m}
\end{equation}

When counting the galaxies over a region containing a cluster, the observed density contains background galaxies and cluster members scaled by some function to model their completeness

\begin{equation}
    \hat{\phi}(m|\Omega) = \phi_c(m|\Omega) f_c(m|\Omega) + \hat{\phi}_b(m) f_b(m|\Omega).
\end{equation}

It is helpful to think of the background density, $\hat{\phi}_b(m)$, as a homogeneous random-variable which adds noise to a measurement of the cluster luminosity function, $\phi_c(m|\Omega)$. Note that each of these populations is subject to a different completeness function, which depends on its structural parameters \citep{hashimoto_dwarf_2018,hashimoto_dwarf_2022}; in principle, the completeness can also vary as a function of position given heterogeneous observations or other systematics which can shift the depth.

The number of background sources can be corrected for by measuring the luminosity function in a separate region of sky without a cluster:

\begin{equation}
    \hat{\phi}(m|\Omega_b) = \hat{\phi}_b(m) f_b(m|\Omega_b).
\end{equation}

We can combine these, and scale by the relevant completeness functions, to produce an estimator for the cluster luminosity function

\begin{equation}\label{equ:lf}
    \hat{\phi}_c(m|\Omega) = \frac{1}{f_c(m|\Omega)}\left[ \hat{\phi}(m|\Omega) - \frac{f_b(m|\Omega)}{f_b(m|\Omega_b)} \times \hat{\phi}_b(m|\Omega_b) \right].
\end{equation}

\subsection{Masked and Effective Areas} \label{sec:areas}

Above, we study the number density of sources; however, there are several options for constructing the number density from an observed count as there are multiple areas to choose from. Intuitively, the \emph{un-masked area} ($\Omega_{\text{um}}$) can be motivated as it represents the ``area available to background sources''. This idea can be formalized; the measured number density is

\begin{equation}\label{equ:refme}
    \phi(m|\Omega) \Delta m = \frac{N(m|\Omega)}{\Omega'} = \frac{1}{\Omega'} \int d\Omega~f(\theta)~n_0(m,\theta),
\end{equation}

where $n_0(m,\theta)$ is the true number density of galaxies, $f(\theta)$ is some binary mask, and $\Omega'$ is a placeholder for the area; in the special case of uniformly distributed galaxies, $n_0(m,\theta) = n_0(m)$, this reduces to

\begin{equation}
    \phi(m|\Omega) \Delta m = \frac{\Omega_{\text{um}}}{\Omega'} \times n_0(m).
\end{equation}

Thus motivating the previous choice of $\Omega' = \Omega_{\text{um}}$; this choice is correct for removing background galaxies as they are, on average, distributed homogeneously.

We can also motivate an effective area by considering the special case where $n_0(m,\theta) = \phi_0(m) \times \Sigma(\theta)$; here, Equation \ref{equ:refme} becomes

\begin{equation}
    \phi(m|\Omega) \Delta m = \frac{\int d\Omega~\Sigma(\theta) f(\theta)}{\Omega'} \times \phi_0(m).
\end{equation}

The true density can be recovered by defining an effective area

\begin{equation}\label{equ:effarea}
    \Omega_{\text{eff}} \equiv \Omega \times \frac{\int d\Omega~f(\theta)\Sigma(\theta)}{\int d\Omega~\Sigma(\theta)}.
\end{equation}

To correct for the effective-area, the density should be estimated with $\Omega' = \Omega_{\text{um}}$ in Equation \ref{eq:dens} so that the density of background sources is correct. After subtracting the background population in Equation \ref{equ:lf}, the density can be scaled by $\times \frac{\Omega_{\text{um}}}{\Omega_{\text{eff}}}$ to recover an un-biased estimate of the cluster luminosity function.

\subsection{Lensing} \label{sec:lensing}

Gravitational lensing can produce either an \emph{enhancement} or \emph{decrement} in the density of background galaxies, depending on the log-slope of the population \citep{lan_galaxy_2016,hashimoto_dwarf_2022}. Specifically, the density of background galaxies is scaled by $\mu^{-1}$, whilst the number of objects is scaled by $\mu^{\alpha}$ where

\begin{equation}
    \alpha \equiv 2.5 \frac{d}{dm} \log_{10}\left[ N(<m) \right].
\end{equation}

Thus, a lensing-corrected estimator would be 

\begin{equation}
    \hat{\phi}_c(m|\Omega) = \frac{1}{f_c(m|\Omega)}\left[ \hat{\phi}(m|\Omega) - \frac{f_b(m|\Omega)}{f_b(m|\Omega_b)} \times \hat{\phi}_b(m|\Omega_b) \times \langle \mu^{\alpha - 1} \rangle_{\Omega} \right],
\end{equation}

where $\langle \mu^{\alpha - 1} \rangle_{\Omega}$ is the mean magnification over $\Omega$. In-general, the magnification is small and, to first-order, the strength of this correction is set by $(\alpha - 1) \times \langle \delta\mu\rangle_{\Omega}$, where $\delta\mu = \mu - 1$. Note that, because the strength of this correction depends on how far the log-slope is from the ``lensing-invariant'' slope ($\alpha = 1$), its importance is set by a combination of the cluster's mass, density-profile, and the population of galaxies selected.

\subsection{Fitting} \label{sec:fitting}

Choosing an optimal routine for fitting the LF requires first assessing all sources of error and determining whether they are correlated. The three primary causes are:

\begin{enumerate}
    \item Uncertainty in the completeness functions, the log-slope of background galaxies, and Poisson-like noise in the counts can be modeled with an appropriate choice of either jackknife/bootstrap resampling, producing a shot-noise $\hat{\sigma}_{S}(m)$.
    \item If the areas surveyed are $\lesssim 1~\text{deg}^2$, cosmic-variance ($\hat{\sigma}_{C}(m)$) can dominate the error-budget as variations in the background source density are $\sim 10\%$ \citep{moster_cosmic_2011}.
    \item Errors in the photometry can drive ``leakage'' between magnitude bins, driving correlations that must be modeled with a covariance.
\end{enumerate}

We can avoid the covariance by choosing bins which are significantly wider than the expected photometric scatter (for future Rubin science, a bin-width of $\sim 0.5$ magnitudes places it well-above the expected photometric-scatter $\sim 10 \text{ mmag}$ \citep{ivezic_lsst_2019}). Assuming that this is the case, the variance of the estimator per-magnitude bin can be written as

\begin{equation}
    \hat{V}(m) \equiv \hat{\sigma}_{S}(m)^2 + \hat{\sigma}_{C}(m)^2
\end{equation}

For some model luminosity function $\phi(m|\lambda)$, with parameters $\lambda$, we can sample their posterior by building a log-likelihood and using a Markov chain Monte Carlo (MCMC) algorithm

\begin{equation}
    L = -\frac{N}{2}\ln(2\pi) - \frac{1}{2}\sum_i \ln V(m_i) - \frac{1}{2} \sum_i \frac{(\hat{\phi}(m_i|\Omega) - \phi(m_i|\lambda))^2}{V(m_i)}.
\end{equation}

For the remainder of this work, we use \texttt{emcee} \citep{foreman-mackey_emcee_2013} to explore the parameter space.

\section{Systematics} \label{sec:sys}

In this section, we use data from Hercules to estimate the magnitude of each systematic outlined above and, if necessary, correct for it. For studies of a single object, the error-floor is set by the cosmic-variance. In-principle, it can be estimated from the bottom-up using knowledge of the background galaxies \citep{moster_cosmic_2011}. In-practice, the color-cuts used to select the RS and BC galaxies select non-trivial mixtures of background galaxies from the CMD, making this approach impractical.

For simplicity, we set the error due to cosmic-variance at the $10\%$-level and assume that

\begin{equation}
    \hat{\sigma}_C(m) \simeq 0.1 \times \langle \hat{\phi_b}(m|\Omega_b) \rangle
\end{equation}

This is quantitatively justified as it represents the mean cosmic-variance across pencil-beam surveys of similar areas ($\sim 10^2 - 10^{3} \text{ arcmin}^2$; \citealp{moster_cosmic_2011}).

\subsection{Areas \& Lensing} \label{sec:area_lensing}

\begin{figure}
    \centering
    \includegraphics[width=0.8\linewidth]{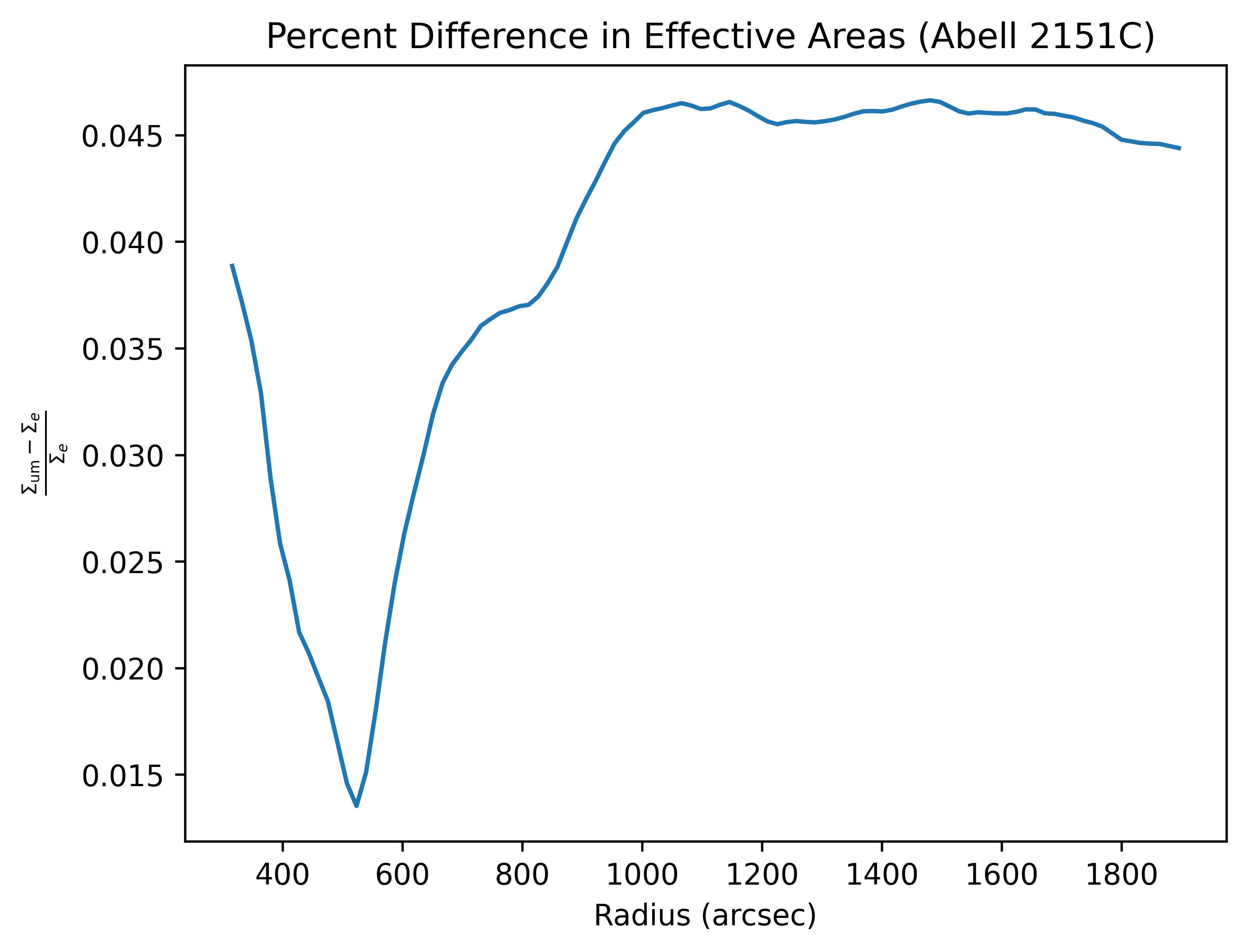}
    \includegraphics[width=0.8\linewidth]{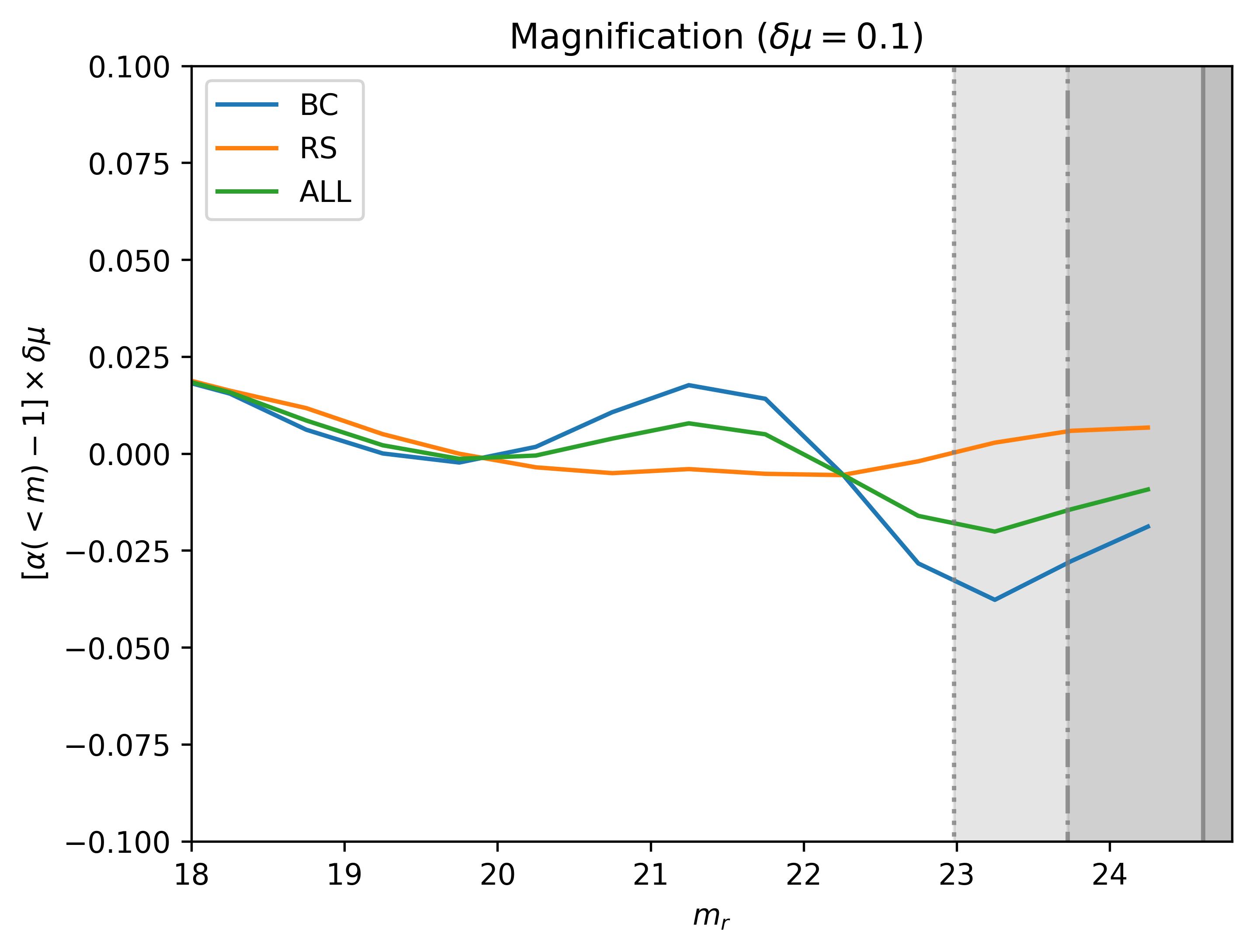}
    \caption{\emph{Upper:} the percent difference between the effective area and un-masked area computed as a function of intracluster radius centered on A2151C. \emph{Lower:} the magnitude of the weak lensing magnification for background galaxies within the RS, BC, and ALL galaxies; the $90\%$, $80\%$, and $50\%$ completeness limits (Sec. \ref{sec:ssi}) are denoted with vertical dotted, dashed, and solid lines respectively. Neither of these exceed the $10\%$ threshold set by cosmic-variance, so we do not apply their corrections for Hercules.}
    \label{fig:lensing_area}
\end{figure}

With artifacts and bright galaxies occupying several percent of the area \citep{LVIII}, it is clear that the counts \emph{should not be normalized by the total area surveyed}. However, it is necessary to consider whether we need to mask using an \emph{effective area} or can use only the \emph{un-masked area}. It is well-motivated that red galaxies trace the dark-matter in a cluster \citep{LVII}, so we let $\Sigma(\theta)$ be proportional to the projected surface-density of a Navarro-Frenk-White profile \citep{navarro_universal_1997,wright_gravitational_2000}. Using Equation \ref{equ:effarea}, we explicitly computed the effective area as a function of intracluster radius using A2151C and compared it to the un-masked area as a function of intra-cluster radius (Fig. \ref{fig:lensing_area}). We find that the impact of this correction is $\lesssim 5\%$ on Hercules, so we consider it negligible.

Similarly, we can use the field galaxies in Hercules to compute the faint-end slope as a function of limiting magnitude for the RS, BC, and ALL galaxies (Fig. \ref{fig:lensing_area}). For a magnification $\delta\mu \simeq 0.1$ (an estimate which is \emph{generous} for low-redshift clusters), we find that the lensing correction is also $\lesssim 5\%$, rendering it negligible for Hercules.

\subsection{Synthetic Source Injection} \label{sec:ssi}

\begin{figure*}
    \centering
    \includegraphics[width=\linewidth]{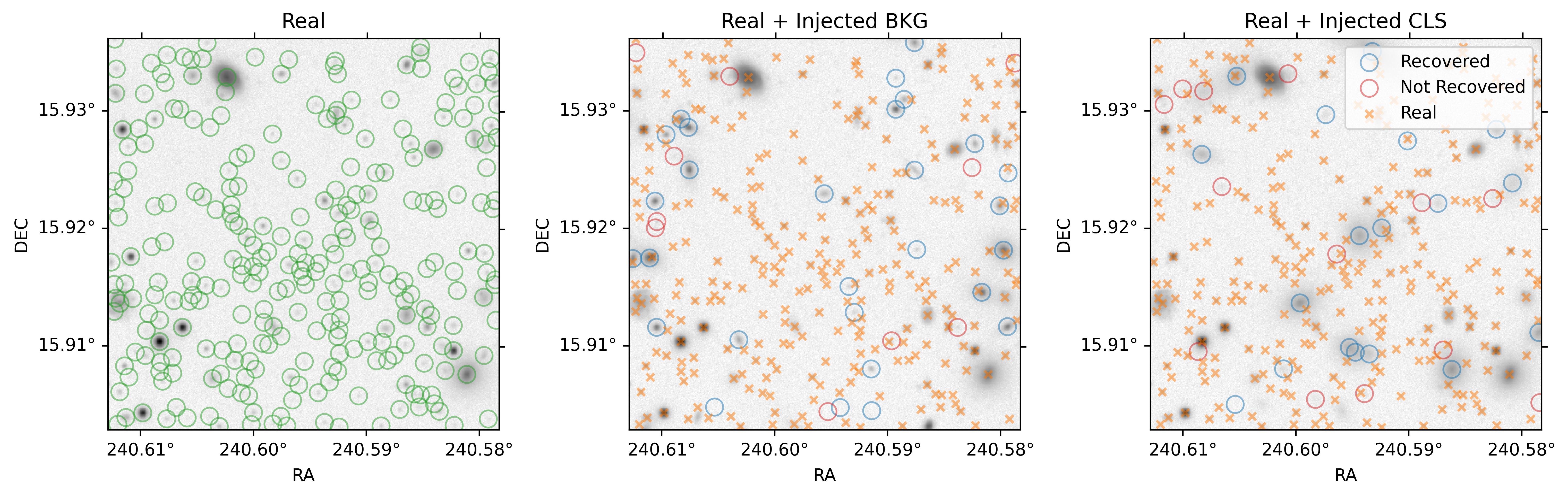}
    \caption{\emph{Left:} A cutout of Hercules with all detected sources circled. \emph{Middle:} The same region but after injecting synthetic background galaxies, which are circled. \emph{Right:} The same region after injecting synthetic cluster members, which are circled.}
    \label{fig:injs}
\end{figure*}

We can model the completeness by injecting synthetic galaxies into the final coadds; we use the \texttt{lsst.source.injection} package to achieve this. An accurate completeness hinges on injecting galaxies whose structural parameters resemble the population being surveyed; therefore, we use the best-fit Sérsic parameters from the Next Generation Fornax Survey \citep{munoz_unveiling_2015,eigenthaler_next_2018} - scaled to match the redshift of Hercules - to mimic cluster galaxies and sample parameters from \citet{shibuya_morphologies_2016} to mimic background galaxies. 

Galaxies are injected into un-masked regions across the $16\text{ deg}^2$ \texttt{deepCoadd} in the $r$-band, our reference-band for detections. These are re-reduced using \texttt{lovoccs\_pipe} and the resulting catalogs are matched to the original $r$-band catalog to prune real objects (Fig. \ref{fig:injs}). Finally, the cleaned catalog is matched to the injection catalog to determine if a source is recovered.

We find that the completeness is nearly a sigmoid function, but has a degree of asymmetry with a nearly linear onset beginning at $m_r\sim 20$. To model this, we found that a linear combination of two common models for the completeness was needed

\begin{equation}
    f(m) = 1 - \left[ \frac{b}{2}(1 + \tanh(Z)) + \frac{1-b}{1 + e^{-Z}} \right]^{\alpha}.
\end{equation}

Here, $Z = \frac{m - m_0}{\sigma}$, $\alpha$ controls the asymmetry, and $b=0.9$. In general, we found that cluster members have a significantly brighter $50\%$ completeness limit, $m_{50}$. This is due to their lower surface brightness, which drives an earlier cutoff in their luminosity function compared to the background galaxies.

\begin{figure}
    \centering
    \vspace{10pt}
    \includegraphics[width=0.4\linewidth]{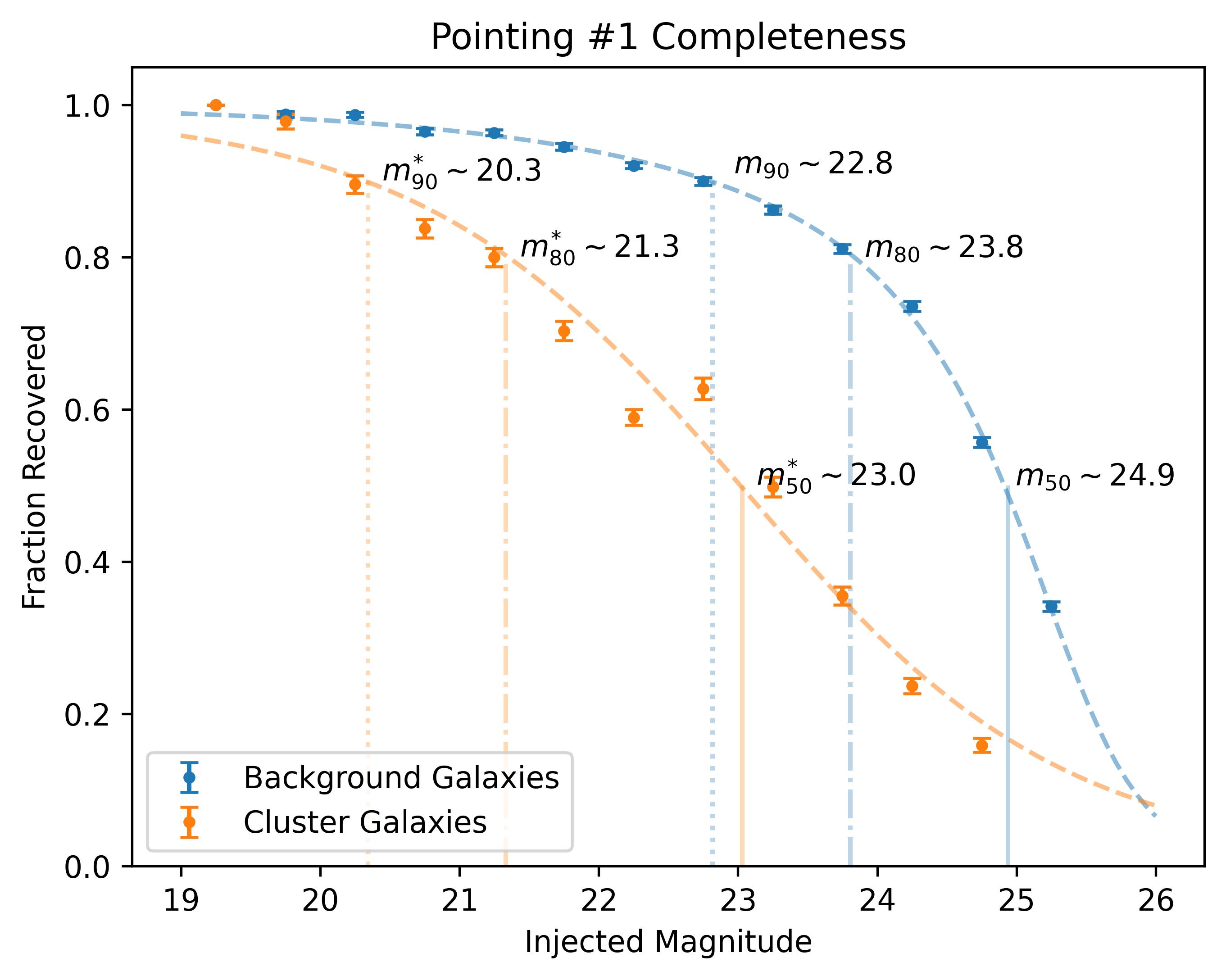}
    \includegraphics[width=0.4\linewidth]{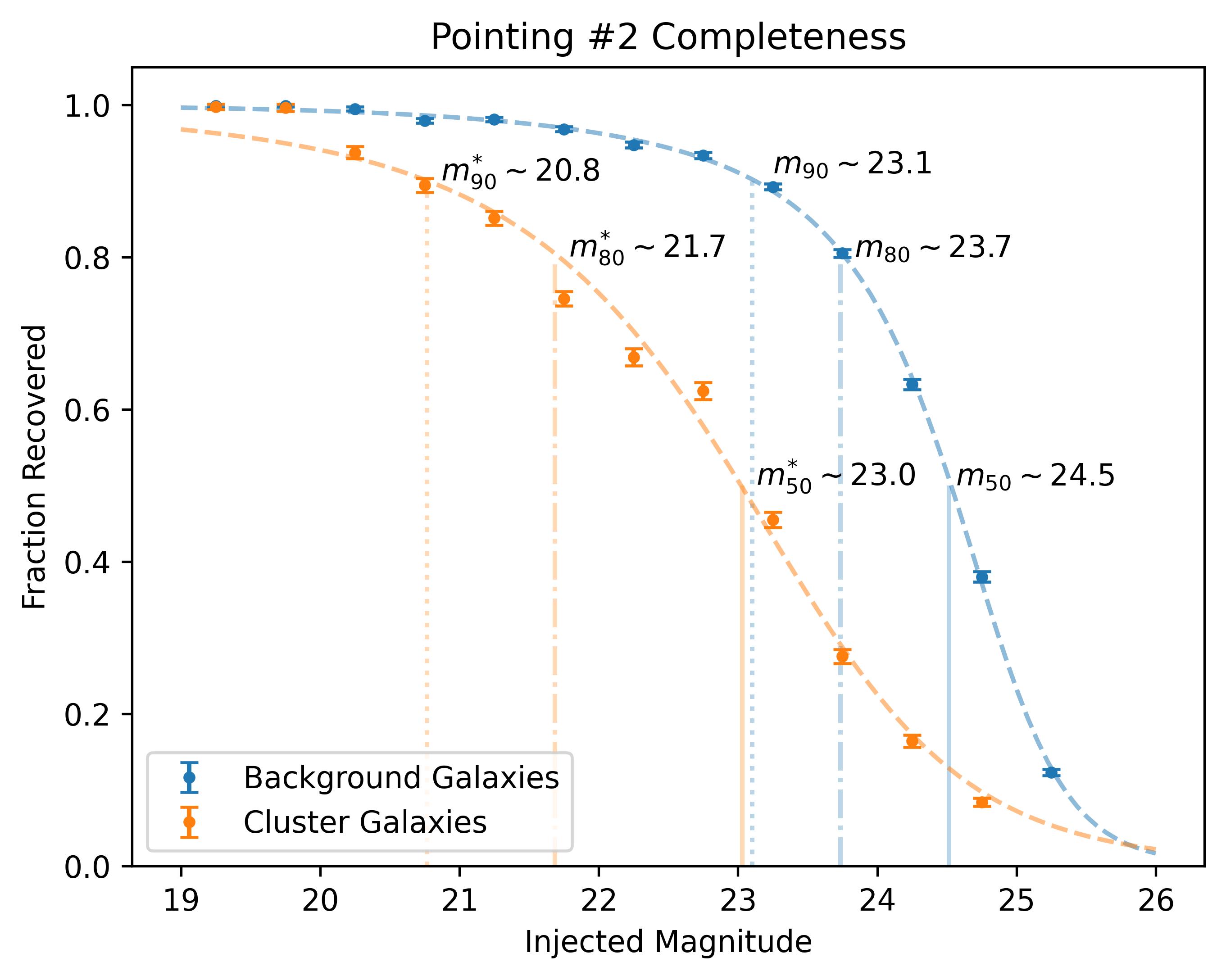}
    \includegraphics[width=0.4\linewidth]{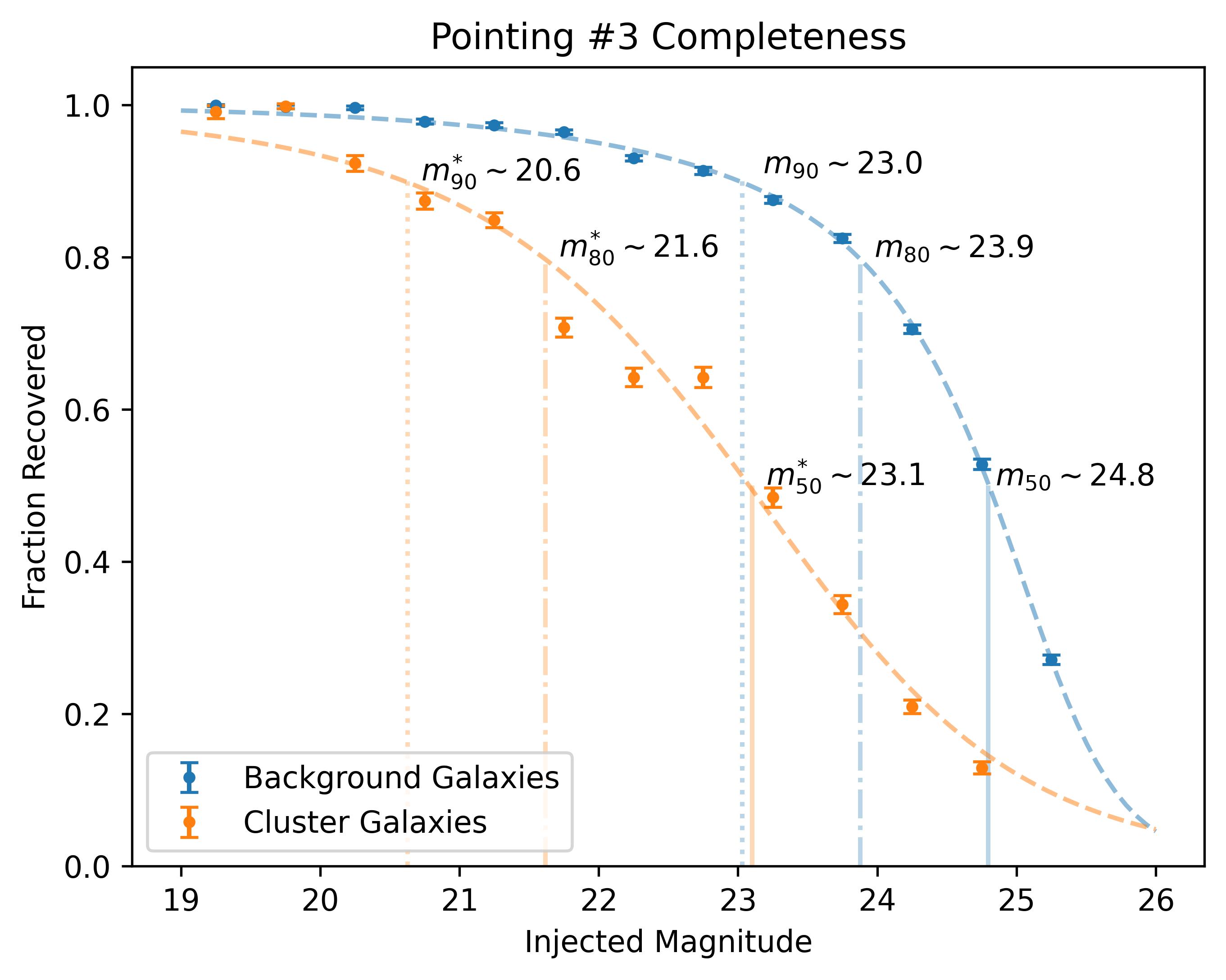}
    \includegraphics[width=0.4\linewidth]{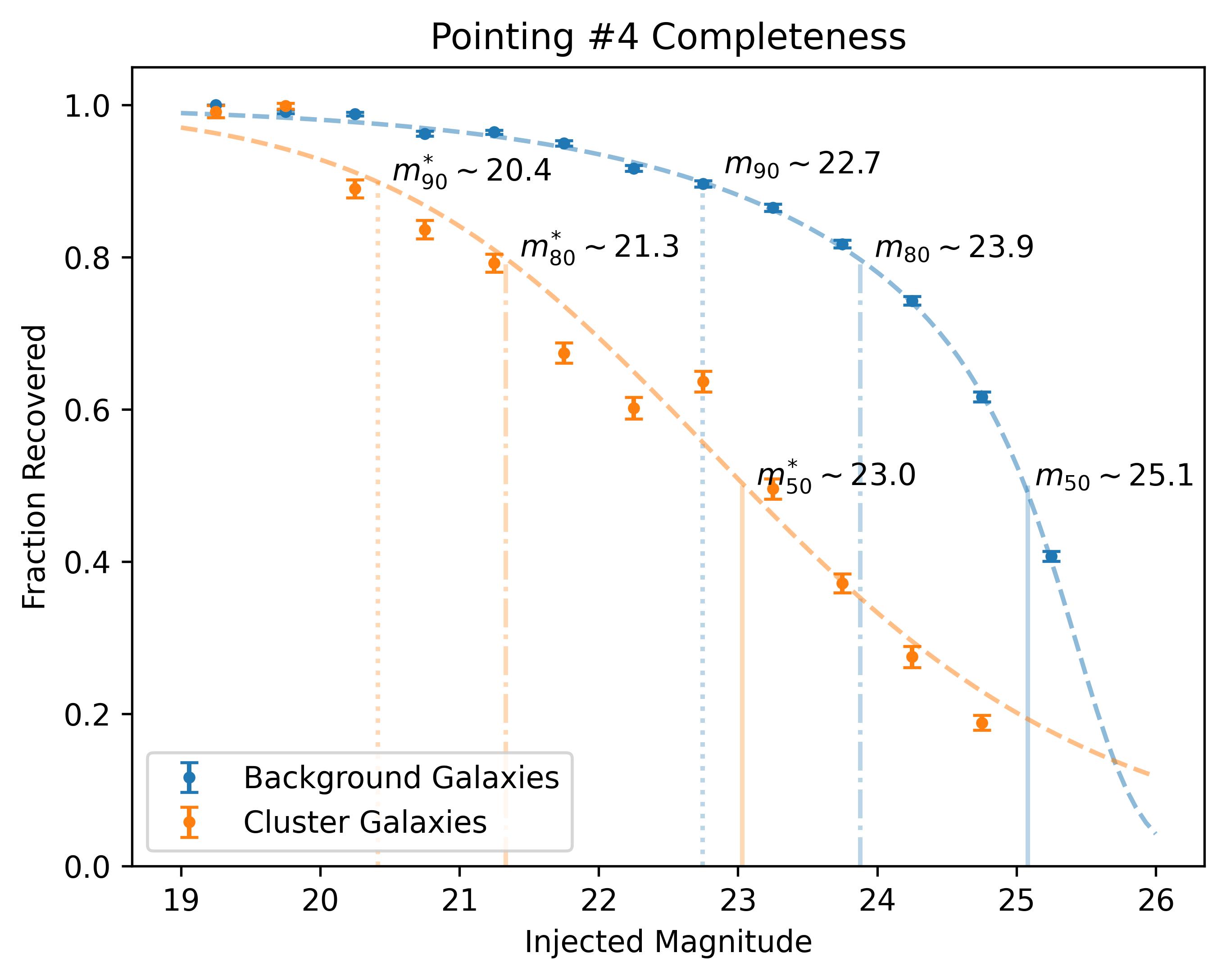}
    \caption{The completeness models across all four pointings covering Hercules (Table \ref{tab:point}). The completeness limits are denoted for cluster members ($m^*_N$) and background galaxies ($m_N$) with dotted, dashed, and solid vertical lines for the $90\%$, $80\%$, and $50\%$ completeness limit respectively. Notice that $m_{50}$ differs significantly between cluster members and background galaxies along with varying from pointing to pointing.}
    \label{fig:compl_pointings}
\end{figure}

The observations from Hercules are unique due to the original pointing-strategy, which collected deeper observations centered on A2147; this provides an opportunity to see how heterogeneous depth impacts the in-completeness. We compute the completeness of cluster members and background galaxies ($f(m|\Omega)$) centered on each pointing (Fig. \ref{fig:compl_pointings}) and find that the varying depth drives shifts as large as $\sim 0.5$ magnitudes in $m_{50}$, confirming the need to compute the completeness for each region separately as this can shift the expected number of background galaxies by $\sim 10
\%$ or more (Sec. \ref{sec:plf}).

\begin{figure}
    \centering
    \includegraphics[width=0.8\linewidth]{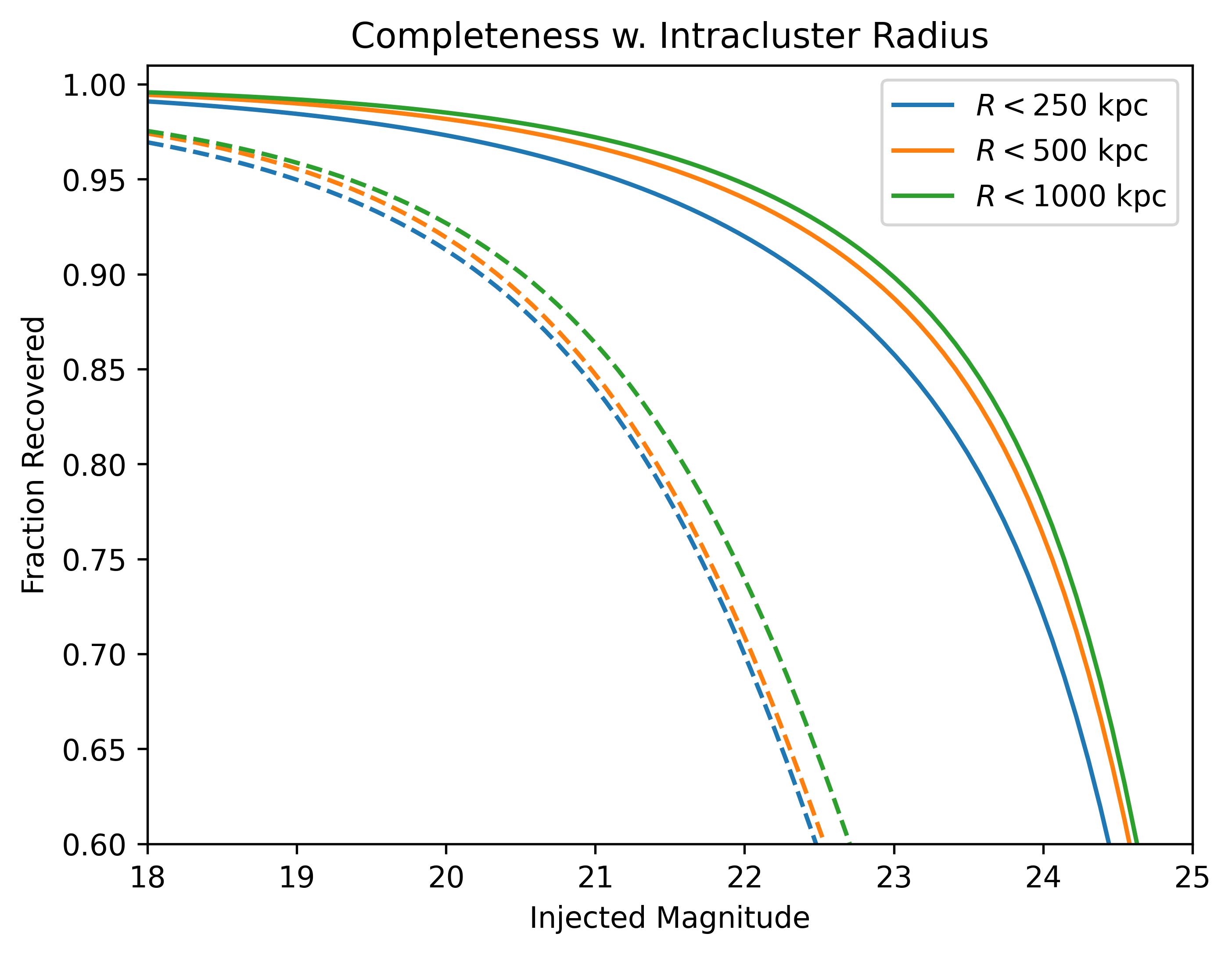}
    \caption{The completeness as a function of intracluster radius for synthetic cluster galaxies (dashed) and background galaxies (solid). The evolution is driven by an increased source density towards the center of a cluster and the increasing brightness of low surface brightness features, such as the intracluster light.}
    \label{fig:compl_icr}
\end{figure}

We also study the completeness as a function of intracluster radius (Fig. \ref{fig:compl_icr}). Here, we confirm \citeauthor{hashimoto_dwarf_2022}'s \citeyearpar{hashimoto_dwarf_2022} result and find that $m_{50}$ tends to shrink at smaller radii. This is driven by two effects: first, an increasing density of cluster members will increase the fraction of blended galaxies and second, at smaller radii, low surface-brightness features such as the intracluster light become brighter, increasing the Poisson noise on the coadd.

\subsection{Null Tests} \label{sec:null}

Nature provides a natural null-test to check that our subtraction is accurate as galaxies which are $0.1 \text{ mag}$ redder than the red-sequence (RRS) lie primarily in the background. We define the ``background'' population of RRS-galaxies by selecting galaxies $>1.5\text{ Mpc}$ from each clump in Table \ref{tab:rspeaks} and use Equation \ref{equ:lf} to compute the luminosity function of RRS galaxies within each cluster ($< 1.5\text{ Mpc}$).

\begin{figure}
    \centering
    \includegraphics[width=0.8\linewidth]{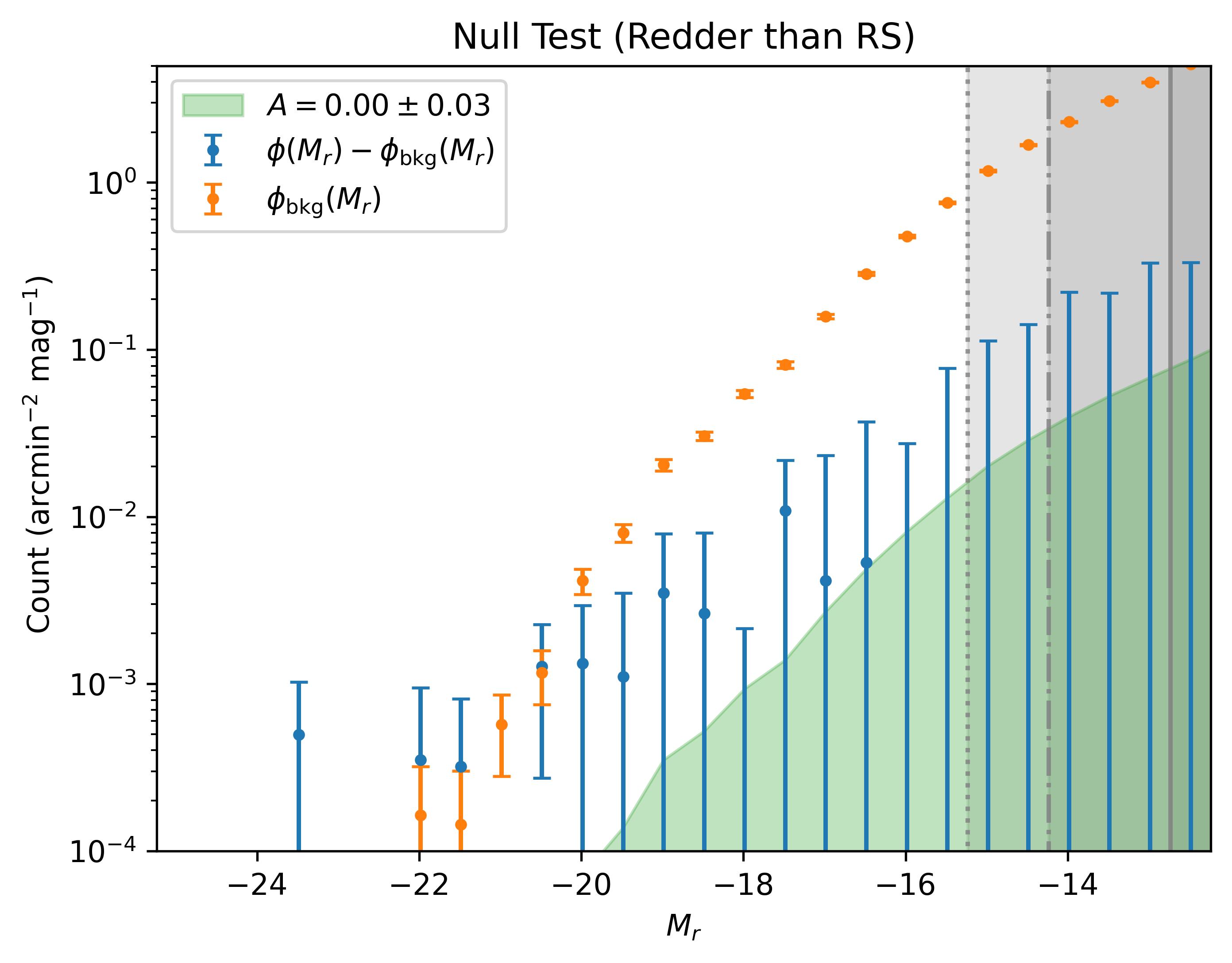}
    \caption{The number density of ``redder than red-sequence'' (RRS) galaxies computed within $<1.5\text{ Mpc}$ of each clump in Table \ref{tab:rspeaks}. The leakage of background galaxies is constrained to $A=0 \pm 0.03$, consistent with zero at the percent-level. The $90\%$, $80\%$, and $50\%$ completeness limits (Sec. \ref{sec:ssi}) are denoted with vertical dotted, dashed, and solid lines respectively.}
    \label{fig:null}
\end{figure}

We can model the ``leakage'' of background galaxies into the final luminosity function, which should be zero, by assuming that it is proportional to $A \times \phi_b(m|\Omega_b)$. Following Sec. \ref{sec:fitting}, we fit this model and find that $A \simeq 0 \pm 0.03$, implying that the correction of background galaxies is accurate \emph{to the percent level} (Fig. \ref{fig:null}).

\section{Galaxy Population of Hercules} \label{sec:herc}

At this point, it should be clear that our formalism is accurately correcting for the background galaxies and will produce accurate cluster luminosity functions. Henceforth, we select galaxies from the catalog following the RS/BC/ALL defined previously, along with an $S/N > 5$. 

When fitting the LF, we drop bins with $m > m_{50}^*$ to avoid regions where our sample of background galaxies is incomplete and with $M_r < -23$ to cull the bright central-galaxies \citep{lan_galaxy_2016} from the fitting. We find that $0.5$-magnitude bins are sufficient and fit the counts to a dual-Schechter with a single normalization

\begin{equation}
    \phi(M) = \phi \left[ L_b^{\alpha_b + 1} e^{-L_b} + L_f^{\alpha_f + 1} e^{-L_f} \right],
\end{equation}\label{eq:dualsch}

where $L_b \equiv 10^{-0.4(M - M_b^*)}$ and $L_f \equiv 10^{-0.4(M - M_f^*)}$. While fitting the dual-Schechter, we placed broad un-informative priors on the five free parameters: the normalization ($\phi$), the bright/faint-end slopes ($\alpha_b$,$\alpha_f$), and the characteristic magnitudes for the bright/faint-ends ($M_f^*$,$M_b^*$). Following Sec. \ref{sec:null}, we define ``background'' galaxies as those which are $>1.5\text{ Mpc}$ from each clump in Table \ref{tab:rspeaks} and compute the completeness for each region of interest separately as outlined in Sec. \ref{sec:plf}.

The shot-noise is impacted by a Poisson-like counting noise per-bin, but should also include the uncertainty in the completeness function. We include both of these by bootstrapping the injection catalog - fitting a new completeness function for each realization - and the coadd-level catalog prior to binning. Then, for each magnitude-bin, we compute the standard deviation across the bootstraps to estimate the shot-noise.

\subsection{Abell 2151} \label{sec:a2151}

\begin{figure}
    \centering
    \includegraphics[width=\linewidth]{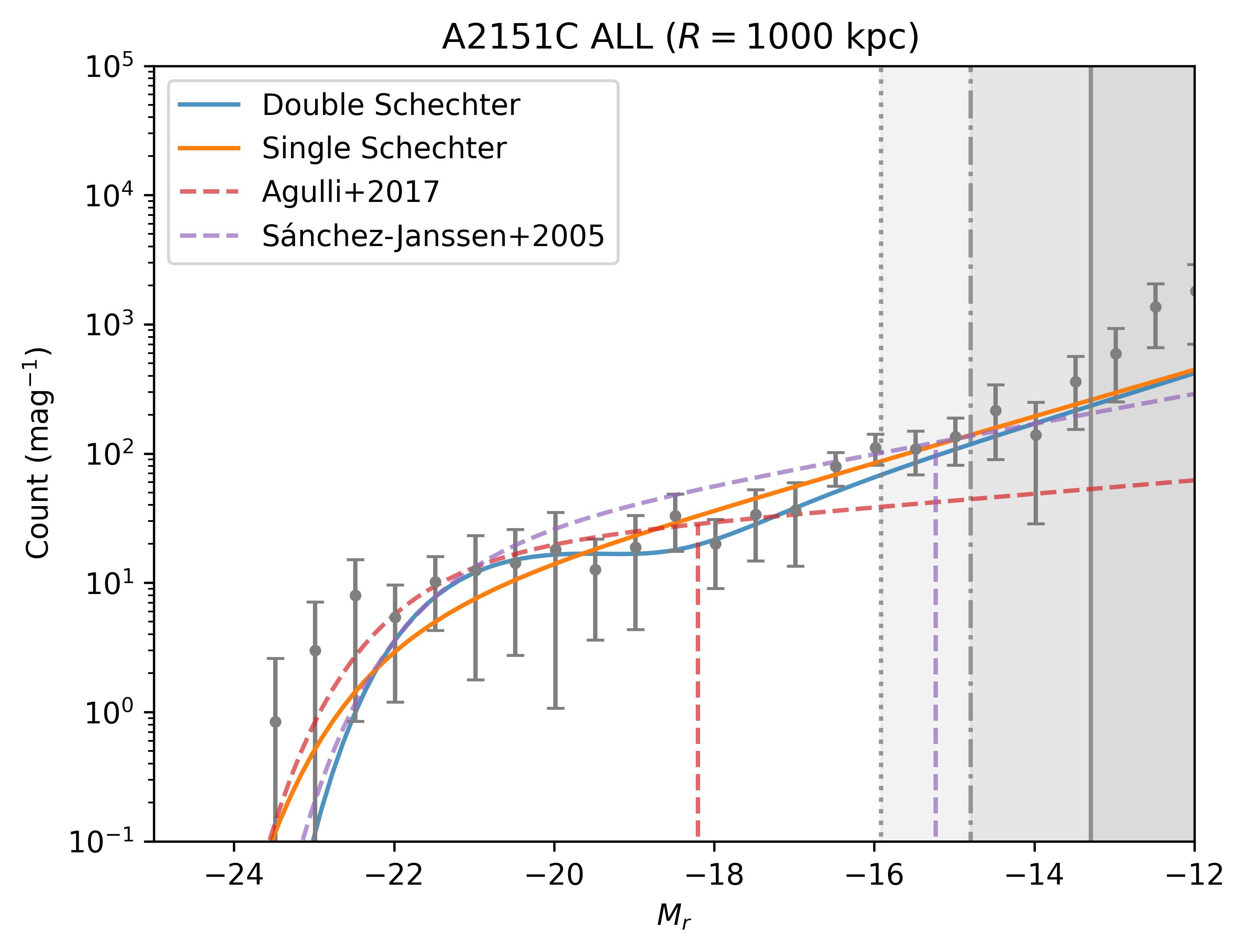}
    \includegraphics[width=\linewidth]{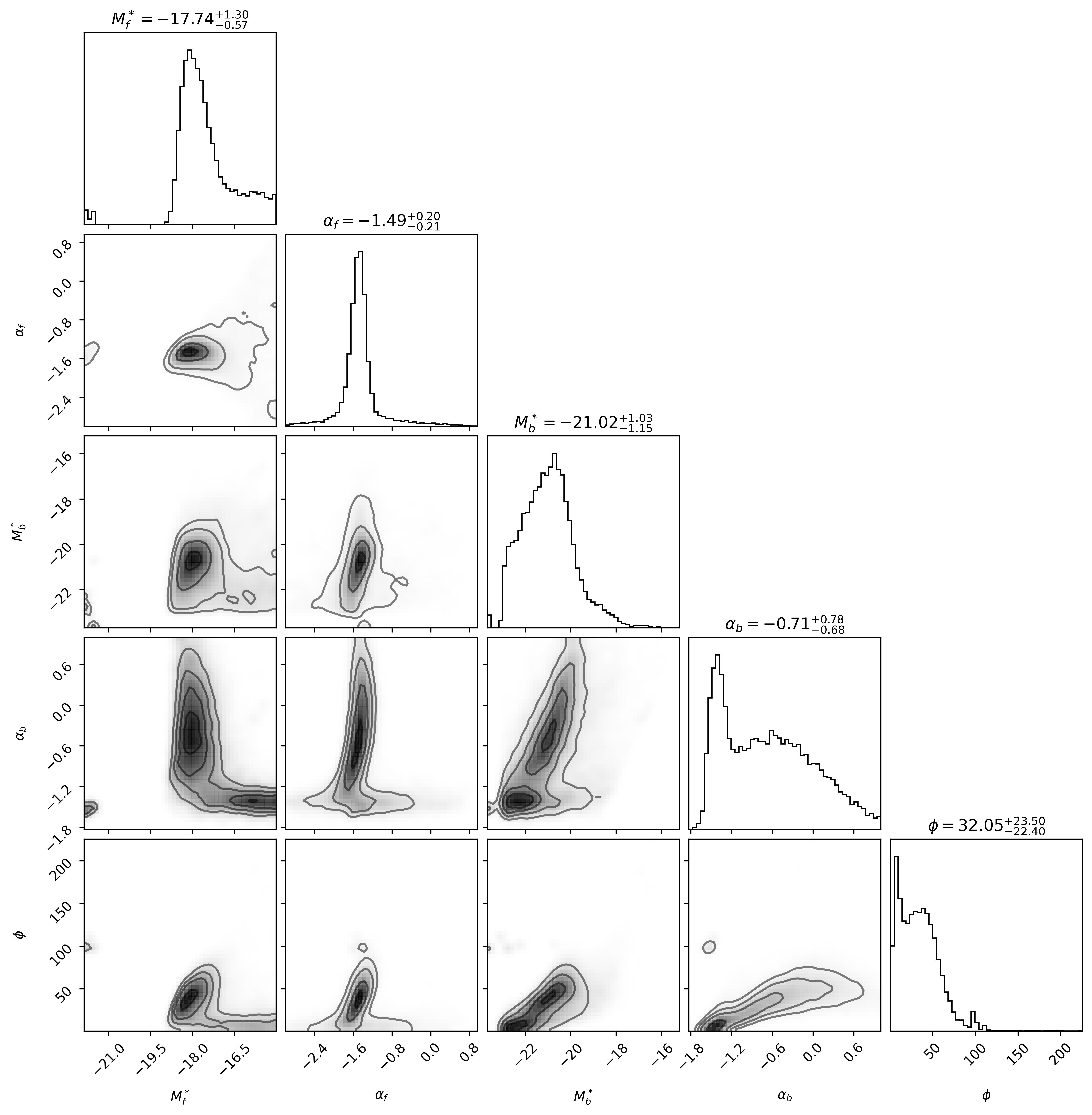}
    \caption{\emph{Upper:} The luminosity function of A2151C, computed using our formalism, plotted against measurements from literature \citep{sanchez-janssen_luminosity_2004,agulli_deep_2017}; the $50\%$ completeness limit of previous measurements are labeled with dashed vertical lines while our $90\%$, $80\%$, and $50\%$ completeness limits (Sec. \ref{sec:ssi}) are denoted with vertical dotted, dashed, and solid lines respectively. We find a weak faint-end upturn with an onset just beyond $m_{50}$ of the previous spectroscopic study. \emph{Lower:} a corner-plot showing the best-fit parameters for the dual-Schechter.}
    \label{fig:A2151C}
\end{figure}

Abell 2151 is one of a handful of clusters with deep supporting spectroscopy, providing a control for our formalism. We compute the luminosity function within $1\text{ Mpc}$ for ALL galaxies, then compare it against \citet{agulli_deep_2017} and \citet{sanchez-janssen_luminosity_2004} (Fig. \ref{fig:A2151C}). Our luminosity-function is nearly consistent with the spectroscopic estimate up-to their $50\%$ completeness limit; beyond this there appears to be an upturn.

To determine whether a single-Schechter (Hypothesis 1) or dual-Schechter (Hypothesis 2) is favored, we compute the Bayesian evidence \citep{ting_statistical_2025} and find that the data favors a dual-Schechter ($O_{21} > 10^3$). The upturn ($\alpha_f = -1.49^{+0.20}_{-0.21}$) is fairly shallow and has a later onset \citep[][]{popesso_rass-sdss_2006,lan_galaxy_2016}.

\subsection{Variations Across Hercules} \label{sec:var}

\begin{figure}
    \includegraphics[width=\linewidth]{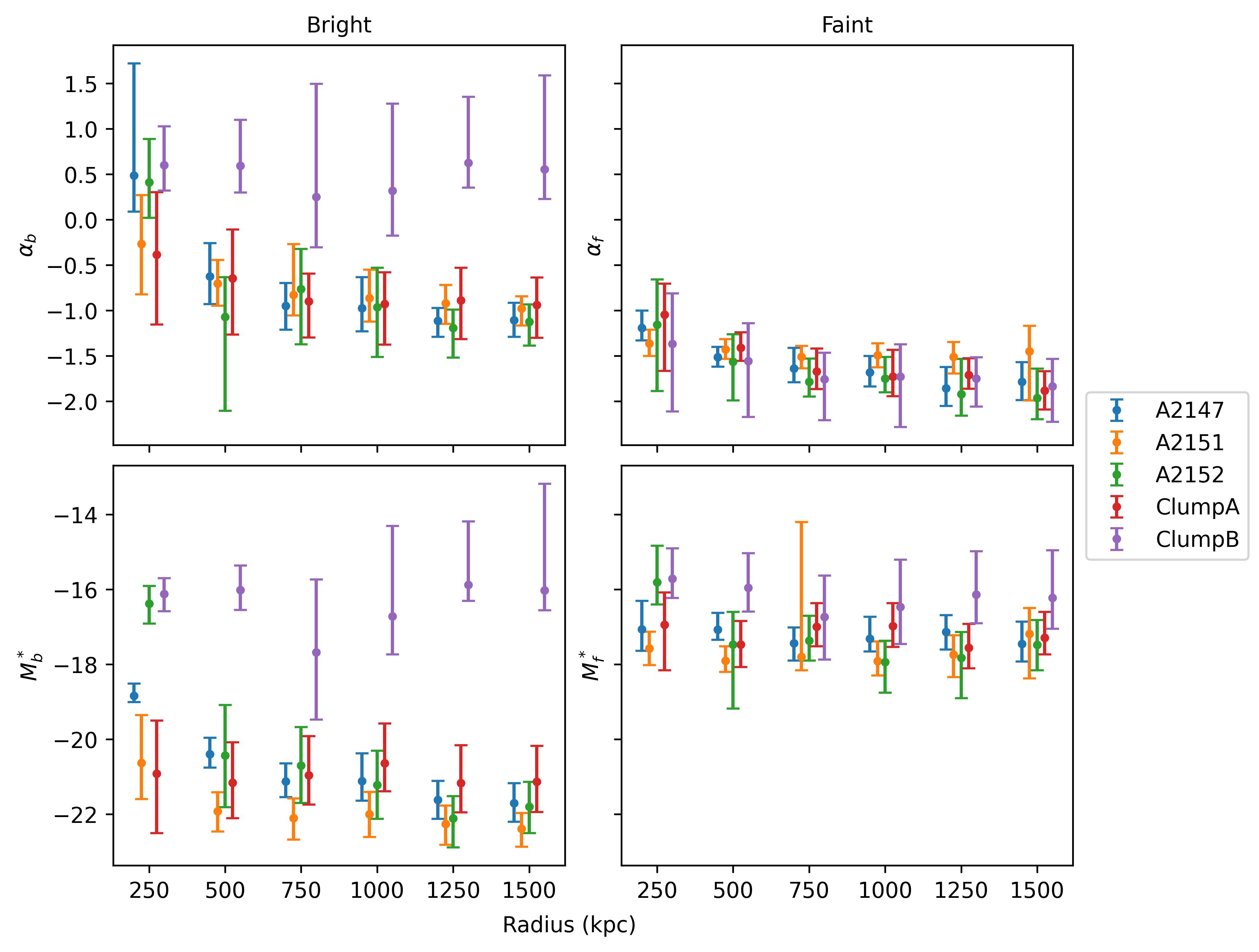}
    \caption{The composite luminosity functions for galaxies within the specified intracluster radius, computed for several prominent clumps across Hercules. The faint-end upturn steepens as a function of intracluster radius, consistent with the onset of an abundant dwarf population. Here, Clump B is a prominent outlier and the data does not strongly favor a dual-Schechter model ($O_{21} \sim 10^1$); the best-fit parameters can be found in Table \ref{tab:lfall}.
    }
    \label{fig:fit_rad}
\end{figure}

For individual clumps, there is not sufficient signal to accurately study the luminosity function of BC galaxies; but there is sufficient signal to study the RS galaxies. We compute the luminosity function for a range of intracluster radii and fit dual-Schechter functions at each radius (Fig. \ref{fig:fit_rad}). We find that the faint-end and bright-end slope tend to steepen as a function of intracluster radius.

\begin{figure}
    \includegraphics[width=0.9\linewidth]{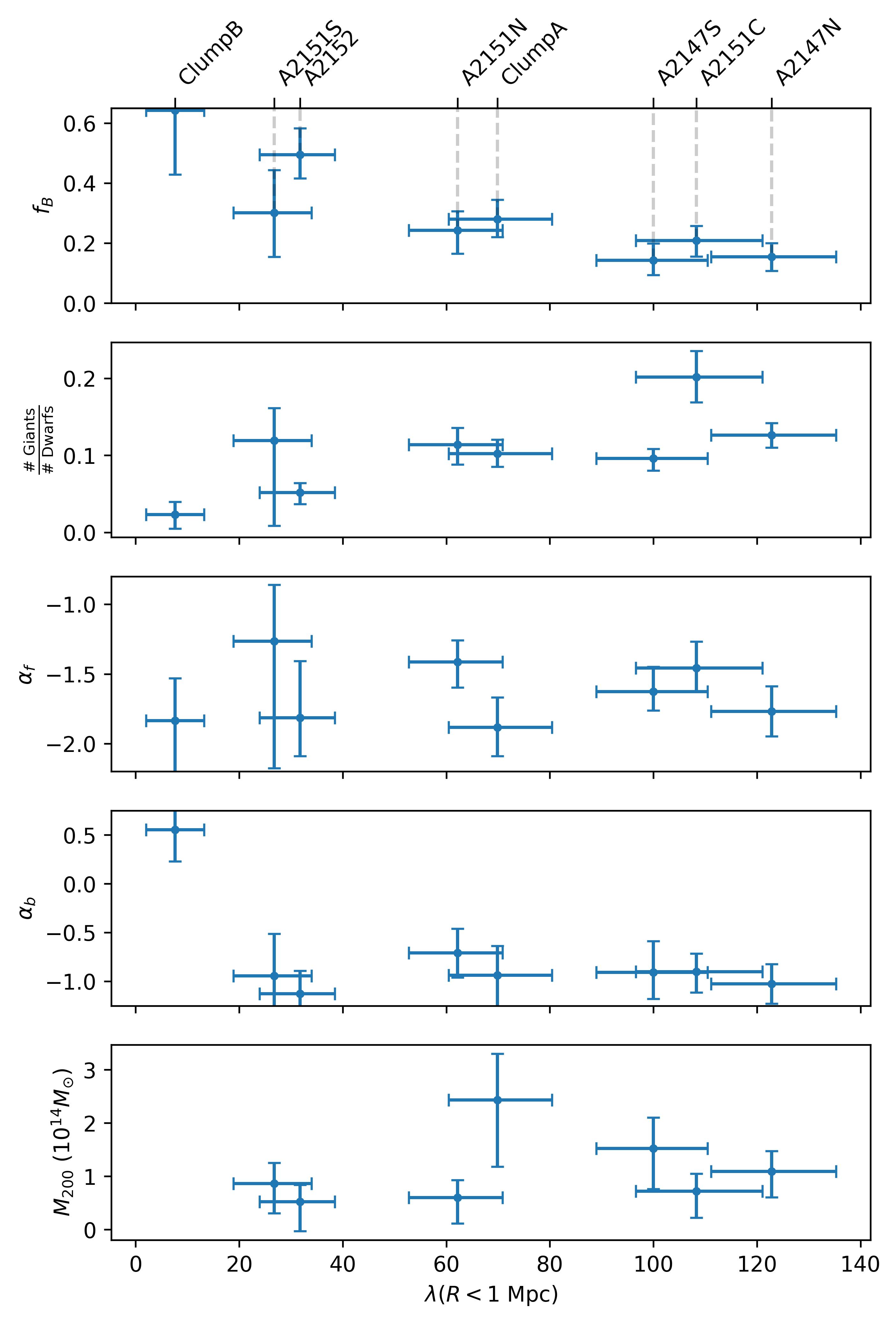}
    \caption{From top to bottom: the blue fraction, giant-to-dwarf ratio, faint-end slope, bright-end slope, and weak lensing mass, plotted as a function of the local density; A2147E/A2151E are excluded as they are included in A2147N/A2151C respectively and A2152S is excluded due to its background cluster. We see established trends in the blue-fraction and giant-to-dwarf ratio, which shrink and grow as a function of local density respectively. Other observables have their trends obscured by noise.}
    \label{fig:fit_richness}
\end{figure}

It is helpful to visualize how these scale with local density and other observables (Fig. \ref{fig:fit_richness}). Here, we define the local density using the number of bright-galaxies ($M_r < -20$) within $1\text{ Mpc}$ from each clump ($\lambda(R<1 \text{Mpc})$. We also use the same threshold while computing the fraction of blue galaxies ($f_B$) and to separate giants from dwarfs when computing the giant-to-dwarf ratio. We also compare these parameters to the weak-lensing masses from LVIII.

\subsection{Net Luminosity Functions} \label{sec:net}

\begin{figure}
    \centering
    \includegraphics[width=\linewidth]{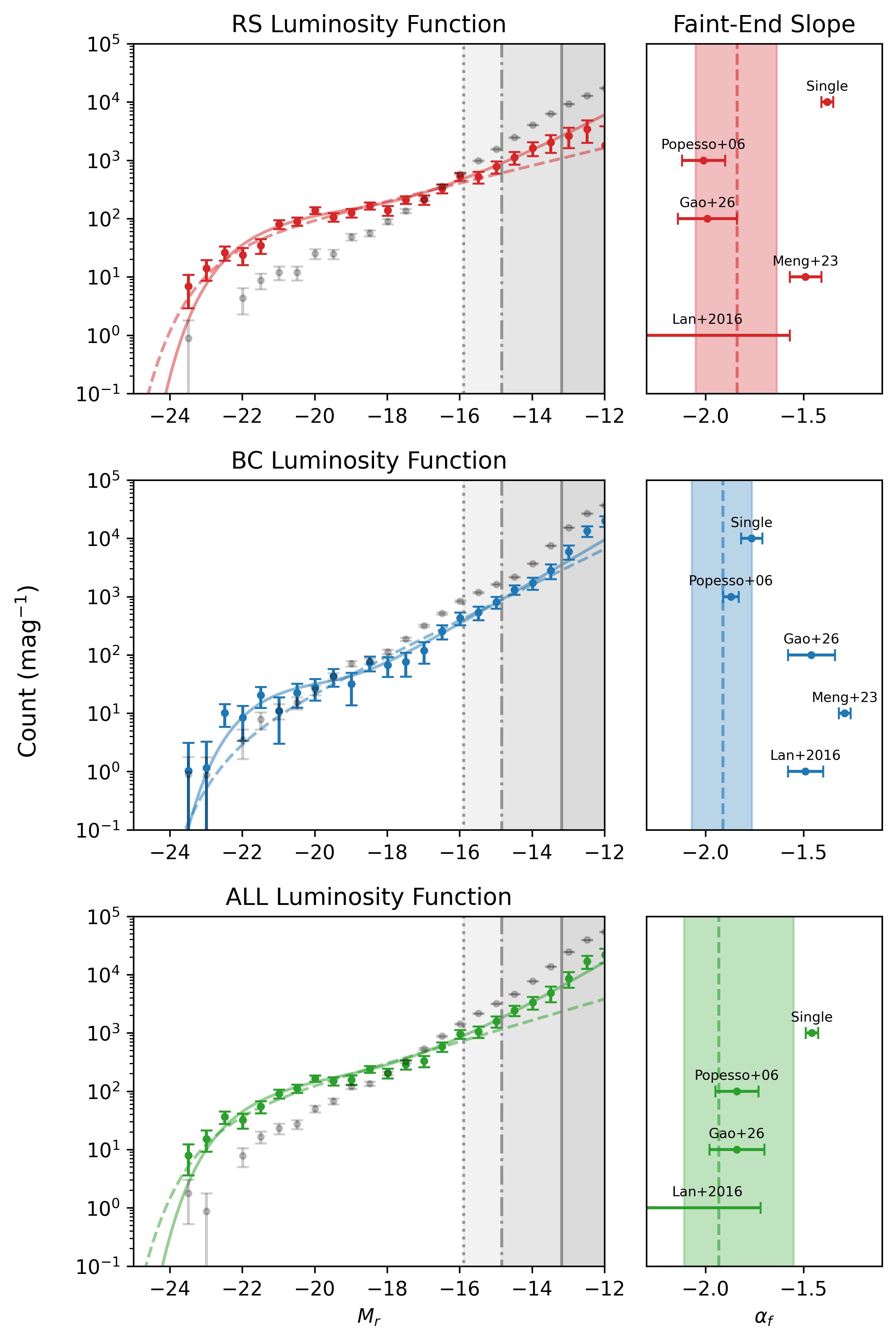}
    \caption{\emph{Left Column:} The net luminosity function computed within $1\text{ Mpc}$ of each clump in Table \ref{tab:rspeaks} for the RS, BC, and ALL galaxies; the number of background galaxies are plotted in gray. The best fit dual- and single-Schechter functions are drawn with solid and dashed lines respectively. The $90\%$, $80\%$, and $50\%$ completeness limits (Sec. \ref{sec:ssi}) are denoted with vertical dotted, dashed, and solid lines respectively. \emph{Right Column:} The observed faint-end slope from a dual-Schechter model (shaded region), and the slope of the best-fit single-Schechter function (Single), is compared with results from literature \citep{popesso_rass-sdss_2006,lan_galaxy_2016,meng_galaxy_2023,gao_galaxy_2026}. The best-fit parameters for each of these are presented in Table \ref{tab:lfall}.}
    \label{fig:net_LF}
\end{figure}

\begin{figure}
    \centering
    \includegraphics[width=\linewidth]{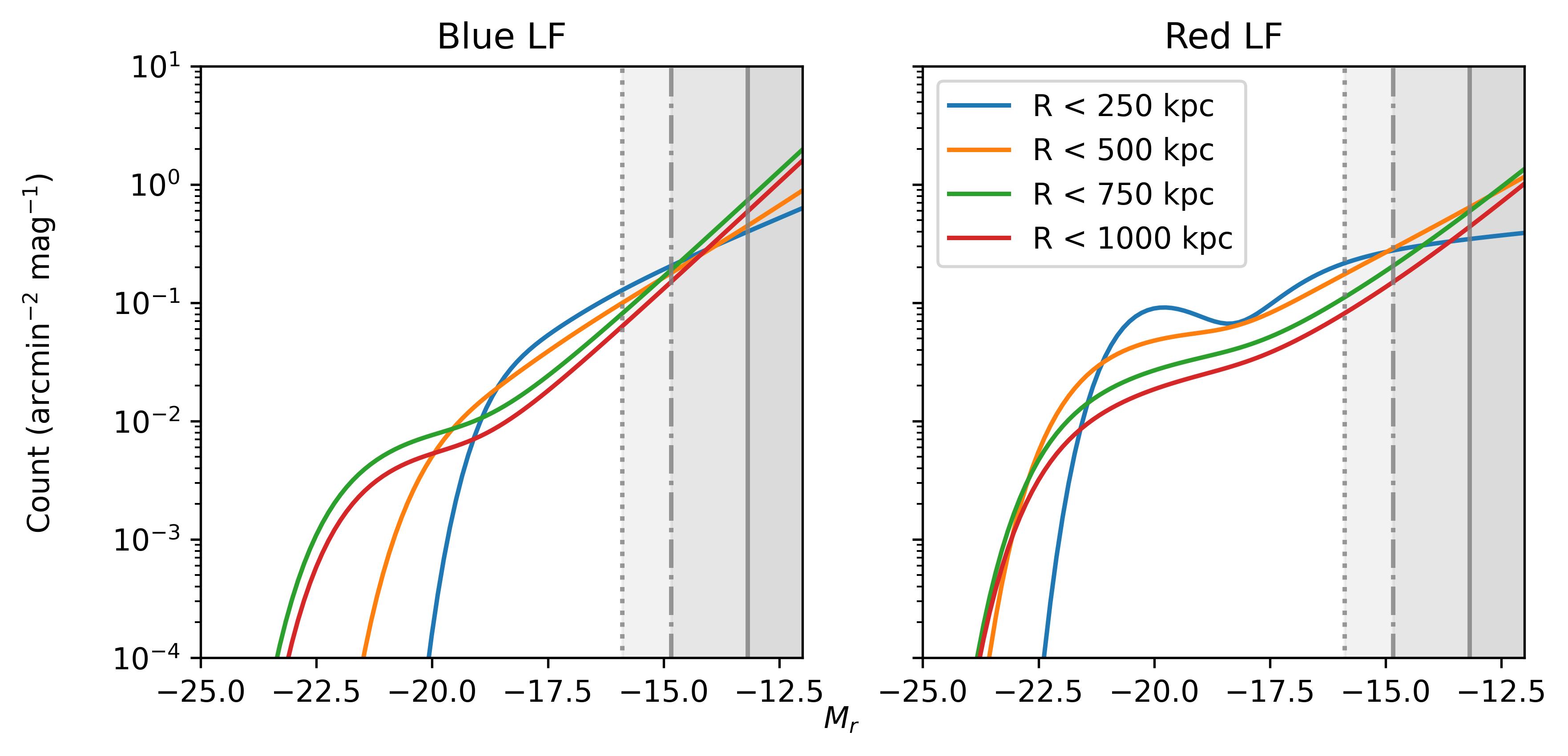}
    \caption{The RS and BC luminosity functions plotted as a function of intracluster radius. The upturn in blue galaxies builds-up with radius, consistent with a growing population of blue dwarfs in the outskirts of each cluster. The inner-most luminosity function of RS galaxies is dominated by bright central galaxies, producing a ``bump'' in the luminosity function. The $90\%$, $80\%$, and $50\%$ completeness limits (Sec. \ref{sec:ssi}) are denoted with vertical dotted, dashed, and solid lines respectively.}
    \label{fig:red_blue_rad}
\end{figure}

Across the entire complex, there is enough signal to compute the luminosity function for both the BC and RS galaxies (Fig. \ref{fig:net_LF}). Curiously, we find that a dual-Schechter model is favored by the data for blue galaxies ($O_{21} \sim 10^2$). By checking the net luminosity functions as a function of intracluster radius, we can see that the upturn in BC galaxies grows, consistent with the picture that there is a population of \emph{blue dwarfs} which becomes prominent at large radii (Fig. \ref{fig:red_blue_rad}).

\section{Discussion}

\subsection{A Population of Blue Dwarfs?}

Though the blue-fraction is known to increase as a function of intracluster radius, the general consensus is that the blue galaxies do not exhibit a faint-end upturn \citep[e.g.][]{popesso_rass-sdss_2006}. Our result seems to contradict that consensus by showing that there is a population of RS and BC dwarfs which build up as a function of intracluster radius, both with an upturn. We emphasize that this result is only in tension with literature at the $2\sigma$-level (Fig. \ref{fig:net_LF}); this warrants additional consideration and follow-up, but may not be physical. Here, our formalism shows its strengths as it propagates uncertainties from the background, producing a faint-end slope whose statistical confidence is explicitly limited by uncertainties in the background correction; but there are other systematics that should be considered carefully.

The blue cluster members generally have a small range of structural parameters, which place them further in the low surface-brightness regime. Our model for the completeness of cluster members does not account for this; however, this would make the blue galaxies harder to detect due to their lower surface-brightness, potentially \emph{enhancing the faint-end slope further}. We also note that, even if the completeness correction were responsible for this upturn, the upturn is built-up well before the $90\%$ completeness limit, further ruling out completeness as the primary cause. It is possible that the completeness model for blue \emph{background galaxies} is incorrect, but it is unlikely that this would preferentially enhance (or decrement) the number of blue background galaxies near clusters (or background) regions beyond what we have already modeled (Sec. \ref{sec:ssi}).

Estimating the luminosity function of BC galaxies is particularly challenging as the number of blue galaxies in the background is significantly larger due to the wider range of colors allowed. Here, we point to the RRS population, which has a larger source density (Fig. \ref{fig:null} and Fig. \ref{fig:red_blue_rad}) but was successfully subtracted by our null-test (Sec. \ref{sec:null}). Admittedly, the blue background galaxies do exhibit a significantly steeper faint-end slope, which requires more precision to accurately subtract compared to the RS or RRS galaxies.

A third possibility is that, as the quality of the photometry degrades for fainter sources, otherwise red dwarf galaxies are scattered outside of the narrow RS cut and into the BC at higher magnitudes. We find this unlikely as the systematic photometric scatter of our observations is significantly smaller than the width of the RS \citep{LVIII}. Nonetheless, we tested for this by expanding the width of the RS and increasing the separation between RS and BC galaxies; applied jointly and individually, neither of these adjustments changed the faint-end slopes.

Taken to be physical, the blue dwarfs could be a population of galaxies undergoing extensive pre-processing in the rich environment across the supercluster. As they have yet to in-fall deep into their parent clusters, their star-formation has yet to be fully quenched by processes such as ram-pressure stripping.

\subsection{A ``Steep'' Faint-End Upturn?}

For all cluster members and RS galaxies, our results unambiguously support the case for a dual-Schechter model, consistent with a persistent population of dwarf galaxies. However, the evidence in favor of a \emph{steep upturn} $(\alpha \lesssim -1.8)$ is only at the $2\sigma$ level for the RS galaxies and at the $1\sigma$ level for all cluster members (Fig. \ref{fig:net_LF}). We do confirm that, regardless of how steep the upturn truly is, it is built up in the outskirts of each cluster (Fig. \ref{fig:red_blue_rad} and Fig. \ref{fig:fit_rad}).

\subsection{Per-Clump Notes}

\emph{Abell 2147:} Our results indicate that, other than currently undergoing a merger, Abell 2147 is a rich, old cluster with an abundant dwarf population. Its small blue fraction is consistent with a population of galaxies that have long since had their star formation quenched, likely before their merger began.

\emph{Abell 2152:} This clump sits at the heart of a large excess of blue galaxies; without spectroscopic data, however, it is difficult to confirm whether this is due to the $z\sim 0.1$ supercluster immediately behind the foreground overdensity \citep{LVIII}. It would be consistent with our blue-fraction, as A2152 is one of the poorest members in the complex and lacks a well-defined bright central-galaxy. This picture is also consistent with the broad errors on the faint-end slope, which bring into question whether it has built up a dwarf population.

\emph{Abell 2151:} Previous studies have established that Abell 2151 is a young cluster which shows extensive substructure and multiple infalling groups (A2151E, A2151S, A2151N). Here, we see that it has a modest blue-fraction ($\sim 20\%$), but has a larger giant-to-dwarf ratio; it also lacks a \emph{steep} faint-end upturn. All of this is consistent with the cluster's early dynamical state \citep{huang_high-resolution_1996,agulli_deep_2017,monteiro-oliveira_unveiling_2022}, as it indicates that it has yet to build up its dwarf population. The properties of A2151S and A2151N are consistent with this view, as their blue-fraction, giant-to-dwarf ratio, and questionable faint-end upturns are consistent with group-scale objects that are currently infalling.

\emph{Clump A:} This object is particularly interesting due to its large weak lensing mass, but intermediate richness. Moreover, its blue-fraction and giant-to-dwarf ratio are more consistent with a group-scale object, whilst its faint-end slope is among the steepest across the complex. Given the extensive substructure shown in LVIII, we suspect this object is currently in the early stages of a merger and that projection biases, combined with the unique dynamical state, are driving the discrepancies.

\emph{Clump B:} Here, we have a low-density extreme in Hercules, with a blue fraction comparable to the field ($f_B \sim 0.5$) and having a mass small enough to be entirely absent from LVIII. We suspect that this object is in the earliest stages of its formation and has yet to accrete a significant amount of material from the field.

\section{Conclusion}

In this work, we developed a scalable formalism for precisely inferring the luminosity function of galaxy clusters from broadband data alone. We demonstrate that changes in depth due to the pointing-strategy and physical low surface brightness features, such as the intracluster light, must be corrected for to carry out an accurate background subtraction. The formalism is applied to observations of the Hercules Supercluster, and uncovers evidence that there is a persistent population of red and blue dwarfs that inhabit the outskirts of each cluster. The completeness-corrected counts were used to compute observables such as the blue-fraction and giant-to-dwarf ratio; we found that they were consistent with trends in literature and tend to scale with local density.

Nonetheless, the conclusions of this work are fundamentally \emph{volume-limited}, and the strength of the tools developed here has yet to be fully shown. Upcoming data from the LoVoCCS Collaboration, which will provide deep uniform imaging to an X-ray selected, volume-complete sample of $>100$ local clusters, will enable a precise view of the luminosity function at low-redshifts, without being limited by cosmic-variance. Moreover, ongoing observations from the Vera C. Rubin Observatory's LSST will provide an unprecedentedly deep view of all clusters in the southern hemisphere.

The planned observing strategy for LSST, a rolling cadence, poses a threat to traditional approaches to inferring the cluster luminosity function due to variations in the depth across the sky. Moreover, the deep view will unveil new low surface brightness features that will drive systematic variations in the depth that cannot be easily corrected for. It is in these scenarios that our formalism shows its strength, as it provides the tools to correct for both of these effects, enabling precision estimates of cluster luminosity functions.

\begin{acknowledgments}

This work was originally conceptualized as a portion of A.M.E.'s doctoral dissertation; A.M.E. would like to thank Jonathan Pober and Savvas Koushiappas for their contributions during this period.

A.M.E., Z.E., S.H., and J.N. acknowledge support from the NASA Rhode Island Space Grant Consortium.
A.M.E., Z.E., S.H., and I.D. acknowledge support from the Department of Energy grant \#DE-SC0010010.

A.M.E. is thankful for support from the National Science Foundation (No. AST-2628094; EAGER: AI applied to mitigation of satellite interference with optical astronomy).

I.D. and D.C. are thankful for support from the National Science Foundation (No. AST-2108287; Collaborative Research; LoVoCCS: The Local Volume Complete Cluster Survey).

J.S. and L.W. are supported by the Creative-Pioneering Researchers Program through Seoul National University. J.S. is also supported by the Global-LAMP Program of the National Research Foundation of Korea (NRF), funded by the Ministry of Education (No. RS-2023-00301976).

M.M. acknowledges support from grant RYC2022-036949-I financed by the MICIU/AEI/10.13039/501100011033 and by ESF+, grant PID2024-158845NB-I00  financed by MICIU/AEI/10.13039/501100011033 and by ERDF, EU, and program Unidad de Excelencia Mar\'{i}a de Maeztu CEX2020-001058-M.

This research was conducted using computational resources and services at the Center for Computation and Visualization, Brown University. 

\end{acknowledgments}

\begin{contribution}


\insertcreditsstatement
A.M.E. led the analysis and is responsible for the conceptualization, methodology, software, and writing the original draft. I.D. contributed to the conceptualization and methodology. All authors contributed to reviewing and editing the initial draft; all authors also contributed to the initial proposal to observe the Hercules Supercluster, NOIRLab 2025A-632499.



\end{contribution}

%
\facilities{Blanco (DECam), Astro Data Archive}
\software{LSST Science Pipelines \citep{bosch_hyper_2018,bosch_overview_2019},
          \texttt{astropy} \citep{collaboration_astropy_2022},
          \texttt{numpy} \citep{harris_array_2020},
          \texttt{scipy} \citep{virtanen_scipy_2020},
          \texttt{matplotlib} \citep{hunter_matplotlib_2007},
          Source Extractor \citep{1996A&AS..117..393B},
          \texttt{emcee} \citep{foreman-mackey_emcee_2013}.
}


\clearpage

\appendix

\section{Supporting Tables}

\begin{deluxetable*}{ccccccc}[htbp!]
\tablecaption{Table of Proposals}\label{tab:props}
\tablehead{ \colhead{Proposal ID} & \colhead{PI} & \colhead{u} & \colhead{g} & \colhead{r} & \colhead{i} & \colhead{z} }
\startdata
2013A-0613   & Munoz         & -     & 1800  & -     & 1800  & -     \\
2013A-9999   & Walker        & -     & -     & 30    & 25    & -     \\
2014B-0404   & Schlegel      & -     & 6202  & 4142  & -     & 7158  \\
2015A-0130   & Crnojevic     & -     & 2520  & 1260  & -     & -     \\
2019A-0305   & Drlica-Wagner & -     & 180   & 450   & 4140  & 360   \\
2019A-0308   & Dell'Antonio  & 6579  & 2300  & 4490  & 3900  & 6000  \\
2020B-0053   & Brout         & -     & 170   & 170   & 145   & 145   \\
2023A-237157 & Narayan       & -     & 415   & 505   & 465   & 280   \\
2024B-763968 & Narayan       & -     & 110   & 60    & 60    & 60    \\
2025A-632499 & Englert       & 18450 & 13110 & 18130 & 15900 & 7595  \\
\hline
             & {\bf Total}         & 25029 & 26807 & 29237 & 26435 & 21598 \\
\enddata
\tablecomments{Exposure times are listed in seconds.}
\end{deluxetable*}

\begin{deluxetable*}{c|ccccc|ccc}
    \tablecaption{Best-Fit Luminosity Functions at $R=1 \text{ Mpc}$ \label{tab:lfall}}
    \tablehead{
    \colhead{Name} & \multicolumn{5}{c}{Dual-Schechter}
    & \multicolumn{3}{c}{Single-Schechter} \\
    \colhead{} & \colhead{$M_f^*$} & \colhead{$\alpha_f$} & \colhead{$M_b^*$} & \colhead{$\alpha_b$} & \colhead{$\phi$} & \colhead{$M^*$} & \colhead{$\alpha$} & \colhead{$\phi$}
    }
\startdata
Clump A & $-16.98^{+0.56}_{-0.62}$ & $-1.73^{+0.21}_{-0.30}$ & $-20.65^{+0.74}_{-1.07}$ & $-0.93^{+0.45}_{-0.35}$ & $33.61^{+24.80}_{-20.58}$ & $-22.22^{+0.69}_{-0.53}$ & $-1.45^{+0.07}_{-0.07}$ & $5.99^{+3.95}_{-2.24}$ \\
A2147S & $-17.26^{+0.39}_{-0.49}$ & $-1.67^{+0.16}_{-0.21}$ & $-20.93^{+0.45}_{-0.61}$ & $-0.88^{+0.30}_{-0.30}$ & $53.82^{+28.57}_{-23.19}$ & $-22.51^{+0.46}_{-0.34}$ & $-1.47^{+0.05}_{-0.05}$ & $7.08^{+2.91}_{-1.97}$ \\
A2147E & $-17.43^{+0.59}_{-0.64}$ & $-1.77^{+0.20}_{-0.25}$ & $-21.58^{+0.86}_{-0.84}$ & $-1.05^{+0.33}_{-0.24}$ & $22.57^{+22.23}_{-11.74}$ & $-22.57^{+0.51}_{-0.31}$ & $-1.47^{+0.06}_{-0.06}$ & $5.09^{+2.26}_{-1.66}$ \\
A2147N & $-17.44^{+0.33}_{-0.48}$ & $-1.67^{+0.15}_{-0.22}$ & $-20.82^{+0.61}_{-0.87}$ & $-0.86^{+0.38}_{-0.40}$ & $66.90^{+32.08}_{-34.93}$ & $-22.64^{+0.42}_{-0.26}$ & $-1.51^{+0.04}_{-0.05}$ & $7.02^{+2.49}_{-1.87}$ \\
A2152 & $-17.63^{+1.74}_{-0.80}$ & $-1.65^{+0.25}_{-0.35}$ & $-20.78^{+1.14}_{-1.21}$ & $-1.18^{+0.93}_{-0.37}$ & $12.56^{+14.93}_{-8.86}$ & $-21.80^{+1.01}_{-0.81}$ & $-1.56^{+0.07}_{-0.07}$ & $3.51^{+3.28}_{-1.59}$ \\
A2152S & $-17.16^{+0.67}_{-0.72}$ & $-1.95^{+0.21}_{-0.29}$ & $-20.83^{+1.27}_{-1.13}$ & $-0.91^{+0.57}_{-0.36}$ & $13.37^{+12.90}_{-7.95}$ & $-21.74^{+1.00}_{-0.86}$ & $-1.67^{+0.11}_{-0.11}$ & $1.59^{+1.70}_{-0.90}$ \\
A2151S & $-16.41^{+0.99}_{-1.39}$ & $-1.09^{+0.89}_{-0.42}$ & $-18.64^{+1.66}_{-1.71}$ & $-0.78^{+1.03}_{-0.60}$ & $26.81^{+37.33}_{-17.74}$ & $-20.99^{+0.73}_{-1.19}$ & $-1.46^{+0.13}_{-0.11}$ & $4.51^{+3.71}_{-2.46}$ \\
A2151C & $-17.35^{+1.46}_{-0.72}$ & $-1.43^{+0.37}_{-0.26}$ & $-22.43^{+0.71}_{-0.42}$ & $-1.15^{+0.27}_{-0.13}$ & $20.93^{+19.03}_{-7.46}$ & $-22.69^{+0.38}_{-0.23}$ & $-1.28^{+0.06}_{-0.05}$ & $13.41^{+4.18}_{-3.21}$ \\
A2151E & $-16.55^{+0.84}_{-0.67}$ & $-1.18^{+0.71}_{-0.41}$ & $-20.97^{+0.77}_{-1.13}$ & $-0.45^{+0.59}_{-0.44}$ & $37.06^{+16.23}_{-18.21}$ & $-21.93^{+0.94}_{-0.72}$ & $-0.88^{+0.35}_{-0.19}$ & $19.69^{+16.63}_{-8.13}$ \\
A2151N & $-17.69^{+0.39}_{-0.42}$ & $-1.46^{+0.12}_{-0.14}$ & $-21.54^{+0.61}_{-0.65}$ & $-0.43^{+0.46}_{-0.37}$ & $41.60^{+15.43}_{-13.95}$ & $-22.69^{+0.41}_{-0.23}$ & $-1.31^{+0.12}_{-0.11}$ & $7.32^{+3.96}_{-2.82}$ \\
Clump B & $-16.46^{+0.99}_{-1.26}$ & $-1.73^{+0.55}_{-0.36}$ & $-16.72^{+1.01}_{-2.42}$ & $0.32^{+0.50}_{-0.96}$ & $18.09^{+31.56}_{-13.54}$ & $-20.58^{+0.43}_{-0.82}$ & $-1.78^{+0.29}_{-0.21}$ & $0.78^{+1.25}_{-0.63}$ \\
\hline
A2147 (Composite) & $-17.32^{+0.33}_{-0.59}$ & $-1.68^{+0.15}_{-0.18}$ & $-21.12^{+0.52}_{-0.74}$ & $-0.97^{+0.25}_{-0.34}$ & $85.55^{+26.85}_{-36.94}$ & $-22.69^{+0.33}_{-0.22}$ & $-1.45^{+0.04}_{-0.04}$ & $12.54^{+3.71}_{-2.71}$ \\
A2151 (Composite) & $-17.92^{+0.38}_{-0.53}$ & $-1.49^{+0.13}_{-0.14}$ & $-22.00^{+0.61}_{-0.59}$ & $-0.86^{+0.26}_{-0.31}$ & $74.40^{+28.72}_{-27.41}$ & $-22.78^{+0.27}_{-0.16}$ & $-1.22^{+0.06}_{-0.06}$ & $27.62^{+7.34}_{-5.87}$ \\
A2152 (Composite) & $-17.94^{+0.81}_{-0.57}$ & $-1.75^{+0.15}_{-0.24}$ & $-21.22^{+0.90}_{-0.92}$ & $-0.96^{+0.55}_{-0.44}$ & $19.60^{+15.55}_{-12.72}$ & $-22.24^{+0.82}_{-0.54}$ & $-1.59^{+0.06}_{-0.07}$ & $3.28^{+2.29}_{-1.30}$ \\
\hline
Net RS & $-17.38^{+0.48}_{-0.53}$ & $-1.84^{+0.20}_{-0.21}$ & $-22.10^{+0.51}_{-0.50}$ & $-1.20^{+0.13}_{-0.12}$ & $86.70^{+32.15}_{-30.24}$ & $-22.78^{+0.25}_{-0.15}$ & $-1.38^{+0.03}_{-0.03}$ & $37.72^{+7.90}_{-5.75}$ \\
Net BC & $-18.60^{+0.54}_{-0.41}$ & $-1.91^{+0.15}_{-0.16}$ & $-21.58^{+0.71}_{-0.70}$ & $-1.04^{+0.41}_{-0.39}$ & $37.07^{+30.69}_{-19.73}$ & $-22.40^{+0.79}_{-0.43}$ & $-1.76^{+0.05}_{-0.05}$ & $4.31^{+3.49}_{-1.58}$ \\
Net ALL & $-17.89^{+0.43}_{-3.51}$ & $-1.93^{+0.38}_{-0.18}$ & $-22.19^{+0.56}_{-0.49}$ & $-1.25^{+0.13}_{-0.18}$ & $98.64^{+28.59}_{-27.79}$ & $-22.87^{+0.18}_{-0.10}$ & $-1.46^{+0.03}_{-0.03}$ & $39.47^{+7.26}_{-5.89}$ \\
\enddata    \tablecomments{Unless specified otherwise, the reported luminosity functions are for RS galaxies and the counts have been normalized to the total number of galaxies within $1\text{ Mpc}$, rather than their density.}
    \digitalasset
\end{deluxetable*}

\clearpage

\bibliography{PASPsample701}{}

@ARTICLE{1996A&AS..117..393B,
       author = {{Bertin}, E. and {Arnouts}, S.},
        title = "{SExtractor: Software for source extraction.}",
      journal = {\aaps},
         year = "1996",
        month = "Jun",
       volume = {117},
        pages = {393-404},
          doi = {10.1051/aas:1996164},
       adsurl = {https://ui.adsabs.harvard.edu/abs/1996A&AS..117..393B}
}

@article{kravtsov_formation_2012,
  title = {Formation of {Galaxy} {Clusters}},
  volume = {50},
  issn = {0066-4146},
  url = {https://scixplorer.org/abs/2012ARA&A..50..353K},
  doi = {10.1146/annurev-astro-081811-125502},
  urldate = {2026-12-02},
  journal = {Annual Review of Astronomy and Astrophysics},
  publisher = {AnRev},
  author = {Kravtsov, Andrey V. and Borgani, Stefano},
  month = sep,
  year = {2012},
  note = {ADS Bibcode: 2012ARA\&A..50..353K},
  pages = {353--409},
}

@ARTICLE{2025ApJ...989L...2E,
       author = {{Englert}, Anthony M. and {Dell'Antonio}, Ian and {Montes}, Mireia},
        title = "{The Intracluster Light of Abell 3667: Unveiling an Optical Bridge in LSST Precursor Data}",
      journal = {\apjl},
         year = 2025,
        month = aug,
       volume = {989},
       number = {1},
          eid = {L2},
        pages = {L2},
          doi = {10.3847/2041-8213/ade8f1},
archivePrefix = {arXiv},
       eprint = {2505.23551},
 primaryClass = {astro-ph.CO},
       adsurl = {https://scixplorer.org/abs/2025ApJ...989L...2E}
}

@article{watson_deep_2026,
  title = {Deep {Chandra} {X}-{Ray} {Observations} of {A2029}: {The} {Merger} {History} of a {Relaxed}, {Strong} {Cool} {Core} {Cluster}},
  volume = {996},
  issn = {0004-637X},
  shorttitle = {Deep {Chandra} {X}-{Ray} {Observations} of {A2029}},
  url = {https://scixplorer.org/abs/2026ApJ...996..106W},
  doi = {10.3847/1538-4357/ae2026},
  urldate = {2026-12-02},
  journal = {The Astrophysical Journal},
  publisher = {IOP},
  author = {Watson, Courtney B. and Blanton, Elizabeth L. and Randall, Scott W. and Clarke, Tracy E. and ZuHone, John A.},
  month = jan,
  year = {2026},
  note = {ADS Bibcode: 2026ApJ...996..106W},
  pages = {106},
}

@article{mulroy_locuss_2019,
  title = {{LoCuSS}: scaling relations between galaxy cluster mass, gas, and stellar content},
  volume = {484},
  issn = {0035-8711},
  shorttitle = {{LoCuSS}},
  url = {https://ui.adsabs.harvard.edu/abs/2019MNRAS.484...60M},
  doi = {10.1093/mnras/sty3484},
  urldate = {2026-09-15},
  journal = {Monthly Notices of the Royal Astronomical Society},
  publisher = {OUP},
  author = {Mulroy, Sarah L. and Farahi, Arya and Evrard, August E. and Smith, Graham P. and Finoguenov, Alexis and O'Donnell, Christine and Marrone, Daniel P. and Abdulla, Zubair and Bourdin, Hervé and Carlstrom, John E. and Démoclès, Jessica and Haines, Chris P. and Martino, Rossella and Mazzotta, Pasquale and McGee, Sean L. and Okabe, Nobuhiro},
  month = mar,
  year = {2019},
  note = {ADS Bibcode: 2019MNRAS.484...60M},
  pages = {60--80},
}

@article{mantz_weighing_2016,
  title = {Weighing the giants– {V}. {Galaxy} cluster scaling relations},
  volume = {463},
  issn = {0035-8711},
  url = {https://doi.org/10.1093/mnras/stw2250},
  doi = {10.1093/mnras/stw2250},
  number = {4},
  urldate = {2026-12-02},
  journal = {Monthly Notices of the Royal Astronomical Society},
  author = {Mantz, Adam B. and Allen, Steven W. and Morris, R. Glenn and von der Linden, Anja and Applegate, Douglas E. and Kelly, Patrick L. and Burke, David L. and Donovan, David and Ebeling, Harald},
  month = dec,
  year = {2016},
  pages = {3582--3603},
}

@article{kodama_down-sizing_2004,
  title = {Down-sizing in galaxy formation at z ∼ 1 in the {Subaru}/{XMM}-{Newton} {Deep} {Survey} ({SXDS})},
  volume = {350},
  issn = {0035-8711},
  url = {https://doi.org/10.1111/j.1365-2966.2004.07711.x},
  doi = {10.1111/j.1365-2966.2004.07711.x},
  number = {3},
  urldate = {2026-12-02},
  journal = {Monthly Notices of the Royal Astronomical Society},
  author = {Kodama, Tadayuki and Yamada, Toru and Akiyama, Masayuki and Aoki, Kentaro and Doi, Mamoru and Furusawa, Hisanori and Fuse, Tetsuharu and Imanishi, Masatoshi and Ishida, Cathy and Iye, Masanori and Kajisawa, Masaru and Karoji, Hiroshi and Kobayashi, Naoto and Komiyama, Yutaka and Kosugi, George and Maeda, Yoshitomo and Miyazaki, Satoshi and Mizumoto, Yoshihiko and Morokuma, Tomoki and Nakata, Fumiaki and Noumaru, Junichi and Ogasawara, Ryusuke and Ouchi, Masami and Sasaki, Toshiyuki and Sekiguchi, Kazuhiro and Shimasaku, Kazuhiro and Simpson, Chris and Takata, Tadafumi and Tanaka, Ichi and Ueda, Yoshihiro and Yasuda, Naoki and Yoshida, Michitoshi},
  month = may,
  year = {2004},
  pages = {1005--1014},
}

@article{de_lucia_build-up_2007,
  title = {The build-up of the colour–magnitude relation in galaxy clusters since z∼ 0.8},
  volume = {374},
  issn = {0035-8711},
  url = {https://doi.org/10.1111/j.1365-2966.2006.11199.x},
  doi = {10.1111/j.1365-2966.2006.11199.x},
  number = {3},
  urldate = {2026-12-02},
  journal = {Monthly Notices of the Royal Astronomical Society},
  author = {De Lucia, Gabriella and Poggianti, Bianca M. and Aragón-Salamanca, Alfonso and White, Simon D. M. and Zaritsky, Dennis and Clowe, Douglas and Halliday, Claire and Jablonka, Pascale and Von Der Linden, Anja and Milvang-Jensen, Bo and Pelló, Roser and Rudnick, Gregory and Saglia, Roberto P. and Simard, Luc},
  month = jan,
  year = {2007},
  pages = {809--822},
}

@article{valentinuzzi_red-sequence_2011,
  title = {The red-sequence of 72 {WINGS} local galaxy clusters},
  volume = {536},
  copyright = {© ESO, 2011},
  issn = {0004-6361, 1432-0746},
  url = {https://www.aanda.org/articles/aa/abs/2011/12/aa17522-11/aa17522-11.html},
  doi = {10.1051/0004-6361/201117522},
  language = {en},
  urldate = {2025-11-22},
  journal = {Astronomy \& Astrophysics},
  publisher = {EDP Sciences},
  author = {Valentinuzzi, T. and Poggianti, B. M. and Fasano, G. and D’Onofrio, M. and Moretti, A. and Ramella, M. and Biviano, A. and Fritz, J. and Varela, J. and Bettoni, D. and Vulcani, B. and Moles, M. and Couch, W. J. and Dressler, A. and Kjærgaard, P. and Omizzolo, A. and Cava, A.},
  month = dec,
  year = {2011},
  pages = {A34},
}

@article{moretti_galaxy_2015,
  title = {Galaxy luminosity functions in {WINGS} clusters},
  volume = {581},
  copyright = {© ESO, 2015},
  issn = {0004-6361, 1432-0746},
  url = {https://www.aanda.org/articles/aa/abs/2015/09/aa26080-15/aa26080-15.html},
  doi = {10.1051/0004-6361/201526080},
  language = {en},
  urldate = {2026-12-02},
  journal = {Astronomy \& Astrophysics},
  publisher = {EDP Sciences},
  author = {Moretti, A. and Bettoni, D. and Poggianti, B. M. and Fasano, G. and Varela, J. and D’Onofrio, M. and Vulcani, B. and Cava, A. and Fritz, J. and Couch, W. J. and Moles, M. and Kjærgaard, P.},
  month = sep,
  year = {2015},
  pages = {A11},
}

@article{balogh_origin_2000,
  title = {The {Origin} of {Star} {Formation} {Gradients} in {Rich} {Galaxy} {Clusters}},
  volume = {540},
  issn = {0004-637X},
  url = {https://scixplorer.org/abs/2000ApJ...540..113B},
  doi = {10.1086/309323},
  urldate = {2026-12-02},
  journal = {The Astrophysical Journal},
  publisher = {IOP},
  author = {Balogh, Michael L. and Navarro, Julio F. and Morris, Simon L.},
  month = sep,
  year = {2000},
  note = {ADS Bibcode: 2000ApJ...540..113B},
  pages = {113--121},
}

@article{lagana_star-formation_2018,
  title = {Star-formation rates of cluster galaxies: nature versus nurture},
  volume = {475},
  issn = {0035-8711},
  shorttitle = {Star-formation rates of cluster galaxies},
  url = {https://scixplorer.org/abs/2018MNRAS.475..523L},
  doi = {10.1093/mnras/stx3210},
  urldate = {2026-12-02},
  journal = {Monthly Notices of the Royal Astronomical Society},
  publisher = {OUP},
  author = {Laganá, Tatiana F. and Ulmer, M. P.},
  month = mar,
  year = {2018},
  note = {ADS Bibcode: 2018MNRAS.475..523L},
  pages = {523--531},
}

@article{mercurio_shapley_2006,
  title = {Shapley {Optical} {Survey} - {I}. {Luminosity} functions in the supercluster environment},
  volume = {368},
  issn = {0035-8711},
  url = {https://scixplorer.org/abs/2006MNRAS.368..109M},
  doi = {10.1111/j.1365-2966.2006.10106.x},
  urldate = {2026-12-02},
  journal = {Monthly Notices of the Royal Astronomical Society},
  publisher = {OUP},
  author = {Mercurio, A. and Merluzzi, P. and Haines, C. P. and Gargiulo, A. and Krusanova, N. and Busarello, G. and La Barbera, F. and Capaccioli, M. and Covone, G.},
  month = may,
  year = {2006},
  note = {ADS Bibcode: 2006MNRAS.368..109M},
  pages = {109--120},
}

@article{merluzzi_access_2010,
  title = {{ACCESS}: {NIR} luminosity function and stellar mass function of galaxies in the {Shapley} supercluster environment},
  volume = {402},
  issn = {0035-8711},
  shorttitle = {{ACCESS}},
  url = {https://ui.adsabs.harvard.edu/abs/2010MNRAS.402..753M},
  doi = {10.1111/j.1365-2966.2009.15929.x},
  urldate = {2026-09-15},
  journal = {Monthly Notices of the Royal Astronomical Society},
  publisher = {OUP},
  author = {Merluzzi, P. and Mercurio, A. and Haines, C. P. and Smith, R. J. and Busarello, G. and Lucey, J. R.},
  month = feb,
  year = {2010},
  note = {ADS Bibcode: 2010MNRAS.402..753M},
  pages = {753--766},
}

@article{hatamkhani_k_2024,
  title = {The {K} s -band {Luminosity} {Function} of the {Rich} {Cluster} {VC04} in the {Vela} {Supercluster}},
  volume = {972},
  issn = {0004-637X},
  url = {https://ui.adsabs.harvard.edu/abs/2024ApJ...972...57H},
  doi = {10.3847/1538-4357/ad5a90},
  urldate = {2026-09-15},
  journal = {The Astrophysical Journal},
  publisher = {IOP},
  author = {Hatamkhani, N. and Kraan-Korteweg, R. C. and Blyth, S. L. and Skelton, R. E.},
  month = sep,
  year = {2024},
  note = {ADS Bibcode: 2024ApJ...972...57H},
  pages = {57},
}

@article{lan_galaxy_2016,
  title = {The galaxy luminosity function in groups and clusters: the faint-end upturn and the connection to the field luminosity function},
  volume = {459},
  issn = {0035-8711},
  shorttitle = {The galaxy luminosity function in groups and clusters},
  url = {https://doi.org/10.1093/mnras/stw898},
  doi = {10.1093/mnras/stw898},
  number = {4},
  urldate = {2026-10-31},
  journal = {Monthly Notices of the Royal Astronomical Society},
  author = {Lan, Ting-Wen and Ménard, Brice and Mo, Houjun},
  month = jul,
  year = {2016},
  pages = {3998--4019},
}

@article{boue_optical_2008,
  title = {An optical view of the filament region of {Abell} 85},
  volume = {489},
  issn = {0004-6361},
  url = {https://scixplorer.org/abs/2008A&A...489...11B},
  doi = {10.1051/0004-6361:20078972},
  urldate = {2026-12-02},
  journal = {Astronomy and Astrophysics},
  publisher = {EDP},
  author = {Boué, G. and Durret, F. and Adami, C. and Mamon, G. A. and Ilbert, O. and Cayatte, V.},
  month = oct,
  year = {2008},
  note = {ADS Bibcode: 2008A\&A...489...11B},
  pages = {11--22},
}

@article{agulli_deep_2016,
  title = {Deep spectroscopy of nearby galaxy clusters - {I}. {Spectroscopic} luminosity function of {Abell} 85},
  volume = {458},
  issn = {0035-8711},
  url = {https://scixplorer.org/abs/2016MNRAS.458.1590A},
  doi = {10.1093/mnras/stw422},
  urldate = {2026-12-02},
  journal = {Monthly Notices of the Royal Astronomical Society},
  publisher = {OUP},
  author = {Agulli, I. and Aguerri, J. A. L. and Sánchez-Janssen, R. and Dalla Vecchia, C. and Diaferio, A. and Barrena, R. and Dominguez Palmero, L. and Yu, H.},
  month = may,
  year = {2016},
  note = {ADS Bibcode: 2016MNRAS.458.1590A},
  pages = {1590--1603},
}

@article{sohn_velocity_2017,
  title = {The {Velocity} {Dispersion} {Function} of {Very} {Massive} {Galaxy} {Clusters}: {Abell} 2029 and {Coma}},
  volume = {229},
  issn = {0067-0049},
  shorttitle = {The {Velocity} {Dispersion} {Function} of {Very} {Massive} {Galaxy} {Clusters}},
  url = {https://scixplorer.org/abs/2017ApJS..229...20S},
  doi = {10.3847/1538-4365/aa653e},
  urldate = {2026-12-02},
  journal = {The Astrophysical Journal Supplement Series},
  publisher = {IOP},
  author = {Sohn, Jubee and Geller, Margaret J. and Zahid, H. Jabran and Fabricant, Daniel G. and Diaferio, Antonaldo and Rines, Kenneth J.},
  month = apr,
  year = {2017},
  note = {ADS Bibcode: 2017ApJS..229...20S},
  pages = {20},
}

@article{moster_cosmic_2011,
  title = {A {Cosmic} {Variance} {Cookbook}},
  volume = {731},
  issn = {0004-637X},
  url = {https://scixplorer.org/abs/2011ApJ...731..113M},
  doi = {10.1088/0004-637X/731/2/113},
  urldate = {2026-12-02},
  journal = {The Astrophysical Journal},
  publisher = {IOP},
  author = {Moster, Benjamin P. and Somerville, Rachel S. and Newman, Jeffrey A. and Rix, Hans-Walter},
  month = apr,
  year = {2011},
  note = {ADS Bibcode: 2011ApJ...731..113M},
  pages = {113},
}

@article{somerville_cosmic_2004,
  title = {Cosmic {Variance} in the {Great} {Observatories} {Origins} {Deep} {Survey}},
  volume = {600},
  issn = {0004-637X},
  url = {https://scixplorer.org/abs/2004ApJ...600L.171S},
  doi = {10.1086/378628},
  urldate = {2026-12-02},
  journal = {The Astrophysical Journal Letters},
  publisher = {IOP},
  author = {Somerville, Rachel S. and Lee, Kyoungsoo and Ferguson, Henry C. and Gardner, Jonathan P. and Moustakas, Leonidas A. and Giavalisco, Mauro},
  month = jan,
  year = {2004},
  note = {ADS Bibcode: 2004ApJ...600L.171S},
  pages = {L171--L174},
}

@ARTICLE{LVIII,
       author = {{Englert}, Anthony M. and {Fu}, Shenming and {Dell'Antonio}, Ian and {Abdullah}, Mohamed H. and {Abdulshafy}, Shrouk and {Aljamal}, Eddie and {Black}, William K. and {Chidester}, Nicole and {Clowe}, Doug and {Cooper}, M.~C. and et al.},
        title = "{LoVoCCS. III. Third Generation Pipeline \& The Hercules Supercluster}",
      journal = {arXiv e-prints},
         year = 2026,
        month = jul,
          eid = {arXiv:2607.16417},
        pages = {arXiv:2607.16417},
          doi = {10.48550/arXiv.2607.16417},
archivePrefix = {arXiv},
       eprint = {2607.16417},
 primaryClass = {astro-ph.GA},
       adsurl = {https://scixplorer.org/abs/2026arXiv260716417E}
}

@ARTICLE{LVI,
       author = {{Fu}, Shenming and {Dell'Antonio}, Ian and {Chary}, Ranga-Ram and {Clowe}, Douglas and {Cooper}, M.~C. and {Donahue}, Megan and {Evrard}, August and {Lacy}, Mark and {Lauer}, Tod and {Liu}, Binyang and et al.},
        title = "{LoVoCCS. I. Survey Introduction, Data Processing Pipeline, and Early Science Results}",
      journal = {\apj},
         year = 2022,
        month = jul,
       volume = {933},
       number = {1},
          eid = {84},
        pages = {84},
          doi = {10.3847/1538-4357/ac68e8},
       adsurl = {https://scixplorer.org/abs/2022ApJ...933...84F}
}

@ARTICLE{LVII,
       author = {{Fu}, Shenming and {Dell'Antonio}, Ian and {Escalante}, Zacharias and {Nelson}, Jessica and {Englert}, Anthony and {Helhoski}, S{\o}ren and {Shinde}, Rahul and {Brockland}, Julia and {LaDuca}, Philip and {Larkin}, Christelyn and et al.},
        title = "{LoVoCCS. II. Weak Lensing Mass Distributions, Red-sequence Galaxy Distributions, and Their Alignment with the Brightest Cluster Galaxy in 58 Nearby X-Ray-luminous Galaxy Clusters}",
      journal = {\apj},
         year = 2024,
        month = oct,
       volume = {974},
       number = {1},
          eid = {69},
        pages = {69},
          doi = {10.3847/1538-4357/ad67c6},
archivePrefix = {arXiv},
       eprint = {2402.10337},
 primaryClass = {astro-ph.CO},
       adsurl = {https://scixplorer.org/abs/2024ApJ...974...69F}
}

@article{monteiro-oliveira_unveiling_2022,
  title = {Unveiling the internal structure of the {Hercules} supercluster},
  volume = {509},
  issn = {0035-8711},
  url = {https://scixplorer.org/abs/2022MNRAS.509.3470M},
  doi = {10.1093/mnras/stab3225},
  urldate = {2026-12-02},
  journal = {Monthly Notices of the Royal Astronomical Society},
  publisher = {OUP},
  author = {Monteiro-Oliveira, R. and Morell, D. F. and Sampaio, V. M. and Ribeiro, A. L. B. and de Carvalho, R. R.},
  month = jan,
  year = {2022},
  note = {ADS Bibcode: 2022MNRAS.509.3470M},
  pages = {3470--3487},
}

@article{golini_how_2026,
  title = {How {Sky} {Subtraction} {Scales} {Affect} {Intracluster} {Light} {Measurements}},
  volume = {10},
  issn = {2515-5172},
  url = {https://doi.org/10.3847/2515-5172/aebc8b},
  doi = {10.3847/2515-5172/aebc8b},
  language = {en},
  number = {11},
  urldate = {2026-12-02},
  journal = {Research Notes of the AAS},
  publisher = {The American Astronomical Society},
  author = {Golini, Giulia and Brough, Sarah and Montes, Mireia and Watkins, Aaron},
  month = nov,
  year = {2026},
  pages = {316},
}

@article{kang_forecasting_2026,
  title = {Forecasting {Studies} of {Intracluster} {Light} in {Galaxy} {Groups} and {Clusters} with the {Rubin} {Observatory}},
  volume = {10},
  issn = {2515-5172},
  url = {https://doi.org/10.3847/2515-5172/ae7b34},
  doi = {10.3847/2515-5172/ae7b34},
  language = {en},
  number = {6},
  urldate = {2026-12-02},
  journal = {Research Notes of the AAS},
  publisher = {The American Astronomical Society},
  author = {Kang, Kailin and McDonald, Michael},
  month = jun,
  year = {2026},
  pages = {156},
}

@article{watkins_strategies_2024,
  title = {Strategies for optimal sky subtraction in the low surface brightness regime},
  volume = {528},
  issn = {0035-8711},
  url = {https://scixplorer.org/abs/2024MNRAS.528.4289W},
  doi = {10.1093/mnras/stae236},
  urldate = {2026-12-02},
  journal = {Monthly Notices of the Royal Astronomical Society},
  publisher = {OUP},
  author = {Watkins, Aaron E. and Kaviraj, Sugata and Collins, Chris C. and Knapen, Johan H. and Kelvin, Lee S. and Duc, Pierre-Alain and Román, Javier and Mihos, J. Christopher},
  month = mar,
  year = {2024},
  note = {ADS Bibcode: 2024MNRAS.528.4289W},
  pages = {4289--4306},
}

@article{planck_collaboration_planck_2014,
  title = {Planck 2013 results. {XI}. {All}-sky model of thermal dust emission},
  volume = {571},
  issn = {0004-6361},
  url = {https://scixplorer.org/abs/2014A&A...571A..11P},
  doi = {10.1051/0004-6361/201323195},
  urldate = {2026-12-02},
  journal = {Astronomy and Astrophysics},
  publisher = {EDP},
  author = {{Planck Collaboration} and Abergel, A. and Ade, P. A. R. and Aghanim, N. and Alves, M. I. R. and Aniano, G. and Armitage-Caplan, C. and Arnaud, M. and Ashdown, M. and Atrio-Barandela, F. and Aumont, J. and Baccigalupi, C. and Banday, A. J. and Barreiro, R. B. and Bartlett, J. G. and Battaner, E. and Benabed, K. and Benoît, A. and Benoit-Lévy, A. and Bernard, J.-P. and Bersanelli, M. and Bielewicz, P. and Bobin, J. and Bock, J. J. and Bonaldi, A. and Bond, J. R. and Borrill, J. and Bouchet, F. R. and Boulanger, F. and Bridges, M. and Bucher, M. and Burigana, C. and Butler, R. C. and Cardoso, J.-F. and Catalano, A. and Chamballu, A. and Chary, R.-R. and Chiang, H. C. and Chiang, L.-Y. and Christensen, P. R. and Church, S. and Clemens, M. and Clements, D. L. and Colombi, S. and Colombo, L. P. L. and Combet, C. and Couchot, F. and Coulais, A. and Crill, B. P. and Curto, A. and Cuttaia, F. and Danese, L. and Davies, R. D. and Davis, R. J. and de Bernardis, P. and de Rosa, A. and de Zotti, G. and Delabrouille, J. and Delouis, J.-M. and Désert, F.-X. and Dickinson, C. and Diego, J. M. and Dole, H. and Donzelli, S. and Doré, O. and Douspis, M. and Draine, B. T. and Dupac, X. and Efstathiou, G. and Enßlin, T. A. and Eriksen, H. K. and Falgarone, E. and Finelli, F. and Forni, O. and Frailis, M. and Fraisse, A. A. and Franceschi, E. and Galeotta, S. and Ganga, K. and Ghosh, T. and Giard, M. and Giardino, G. and Giraud-Héraud, Y. and González-Nuevo, J. and Górski, K. M. and Gratton, S. and Gregorio, A. and Grenier, I. A. and Gruppuso, A. and Guillet, V. and Hansen, F. K. and Hanson, D. and Harrison, D. L. and Helou, G. and Henrot-Versillé, S. and Hernández-Monteagudo, C. and Herranz, D. and Hildebrandt, S. R. and Hivon, E. and Hobson, M. and Holmes, W. A. and Hornstrup, A. and Hovest, W. and Huffenberger, K. M. and Jaffe, A. H. and Jaffe, T. R. and Jewell, J. and Joncas, G. and Jones, W. C. and Juvela, M. and Keihänen, E. and Keskitalo, R. and Kisner, T. S. and Knoche, J. and Knox, L. and Kunz, M. and Kurki-Suonio, H. and Lagache, G. and Lähteenmäki, A. and Lamarre, J.-M. and Lasenby, A. and Laureijs, R. J. and Lawrence, C. R. and Leonardi, R. and León-Tavares, J. and Lesgourgues, J. and Levrier, F. and Liguori, M. and Lilje, P. B. and Linden-Vørnle, M. and López-Caniego, M. and Lubin, P. M. and Macías-Pérez, J. F. and Maffei, B. and Maino, D. and Mandolesi, N. and Maris, M. and Marshall, D. J. and Martin, P. G. and Martínez-González, E. and Masi, S. and Massardi, M. and Matarrese, S. and Matthai, F. and Mazzotta, P. and McGehee, P. and Melchiorri, A. and Mendes, L. and Mennella, A. and Migliaccio, M. and Mitra, S. and Miville-Deschênes, M.-A. and Moneti, A. and Montier, L. and Morgante, G. and Mortlock, D. and Munshi, D. and Murphy, J. A. and Naselsky, P. and Nati, F. and Natoli, P. and Netterfield, C. B. and Nørgaard-Nielsen, H. U. and Noviello, F. and Novikov, D. and Novikov, I. and Osborne, S. and Oxborrow, C. A. and Paci, F. and Pagano, L. and Pajot, F. and Paladini, R. and Paoletti, D. and Pasian, F. and Patanchon, G. and Perdereau, O. and Perotto, L. and Perrotta, F. and Piacentini, F. and Piat, M. and Pierpaoli, E. and Pietrobon, D. and Plaszczynski, S. and Pointecouteau, E. and Polenta, G. and Ponthieu, N. and Popa, L. and Poutanen, T. and Pratt, G. W. and Prézeau, G. and Prunet, S. and Puget, J.-L. and Rachen, J. P. and Reach, W. T. and Rebolo, R. and Reinecke, M. and Remazeilles, M. and Renault, C. and Ricciardi, S. and Riller, T.},
  month = nov,
  year = {2014},
  note = {ADS Bibcode: 2014A\&A...571A..11P},
  pages = {A11},
}

@article{abazajian_second_2004,
  title = {The {Second} {Data} {Release} of the {Sloan} {Digital} {Sky} {Survey}},
  volume = {128},
  issn = {0004-6256},
  url = {https://scixplorer.org/abs/2004AJ....128..502A},
  doi = {10.1086/421365},
  urldate = {2026-12-02},
  journal = {The Astronomical Journal},
  publisher = {IOP},
  author = {Abazajian, Kevork and Adelman-McCarthy, Jennifer K. and Agüeros, Marcel A. and Allam, Sahar S. and Anderson, Kurt and Anderson, Scott F. and Annis, James and Bahcall, Neta A. and Baldry, Ivan K. and Bastian, Steven and Berlind, Andreas and Bernardi, Mariangela and Blanton, Michael R. and Bochanski, Jr., John J. and Boroski, William N. and Briggs, John W. and Brinkmann, J. and Brunner, Robert J. and Budavári, Tamás and Carey, Larry N. and Carliles, Samuel and Castander, Francisco J. and Connolly, A. J. and Csabai, István and Doi, Mamoru and Dong, Feng and Eisenstein, Daniel J. and Evans, Michael L. and Fan, Xiaohui and Finkbeiner, Douglas P. and Friedman, Scott D. and Frieman, Joshua A. and Fukugita, Masataka and Gal, Roy R. and Gillespie, Bruce and Glazebrook, Karl and Gray, Jim and Grebel, Eva K. and Gunn, James E. and Gurbani, Vijay K. and Hall, Patrick B. and Hamabe, Masaru and Harris, Frederick H. and Harris, Hugh C. and Harvanek, Michael and Heckman, Timothy M. and Hendry, John S. and Hennessy, Gregory S. and Hindsley, Robert B. and Hogan, Craig J. and Hogg, David W. and Holmgren, Donald J. and Ichikawa, Shin-ichi and Ichikawa, Takashi and Ivezić, Željko and Jester, Sebastian and Johnston, David E. and Jorgensen, Anders M. and Kent, Stephen M. and Kleinman, S. J. and Knapp, G. R. and Kniazev, Alexei Yu. and Kron, Richard G. and Krzesinski, Jurek and Kunszt, Peter Z. and Kuropatkin, Nickolai and Lamb, Donald Q. and Lampeitl, Hubert and Lee, Brian C. and Leger, R. French and Li, Nolan and Lin, Huan and Loh, Yeong-Shang and Long, Daniel C. and Loveday, Jon and Lupton, Robert H. and Malik, Tanu and Margon, Bruce and Matsubara, Takahiko and McGehee, Peregrine M. and McKay, Timothy A. and Meiksin, Avery and Munn, Jeffrey A. and Nakajima, Reiko and Nash, Thomas and Neilsen, Jr., Eric H. and Newberg, Heidi Jo and Newman, Peter R. and Nichol, Robert C. and Nicinski, Tom and Nieto-Santisteban, Maria and Nitta, Atsuko and Okamura, Sadanori and O'Mullane, William and Ostriker, Jeremiah P. and Owen, Russell and Padmanabhan, Nikhil and Peoples, John and Pier, Jeffrey R. and Pope, Adrian C. and Quinn, Thomas R. and Richards, Gordon T. and Richmond, Michael W. and Rix, Hans-Walter and Rockosi, Constance M. and Schlegel, David J. and Schneider, Donald P. and Scranton, Ryan and Sekiguchi, Maki and Seljak, Uros and Sergey, Gary and Sesar, Branimir and Sheldon, Erin and Shimasaku, Kazu and Siegmund, Walter A. and Silvestri, Nicole M. and Smith, J. Allyn and Smolčić, Vernesa and Snedden, Stephanie A. and Stebbins, Albert and Stoughton, Chris and Strauss, Michael A. and SubbaRao, Mark and Szalay, Alexander S. and Szapudi, István and Szkody, Paula and Szokoly, Gyula P. and Tegmark, Max and Teodoro, Luis and Thakar, Aniruddha R. and Tremonti, Christy and Tucker, Douglas L. and Uomoto, Alan and Vanden Berk, Daniel E. and Vandenberg, Jan and Vogeley, Michael S. and Voges, Wolfgang and Vogt, Nicole P. and Walkowicz, Lucianne M. and Wang, Shu-i. and Weinberg, David H. and West, Andrew A. and White, Simon D. M. and Wilhite, Brian C. and Xu, Yongzhong and Yanny, Brian and Yasuda, Naoki and Yip, Ching-Wa and Yocum, D. R. and York, Donald G. and Zehavi, Idit and Zibetti, Stefano and Zucker, Daniel B.},
  month = jul,
  year = {2004},
  note = {ADS Bibcode: 2004AJ....128..502A},
  pages = {502--512},
}

@article{hashimoto_dwarf_2018,
  title = {Dwarf galaxies and cluster environments},
  volume = {481},
  issn = {0035-8711},
  url = {https://scixplorer.org/abs/2018MNRAS.481..981H},
  doi = {10.1093/mnras/sty2307},
  urldate = {2026-12-02},
  journal = {Monthly Notices of the Royal Astronomical Society},
  publisher = {OUP},
  author = {Hashimoto, Yasuhiro and Henry, J. Patrick and Böehringer, Hans},
  month = nov,
  year = {2018},
  note = {ADS Bibcode: 2018MNRAS.481..981H},
  pages = {981--999},
}

@article{hashimoto_dwarf_2022,
  title = {Dwarf galaxy luminosity functions and cluster environments},
  volume = {511},
  issn = {0035-8711},
  url = {https://scixplorer.org/abs/2022MNRAS.511.2796H},
  doi = {10.1093/mnras/stac209},
  urldate = {2026-12-02},
  journal = {Monthly Notices of the Royal Astronomical Society},
  publisher = {OUP},
  author = {Hashimoto, Yasuhiro and Böhringer, Hans and Umetsu, Keiichi},
  month = apr,
  year = {2022},
  note = {ADS Bibcode: 2022MNRAS.511.2796H},
  pages = {2796--2813},
}

@article{pimbblet_campanasaat_2002,
  title = {The {Las} {Campanas}/{AAT} {Rich} {Cluster} {Survey} - {II}. {The} environmental dependence of galaxy colours in clusters at z{\textasciitilde}0.1},
  volume = {331},
  issn = {0035-8711},
  url = {https://scixplorer.org/abs/2002MNRAS.331..333P},
  doi = {10.1046/j.1365-8711.2002.05186.x},
  urldate = {2026-12-02},
  journal = {Monthly Notices of the Royal Astronomical Society},
  publisher = {OUP},
  author = {Pimbblet, Kevin A. and Smail, Ian and Kodama, Tadayuki and Couch, Warrick J. and Edge, Alastair C. and Zabludoff, Ann I. and O'Hely, Eileen},
  month = mar,
  year = {2002},
  note = {ADS Bibcode: 2002MNRAS.331..333P},
  pages = {333--350},
}

@article{kodama_reconstructing_2001,
  title = {Reconstructing the history of star formation in rich cluster cores},
  volume = {321},
  issn = {0035-8711},
  url = {https://scixplorer.org/abs/2001MNRAS.321...18K},
  doi = {10.1046/j.1365-8711.2001.03981.x},
  urldate = {2026-12-02},
  journal = {Monthly Notices of the Royal Astronomical Society},
  publisher = {OUP},
  author = {Kodama, Tadayuki and Bower, Richard G.},
  month = feb,
  year = {2001},
  note = {ADS Bibcode: 2001MNRAS.321...18K},
  pages = {18--36},
}

@incollection{FISCHLER1987726,
title = {Random Sample Consensus: A Paradigm for Model Fitting with Applications to Image Analysis and Automated Cartography},
editor = {Martin A. Fischler and Oscar Firschein},
booktitle = {Readings in Computer Vision},
publisher = {Morgan Kaufmann},
address = {San Francisco (CA)},
pages = {726-740},
year = {1987},
isbn = {978-0-08-051581-6},
doi = {https://doi.org/10.1016/B978-0-08-051581-6.50070-2},
url = {https://www.sciencedirect.com/science/article/pii/B9780080515816500702},
author = {Martin A. Fischler and Robert C. Bolles}
}

@article{desi_collaboration_data_2026,
  title = {Data {Release} 1 of the {Dark} {Energy} {Spectroscopic} {Instrument}},
  volume = {171},
  issn = {0004-6256},
  url = {https://scixplorer.org/abs/2026AJ....171..285D},
  doi = {10.3847/1538-3881/ae4c43},
  urldate = {2026-12-02},
  journal = {The Astronomical Journal},
  publisher = {IOP},
  author = {{DESI Collaboration} and Abdul Karim, M. and Adame, A. G. and Aguado, D. and Aguilar, J. and Ahlen, S. and Alam, S. and Aldering, G. and Alexander, D. M. and Alfarsy, R. and Allen, L. and Allende Prieto, C. and Alves, O. and Anand, A. and Andrade, U. and Armengaud, E. and Avila, S. and Aviles, A. and Awan, H. and Bailey, S. and Baleato Lizancos, A. and Ballester, O. and Bault, A. and Bautista, J. and Bean, R. and Behera, J. and BenZvi, S. and Beraldo e Silva, L. and Bermejo-Climent, J. R. and Beutler, F. and Bianchi, D. and Blake, C. and Blum, R. and Bolton, A. S. and Bonici, M. and Brieden, S. and Brodzeller, A. and Brooks, D. and Buckley-Geer, E. and Burtin, E. and Byström, A. and Canning, R. and Carnero Rosell, A. and Carr, A. and Carrilho, P. and Casas, L. and Castander, F. J. and Cereskaite, R. and Cervantes-Cota, J. L. and Chaussidon, E. and Chaves-Montero, J. and Chen, S. and Chen, X. and Circosta, C. and Claybaugh, T. and Cole, S. and Cooper, A. P. and Cousinou, M.-C. and Cuceu, A. and Davis, T. M. and Dawson, K. S. and de Belsunce, R. and de la Cruz, R. and de la Macorra, A. and de Mattia, A. and Deiosso, N. and Della Costa, J. and Demina, R. and Demirbozan, U. and DeRose, J. and Dey, A. and Dey, B. and Ding, J. and Ding, Z. and Doel, P. and Douglass, K. and Dowicz, M. and Ebina, H. and Edelstein, J. and Eisenstein, D. J. and Elbers, W. and Emas, N. and Escoffier, S. and Fagrelius, P. and Fan, X. and Fanning, K. and Favole, G. and Fawcett, V. A. and Fernández-García, E. and Ferraro, S. and Findlay, N. and Font-Ribera, A. and Forero-Romero, J. E. and Forero-Sánchez, D. and Frenk, C. S. and Gänsicke, B. T. and Galbany, L. and García-Bellido, J. and Garcia-Quintero, C. and Garrison, L. H. and Gaztañaga, E. and Gil-Marín, H. and Gloudemans, A. and Gnedin, O. Y. and Gontcho A Gontcho, S. and Gonzalez, D. and Gonzalez-Morales, A. X. and Gonzalez-Perez, V. and Gordon, C. and Graur, O. and Green, D. and Gruen, D. and Gsponer, R. and Guandalin, C. and Gutierrez, G. and Guy, J. and Hahn, C. and Han, J. J. and Han, J. and He, S. and Herrera-Alcantar, H. K. and Heydenreich, S. and Honscheid, K. and Hou, J. and Howlett, C. and Huterer, D. and Iršič, V. and Ishak, M. and Jacques, A. and Jiang, L. and Jimenez, J. and Jing, Y. P. and Joachimi, B. and Joudaki, S. and Joyce, R. and Jullo, E. and Juneau, S. and Karaçaylı, N. G. and Karim, T. and Kehoe, R. and Kent, S. and Khederlarian, A. and Kirkby, D. and Kisner, T. and Kitaura, F.-S. and Kizhuprakkat, N. and Kong, H. and Koposov, S. E. and Kremin, A. and Krolewski, A. and Lahav, O. and Lai, Y. and Lamman, C. and Lan, T.-W. and Landriau, M. and Lang, D. and Lange, J. U. and Lasker, J. and Le Goff, J. M. and Le Guillou, L. and Leauthaud, A. and Levi, M. E. and Li, S. and Li, T. S. and Liu, W. and Lodha, K. and Lokken, M. and Luo, Y. and Magneville, C. and Manera, M. and Manser, C. J. and Margala, D. and Martini, P. and Maus, M. and McCullough, J. and McDonald, P. and Medina, G. E. and Medina-Varela, L. and Meisner, A. and Mena-Fernández, J. and Menegas, A. and Meneses-Rizo, J. and Mezcua, M. and Miquel, R. and Montero-Camacho, P. and Moon, J. and Moustakas, J. and Muñoz-Gutiérrez, A. and Mu noz-Santos, D. and Myers, A. D. and Myles, J. and Nadathur, S. and Najita, J. and Napolitano, L. and Newman, J. A. and Nikakhtar, F. and Nikutta, R. and Niz, G. and Noriega, H. E. and Nugent, P.},
  month = may,
  year = {2026},
  note = {ADS Bibcode: 2026AJ....171..285D},
  pages = {285},
}

@article{alam_eleventh_2015,
  title = {The {Eleventh} and {Twelfth} {Data} {Releases} of the {Sloan} {Digital} {Sky} {Survey}: {Final} {Data} from {SDSS}-{III}},
  volume = {219},
  issn = {0067-0049},
  shorttitle = {The {Eleventh} and {Twelfth} {Data} {Releases} of the {Sloan} {Digital} {Sky} {Survey}},
  url = {https://scixplorer.org/abs/2015ApJS..219...12A},
  doi = {10.1088/0067-0049/219/1/12},
  urldate = {2026-12-02},
  journal = {The Astrophysical Journal Supplement Series},
  publisher = {IOP},
  author = {Alam, Shadab and Albareti, Franco D. and Allende Prieto, Carlos and Anders, F. and Anderson, Scott F. and Anderton, Timothy and Andrews, Brett H. and Armengaud, Eric and Aubourg, Éric and Bailey, Stephen and Basu, Sarbani and Bautista, Julian E. and Beaton, Rachael L. and Beers, Timothy C. and Bender, Chad F. and Berlind, Andreas A. and Beutler, Florian and Bhardwaj, Vaishali and Bird, Jonathan C. and Bizyaev, Dmitry and Blake, Cullen H. and Blanton, Michael R. and Blomqvist, Michael and Bochanski, John J. and Bolton, Adam S. and Bovy, Jo and Shelden Bradley, A. and Brandt, W. N. and Brauer, D. E. and Brinkmann, J. and Brown, Peter J. and Brownstein, Joel R. and Burden, Angela and Burtin, Etienne and Busca, Nicolás G. and Cai, Zheng and Capozzi, Diego and Carnero Rosell, Aurelio and Carr, Michael A. and Carrera, Ricardo and Chambers, K. C. and Chaplin, William James and Chen, Yen-Chi and Chiappini, Cristina and Chojnowski, S. Drew and Chuang, Chia-Hsun and Clerc, Nicolas and Comparat, Johan and Covey, Kevin and Croft, Rupert A. C. and Cuesta, Antonio J. and Cunha, Katia and da Costa, Luiz N. and Da Rio, Nicola and Davenport, James R. A. and Dawson, Kyle S. and De Lee, Nathan and Delubac, Timothée and Deshpande, Rohit and Dhital, Saurav and Dutra-Ferreira, Letícia and Dwelly, Tom and Ealet, Anne and Ebelke, Garrett L. and Edmondson, Edward M. and Eisenstein, Daniel J. and Ellsworth, Tristan and Elsworth, Yvonne and Epstein, Courtney R. and Eracleous, Michael and Escoffier, Stephanie and Esposito, Massimiliano and Evans, Michael L. and Fan, Xiaohui and Fernández-Alvar, Emma and Feuillet, Diane and Filiz Ak, Nurten and Finley, Hayley and Finoguenov, Alexis and Flaherty, Kevin and Fleming, Scott W. and Font-Ribera, Andreu and Foster, Jonathan and Frinchaboy, Peter M. and Galbraith-Frew, J. G. and García, Rafael A. and García-Hernández, D. A. and García Pérez, Ana E. and Gaulme, Patrick and Ge, Jian and Génova-Santos, R. and Georgakakis, A. and Ghezzi, Luan and Gillespie, Bruce A. and Girardi, Léo and Goddard, Daniel and Gontcho, Satya Gontcho A. and González Hernández, Jonay I. and Grebel, Eva K. and Green, Paul J. and Grieb, Jan Niklas and Grieves, Nolan and Gunn, James E. and Guo, Hong and Harding, Paul and Hasselquist, Sten and Hawley, Suzanne L. and Hayden, Michael and Hearty, Fred R. and Hekker, Saskia and Ho, Shirley and Hogg, David W. and Holley-Bockelmann, Kelly and Holtzman, Jon A. and Honscheid, Klaus and Huber, Daniel and Huehnerhoff, Joseph and Ivans, Inese I. and Jiang, Linhua and Johnson, Jennifer A. and Kinemuchi, Karen and Kirkby, David and Kitaura, Francisco and Klaene, Mark A. and Knapp, Gillian R. and Kneib, Jean-Paul and Koenig, Xavier P. and Lam, Charles R. and Lan, Ting-Wen and Lang, Dustin and Laurent, Pierre and Le Goff, Jean-Marc and Leauthaud, Alexie and Lee, Khee-Gan and Lee, Young Sun and Licquia, Timothy C. and Liu, Jian and Long, Daniel C. and López-Corredoira, Martín and Lorenzo-Oliveira, Diego and Lucatello, Sara and Lundgren, Britt and Lupton, Robert H. and Mack, III, Claude E. and Mahadevan, Suvrath and Maia, Marcio A. G. and Majewski, Steven R. and Malanushenko, Elena and Malanushenko, Viktor and Manchado, A. and Manera, Marc and Mao, Qingqing and Maraston, Claudia and Marchwinski, Robert C. and Margala, Daniel and Martell, Sarah L. and Martig, Marie and Masters, Karen L. and Mathur, Savita and McBride, Cameron K. and McGehee, Peregrine M. and McGreer, Ian D. and McMahon, Richard G. and Ménard, Brice and Menzel, Marie-Luise and Merloni, Andrea and Mészáros, Szabolcs and Miller, Adam A. and Miralda-Escudé, Jordi and Miyatake, Hironao and Montero-Dorta, Antonio D. and More, Surhud and Morganson, Eric and Morice-Atkinson, Xan and Morrison, Heather L. and Mosser, Benôit and Muna, Demitri and Myers, Adam D. and Nandra, Kirpal and Newman, Jeffrey A. and Neyrinck, Mark and Nguyen, Duy Cuong and Nichol, Robert C. and Nidever, David L. and Noterdaeme, Pasquier and Nuza, Sebastián E. and O'Connell, Julia E. and O'Connell, Robert W. and O'Connell, Ross and Ogando, Ricardo L. C. and Olmstead, Matthew D. and Oravetz, Audrey E. and Oravetz, Daniel J. and Osumi, Keisuke and Owen, Russell and Padgett, Deborah L. and Padmanabhan, Nikhil and Paegert, Martin and Palanque-Delabrouille, Nathalie and Pan, Kaike},
  month = jul,
  year = {2015},
  note = {ADS Bibcode: 2015ApJS..219...12A},
  pages = {12},
}

@article{bird_subcluster_1995,
  title = {Subcluster {Mergers} and {Galaxy} {Infall} in {A2151}},
  volume = {109},
  issn = {0004-6256},
  url = {https://scixplorer.org/abs/1995AJ....109..920B},
  doi = {10.1086/117330},
  urldate = {2026-12-02},
  journal = {The Astronomical Journal},
  publisher = {IOP},
  author = {Bird, Christina M. and Davis, David S. and Beers, Timothy C.},
  month = mar,
  year = {1995},
  note = {ADS Bibcode: 1995AJ....109..920B},
  pages = {920},
}

@article{blakeslee_lensing_2001,
  title = {Lensing in the {Hercules} {Supercluster}},
  volume = {121},
  issn = {0004-6256},
  url = {https://scixplorer.org/abs/2001AJ....121....1B},
  doi = {10.1086/318021},
  urldate = {2026-12-02},
  journal = {The Astronomical Journal},
  publisher = {IOP},
  author = {Blakeslee, John P. and Metzger, Mark R. and Kuntschner, Harald and Côté, Patrick},
  month = jan,
  year = {2001},
  note = {ADS Bibcode: 2001AJ....121....1B},
  pages = {1--9},
}

@article{ivezic_lsst_2019,
	title = {{LSST}: {From} {Science} {Drivers} to {Reference} {Design} and {Anticipated} {Data} {Products}},
	volume = {873},
	issn = {0004-637X},
	shorttitle = {{LSST}},
	url = {https://ui.adsabs.harvard.edu/abs/2019ApJ...873..111I},
	doi = {10.3847/1538-4357/ab042c},
	urldate = {2024-10-08},
	journal = {The Astrophysical Journal},
	author = {Ivezi\'{c}, {\v{Z}}eljko and Kahn, Steven M. and Tyson, J. Anthony and Abel, Bob and Acosta, Emily and Allsman, Robyn and Alonso, David and AlSayyad, Yusra and Anderson, Scott F. and Andrew, John and Angel, James Roger P. and Angeli, George Z. and Ansari, Reza and Antilogus, Pierre and Araujo, Constanza and Armstrong, Robert and Arndt, Kirk T. and Astier, Pierre and Aubourg, Éric and Auza, Nicole and Axelrod, Tim S. and Bard, Deborah J. and Barr, Jeff D. and Barrau, Aurelian and Bartlett, James G. and Bauer, Amanda E. and Bauman, Brian J. and Baumont, Sylvain and Bechtol, Ellen and Bechtol, Keith and Becker, Andrew C. and Becla, Jacek and Beldica, Cristina and Bellavia, Steve and Bianco, Federica B. and Biswas, Rahul and Blanc, Guillaume and Blazek, Jonathan and Blandford, Roger D. and Bloom, Josh S. and Bogart, Joanne and Bond, Tim W. and Booth, Michael T. and Borgland, Anders W. and Borne, Kirk and Bosch, James F. and Boutigny, Dominique and Brackett, Craig A. and Bradshaw, Andrew and Brandt, William Nielsen and Brown, Michael E. and Bullock, James S. and Burchat, Patricia and Burke, David L. and Cagnoli, Gianpietro and Calabrese, Daniel and Callahan, Shawn and Callen, Alice L. and Carlin, Jeffrey L. and Carlson, Erin L. and Chandrasekharan, Srinivasan and Charles-Emerson, Glenaver and Chesley, Steve and Cheu, Elliott C. and Chiang, Hsin-Fang and Chiang, James and Chirino, Carol and Chow, Derek and Ciardi, David R. and Claver, Charles F. and Cohen-Tanugi, Johann and Cockrum, Joseph J. and Coles, Rebecca and Connolly, Andrew J. and Cook, Kem H. and Cooray, Asantha and Covey, Kevin R. and Cribbs, Chris and Cui, Wei and Cutri, Roc and Daly, Philip N. and Daniel, Scott F. and Daruich, Felipe and Daubard, Guillaume and Daues, Greg and Dawson, William and Delgado, Francisco and Dellapenna, Alfred and de Peyster, Robert and de Val-Borro, Miguel and Digel, Seth W. and Doherty, Peter and Dubois, Richard and Dubois-Felsmann, Gregory P. and Durech, Josef and Economou, Frossie and Eifler, Tim and Eracleous, Michael and Emmons, Benjamin L. and Fausti Neto, Angelo and Ferguson, Henry and Figueroa, Enrique and Fisher-Levine, Merlin and Focke, Warren and Foss, Michael D. and Frank, James and Freemon, Michael D. and Gangler, Emmanuel and Gawiser, Eric and Geary, John C. and Gee, Perry and Geha, Marla and Gessner, Charles J. B. and Gibson, Robert R. and Gilmore, D. Kirk and Glanzman, Thomas and Glick, William and Goldina, Tatiana and Goldstein, Daniel A. and Goodenow, Iain and Graham, Melissa L. and Gressler, William J. and Gris, Philippe and Guy, Leanne P. and Guyonnet, Augustin and Haller, Gunther and Harris, Ron and Hascall, Patrick A. and Haupt, Justine and Hernandez, Fabio and Herrmann, Sven and Hileman, Edward and Hoblitt, Joshua and Hodgson, John A. and Hogan, Craig and Howard, James D. and Huang, Dajun and Huffer, Michael E. and Ingraham, Patrick and Innes, Walter R. and Jacoby, Suzanne H. and Jain, Bhuvnesh and Jammes, Fabrice and Jee, M. James and Jenness, Tim and Jernigan, Garrett and Jevremović, Darko and Johns, Kenneth and Johnson, Anthony S. and Johnson, Margaret W. G. and Jones, R. Lynne and Juramy-Gilles, Claire and Jurić, Mario and Kalirai, Jason S. and Kallivayalil, Nitya J. and Kalmbach, Bryce and Kantor, Jeffrey P. and Karst, Pierre and Kasliwal, Mansi M. and Kelly, Heather and Kessler, Richard and Kinnison, Veronica and Kirkby, David and Knox, Lloyd and Kotov, Ivan V. and Krabbendam, Victor L. and Krughoff, K. Simon and Kubánek, Petr and Kuczewski, John and Kulkarni, Shri and Ku, John and Kurita, Nadine R. and Lage, Craig S. and Lambert, Ron and Lange, Travis and Langton, J. Brian and Le Guillou, Laurent and Levine, Deborah and Liang, Ming and Lim, Kian-Tat and Lintott, Chris J. and Long, Kevin E. and Lopez, Margaux and Lotz, Paul J. and Lupton, Robert H. and Lust, Nate B. and MacArthur, Lauren A. and Mahabal, Ashish and Mandelbaum, Rachel and Markiewicz, Thomas W. and Marsh, Darren S. and Marshall, Philip J. and Marshall, Stuart and May, Morgan and McKercher, Robert and McQueen, Michelle and Meyers, Joshua and Migliore, Myriam and Miller, Michelle and Mills, David J. and Miraval, Connor and Moeyens, Joachim and Moolekamp, Fred E. and Monet, David G. and Moniez, Marc and Monkewitz, Serge and Montgomery, Christopher and Morrison, Christopher B. and Mueller, Fritz and Muller, Gary P. and Muñoz Arancibia, Freddy and Neill, Douglas R. and Newbry, Scott P. and Nief, Jean-Yves and Nomerotski, Andrei and Nordby, Martin and O'Connor, Paul and Oliver, John and Olivier, Scot S. and Olsen, Knut and O'Mullane, William and Ortiz, Sandra and Osier, Shawn and Owen, Russell E. and Pain, Reynald and Palecek, Paul E. and Parejko, John K. and Parsons, James B. and Pease, Nathan M. and Peterson, J. Matt and Peterson, John R. and Petravick, Donald L. and Libby Petrick, M. E. and Petry, Cathy E. and Pierfederici, Francesco and Pietrowicz, Stephen and Pike, Rob and Pinto, Philip A. and Plante, Raymond and Plate, Stephen and Plutchak, Joel P. and Price, Paul A. and Prouza, Michael and Radeka, Veljko and Rajagopal, Jayadev and Rasmussen, Andrew P. and Regnault, Nicolas and Reil, Kevin A. and Reiss, David J. and Reuter, Michael A. and Ridgway, Stephen T. and Riot, Vincent J. and Ritz, Steve and Robinson, Sean and Roby, William and Roodman, Aaron and Rosing, Wayne and Roucelle, Cecille and Rumore, Matthew R. and Russo, Stefano and Saha, Abhijit and Sassolas, Benoit and Schalk, Terry L. and Schellart, Pim and Schindler, Rafe H. and Schmidt, Samuel and Schneider, Donald P. and Schneider, Michael D. and Schoening, William and Schumacher, German and Schwamb, Megan E. and Sebag, Jacques and Selvy, Brian and Sembroski, Glenn H. and Seppala, Lynn G. and Serio, Andrew and Serrano, Eduardo and Shaw, Richard A. and Shipsey, Ian and Sick, Jonathan and Silvestri, Nicole and Slater, Colin T. and Smith, J. Allyn and Smith, R. Chris and Sobhani, Shahram and Soldahl, Christine and Storrie-Lombardi, Lisa and Stover, Edward and Strauss, Michael A. and Street, Rachel A. and Stubbs, Christopher W. and Sullivan, Ian S. and Sweeney, Donald and Swinbank, John D. and Szalay, Alexander and Takacs, Peter and Tether, Stephen A. and Thaler, Jon J. and Thayer, John Gregg and Thomas, Sandrine and Thornton, Adam J. and Thukral, Vaikunth and Tice, Jeffrey and Trilling, David E. and Turri, Max and Van Berg, Richard and Vanden Berk, Daniel and Vetter, Kurt and Virieux, Francoise and Vucina, Tomislav and Wahl, William and Walkowicz, Lucianne and Walsh, Brian and Walter, Christopher W. and Wang, Daniel L. and Wang, Shin-Yawn and Warner, Michael and Wiecha, Oliver and Willman, Beth and Winters, Scott E. and Wittman, David and Wolff, Sidney C. and Wood-Vasey, W. Michael and Wu, Xiuqin and Xin, Bo and Yoachim, Peter and Zhan, Hu},
	month = mar,
	year = {2019},
	note = {Publisher: IOP
ADS Bibcode: 2019ApJ...873..111I},
	pages = {111},
}

@article{foreman-mackey_emcee_2013,
  title = {emcee: {The} {MCMC} {Hammer}},
  volume = {125},
  issn = {0004-6280},
  shorttitle = {emcee},
  url = {https://scixplorer.org/abs/2013PASP..125..306F},
  doi = {10.1086/670067},
  urldate = {2026-12-02},
  journal = {Publications of the Astronomical Society of the Pacific},
  publisher = {IOP},
  author = {Foreman-Mackey, Daniel and Hogg, David W. and Lang, Dustin and Goodman, Jonathan},
  month = mar,
  year = {2013},
  note = {ADS Bibcode: 2013PASP..125..306F},
  pages = {306},
}

@article{wright_gravitational_2000,
  title = {Gravitational {Lensing} by {NFW} {Halos}},
  volume = {534},
  issn = {0004-637X},
  url = {https://scixplorer.org/abs/2000ApJ...534...34W},
  doi = {10.1086/308744},
  urldate = {2026-12-02},
  journal = {The Astrophysical Journal},
  publisher = {IOP},
  author = {Wright, Candace Oaxaca and Brainerd, Tereasa G.},
  month = may,
  year = {2000},
  note = {ADS Bibcode: 2000ApJ...534...34W},
  pages = {34--40},
}

@article{navarro_universal_1997,
  title = {A {Universal} {Density} {Profile} from {Hierarchical} {Clustering}},
  volume = {490},
  issn = {0004-637X},
  url = {https://ui.adsabs.harvard.edu/abs/1997ApJ...490..493N},
  doi = {10.1086/304888},
  urldate = {2026-03-25},
  journal = {The Astrophysical Journal},
  publisher = {IOP},
  author = {Navarro, Julio F. and Frenk, Carlos S. and White, Simon D. M.},
  month = dec,
  year = {1997},
  note = {ADS Bibcode: 1997ApJ...490..493N},
  pages = {493--508},
}

@article{munoz_unveiling_2015,
  title = {Unveiling a {Rich} {System} of {Faint} {Dwarf} {Galaxies} in the {Next} {Generation} {Fornax} {Survey}},
  volume = {813},
  issn = {0004-637X},
  url = {https://ui.adsabs.harvard.edu/abs/2015ApJ...813L..15M},
  doi = {10.1088/2041-8205/813/1/L15},
  urldate = {2025-07-22},
  journal = {The Astrophysical Journal},
  publisher = {IOP},
  author = {Muñoz, Roberto P. and Eigenthaler, Paul and Puzia, Thomas H. and Taylor, Matthew A. and Ordenes-Briceño, Yasna and Alamo-Martínez, Karla and Ribbeck, Karen X. and Ángel, Simón and Capaccioli, Massimo and Côté, Patrick and Ferrarese, Laura and Galaz, Gaspar and Hempel, Maren and Hilker, Michael and Jordán, Andrés and Lançon, Ariane and Mieske, Steffen and Paolillo, Maurizio and Richtler, Tom and Sánchez-Janssen, Ruben and Zhang, Hongxin},
  month = nov,
  year = {2015},
  note = {ADS Bibcode: 2015ApJ...813L..15M},
  pages = {L15},
}

@article{eigenthaler_next_2018,
  title = {The {Next} {Generation} {Fornax} {Survey} ({NGFS}). {II}. {The} {Central} {Dwarf} {Galaxy} {Population}},
  volume = {855},
  issn = {0004-637X},
  url = {https://ui.adsabs.harvard.edu/abs/2018ApJ...855..142E},
  doi = {10.3847/1538-4357/aaab60},
  urldate = {2025-07-22},
  journal = {The Astrophysical Journal},
  publisher = {IOP},
  author = {Eigenthaler, Paul and Puzia, Thomas H. and Taylor, Matthew A. and Ordenes-Briceño, Yasna and Muñoz, Roberto P. and Ribbeck, Karen X. and Alamo-Martínez, Karla A. and Zhang, Hongxin and Ángel, Simón and Capaccioli, Massimo and Côté, Patrick and Ferrarese, Laura and Galaz, Gaspar and Grebel, Eva K. and Hempel, Maren and Hilker, Michael and Lançon, Ariane and Mieske, Steffen and Miller, Bryan and Paolillo, Maurizio and Powalka, Mathieu and Richtler, Tom and Roediger, Joel and Rong, Yu and Sánchez-Janssen, Ruben and Spengler, Chelsea},
  month = mar,
  year = {2018},
  note = {ADS Bibcode: 2018ApJ...855..142E},
  pages = {142},
}

@article{shibuya_morphologies_2016,
  title = {Morphologies of {\textasciitilde}190,000 {Galaxies} at z = 0-10 {Revealed} with {HST} {Legacy} {Data}. {II}. {Evolution} of {Clumpy} {Galaxies}},
  volume = {821},
  issn = {0004-637X},
  url = {https://scixplorer.org/abs/2016ApJ...821...72S},
  doi = {10.3847/0004-637X/821/2/72},
  urldate = {2026-12-02},
  journal = {The Astrophysical Journal},
  publisher = {IOP},
  author = {Shibuya, Takatoshi and Ouchi, Masami and Kubo, Mariko and Harikane, Yuichi},
  month = apr,
  year = {2016},
  note = {ADS Bibcode: 2016ApJ...821...72S},
  pages = {72},
}

@article{agulli_deep_2017,
  title = {Deep spectroscopy of nearby galaxy clusters - {II}. {The} {Hercules} cluster},
  volume = {467},
  issn = {0035-8711},
  url = {https://scixplorer.org/abs/2017MNRAS.467.4410A},
  doi = {10.1093/mnras/stx371},
  urldate = {2026-12-02},
  journal = {Monthly Notices of the Royal Astronomical Society},
  publisher = {OUP},
  author = {Agulli, I. and Aguerri, J. A. L. and Diaferio, A. and Dominguez Palmero, L. and Sánchez-Janssen, R.},
  month = jun,
  year = {2017},
  note = {ADS Bibcode: 2017MNRAS.467.4410A},
  pages = {4410--4423},
}

@ARTICLE{sanchez-janssen_luminosity_2004,
       author = {{S{\'a}nchez-Janssen}, R. and {Iglesias-P{\'a}ramo}, J. and {Mu{\~n}oz-Tu{\~n}{\'o}n}, C. and {Aguerri}, J.~A.~L. and {V{\'\i}lchez}, J.~M.},
        title = "{The V-band luminosity function of galaxies in A2151}",
      journal = {\aap},
         year = 2005,
        month = may,
       volume = {434},
       number = {2},
        pages = {521-530},
          doi = {10.1051/0004-6361:20041803},
archivePrefix = {arXiv},
       eprint = {astro-ph/0501406},
 primaryClass = {astro-ph},
       adsurl = {https://scixplorer.org/abs/2005A&A...434..521S}
}

@article{popesso_rass-sdss_2006,
  title = {{RASS}-{SDSS} {Galaxy} cluster survey. {IV}. {A} ubiquitous dwarf galaxy population in clusters},
  volume = {445},
  issn = {0004-6361},
  url = {https://ui.adsabs.harvard.edu/abs/2006A&A...445...29P},
  doi = {10.1051/0004-6361:20052954},
  urldate = {2026-10-31},
  journal = {Astronomy and Astrophysics},
  publisher = {EDP},
  author = {Popesso, P. and Biviano, A. and Böhringer, H. and Romaniello, M.},
  month = jan,
  year = {2006},
  note = {ADS Bibcode: 2006A\&A...445...29P},
  pages = {29--42},
}

@article{gao_galaxy_2026,
  title = {Galaxy populations in groups and clusters─{II}. {Conditional} luminosity functions at redshifts from z {\textasciitilde} 1 to z {\textasciitilde} 0},
  volume = {550},
  issn = {0035-8711},
  url = {https://ui.adsabs.harvard.edu/abs/2026MNRAS.550g1365G},
  doi = {10.1093/mnras/stag1365},
  urldate = {2026-10-31},
  journal = {Monthly Notices of the Royal Astronomical Society},
  publisher = {OUP},
  author = {Gao, Ce and Li, Cheng and Mo, Houjun and Meng, Jiacheng and Ma, Qinglin and Yang, Xiaohu and Gu, Yizhou and Li, Qingyang},
  month = aug,
  year = {2026},
  note = {ADS Bibcode: 2026MNRAS.550g1365G},
  pages = {stag1365},
}

@article{meng_galaxy_2023,
  title = {Galaxy {Populations} in {Groups} and {Clusters}: {Evidence} for a {Characteristic} {Stellar} {Mass} {Scale} at {M}∗ ∼ 109.5 {M}⊙},
  volume = {944},
  issn = {0004-637X},
  shorttitle = {Galaxy {Populations} in {Groups} and {Clusters}},
  url = {https://doi.org/10.3847/1538-4357/acae86},
  doi = {10.3847/1538-4357/acae86},
  language = {en},
  number = {1},
  urldate = {2026-10-31},
  journal = {The Astrophysical Journal},
  publisher = {The American Astronomical Society},
  author = {Meng, Jiacheng and Li, Cheng and Mo, H. J. and Chen, Yangyao and Jiang, Zhen and Xie, Lizhi},
  month = feb,
  year = {2023},
  pages = {75},
}

@article{huang_high-resolution_1996,
  title = {A {High}-{Resolution} {ROSAT} {X}-{Ray} {Study} of the {Hercules} {Cluster}},
  volume = {461},
  issn = {0004-637X},
  url = {https://ui.adsabs.harvard.edu/abs/1996ApJ...461..622H},
  doi = {10.1086/177090},
  urldate = {2024-07-25},
  journal = {The Astrophysical Journal},
  publisher = {IOP},
  author = {Huang, Zhenping and Sarazin, Craig L.},
  month = apr,
  year = {1996},
  note = {ADS Bibcode: 1996ApJ...461..622H},
  pages = {622},
}

@misc{ting_statistical_2025,
  title = {Statistical {Machine} {Learning} for {Astronomy} -- {A} {Textbook}},
  url = {https://scixplorer.org/abs/2025arXiv250612230T},
  doi = {10.48550/arXiv.2506.12230},
  urldate = {2026-12-02},
  publisher = {arXiv},
  author = {Ting, Yuan-Sen},
  month = jun,
  year = {2025},
  note = {ADS Bibcode: 2025arXiv250612230T},
}

@article{einasto_galaxy_2025,
  title = {Galaxy {Superclusters} and {Their} {Complexes} in the {Cosmic} {Web}},
  volume = {11},
  url = {https://scixplorer.org/abs/2025Univ...11..167E},
  doi = {10.3390/universe11060167},
  urldate = {2026-12-03},
  journal = {Universe},
  publisher = {MDPI},
  author = {Einasto, Maret},
  month = may,
  year = {2025},
  note = {ADS Bibcode: 2025Univ...11..167E},
  pages = {167},
}

@article{aihara_second_2019,
  title = {Second data release of the {Hyper} {Suprime}-{Cam} {Subaru} {Strategic} {Program}},
  volume = {71},
  issn = {0004-6264},
  url = {https://scixplorer.org/abs/2019PASJ...71..114A},
  doi = {10.1093/pasj/psz103},
  urldate = {2026-12-03},
  journal = {Publications of the Astronomical Society of Japan},
  publisher = {OUP},
  author = {Aihara, Hiroaki and AlSayyad, Yusra and Ando, Makoto and Armstrong, Robert and Bosch, James and Egami, Eiichi and Furusawa, Hisanori and Furusawa, Junko and Goulding, Andy and Harikane, Yuichi and Hikage, Chiaki and Ho, Paul T. P. and Hsieh, Bau-Ching and Huang, Song and Ikeda, Hiroyuki and Imanishi, Masatoshi and Ito, Kei and Iwata, Ikuru and Jaelani, Anton T. and Kakuma, Ryota and Kawana, Kojiro and Kikuta, Satoshi and Kobayashi, Umi and Koike, Michitaro and Komiyama, Yutaka and Li, Xiangchong and Liang, Yongming and Lin, Yen-Ting and Luo, Wentao and Lupton, Robert and Lust, Nate B. and MacArthur, Lauren A. and Matsuoka, Yoshiki and Mineo, Sogo and Miyatake, Hironao and Miyazaki, Satoshi and More, Surhud and Murata, Ryoma and Namiki, Shigeru V. and Nishizawa, Atsushi J. and Oguri, Masamune and Okabe, Nobuhiro and Okamoto, Sakurako and Okura, Yuki and Ono, Yoshiaki and Onodera, Masato and Onoue, Masafusa and Osato, Ken and Ouchi, Masami and Shibuya, Takatoshi and Strauss, Michael A. and Sugiyama, Naoshi and Suto, Yasushi and Takada, Masahiro and Takagi, Yuhei and Takata, Tadafumi and Takita, Satoshi and Tanaka, Masayuki and Terai, Tsuyoshi and Toba, Yoshiki and Uchiyama, Hisakazu and Utsumi, Yousuke and Wang, Shiang-Yu and Wang, Wenting and Yamada, Yoshihiko},
  month = dec,
  year = {2019},
  note = {ADS Bibcode: 2019PASJ...71..114A},
  pages = {114},
}

@article{bosch_hyper_2018,
	title = {The {Hyper} {Suprime}-{Cam} {Software} {Pipeline}},
	volume = {70},
	issn = {0004-6264, 2053-051X},
	url = {http://arxiv.org/abs/1705.06766},
	doi = {10.1093/pasj/psx080},
	number = {SP1},
	urldate = {2024-05-07},
	journal = {Publications of the Astronomical Society of Japan},
	author = {Bosch, James and Armstrong, Robert and Bickerton, Steven and Furusawa, Hisanori and Ikeda, Hiroyuki and Koike, Michitaro and Lupton, Robert and Mineo, Sogo and Price, Paul and Takata, Tadafumi and Tanaka, Masayuki and Yasuda, Naoki and AlSayyad, Yusra and Becker, Andrew C. and Coulton, William and Coupon, Jean and Garmilla, Jose and Huang, Song and Krughoff, K. Simon and Lang, Dustin and Leauthaud, Alexie and Lim, Kian-Tat and Lust, Nate B. and MacArthur, Lauren A. and Mandelbaum, Rachel and Miyatake, Hironao and Miyazaki, Satoshi and Murata, Ryoma and More, Surhud and Okura, Yuki and Owen, Russell and Swinbank, John D. and Strauss, Michael A. and Yamada, Yoshihiko and Yamanoi, Hitomi},
	month = jan,
	year = {2018},
	note = {arXiv:1705.06766 [astro-ph]},
	pages = {S5},
}

@INPROCEEDINGS{bosch_overview_2019,
       author = {{Bosch}, James and {AlSayyad}, Yusra and {Armstrong}, Robert and {Bellm}, Eric and {Chiang}, Hsin-Fang and {Eggl}, Siegfried and {Findeisen}, Krzysztof and {Fisher-Levine}, Merlin and {Guy}, Leanne P. and {Guyonnet}, Augustin and {Ivezi{\'c}}, {\v{Z}}eljko and {Jenness}, Tim and {Kov{\'a}cs}, G{\'a}bor and {Krughoff}, K. Simon and {Lupton}, Robert H. and {Lust}, Nate B. and {MacArthur}, Lauren A. and {Meyers}, Joshua and {Moolekamp}, Fred and {Morrison}, Christopher B. and {Morton}, Timothy D. and {O'Mullane}, William and {Parejko}, John K. and {Plazas}, Andr{\'e}s A. and {Price}, Paul A. and {Rawls}, Meredith L. and {Reed}, Sophie L. and {Schellart}, Pim and {Slater}, Colin T. and {Sullivan}, Ian and {Swinbank}, John D. and {Taranu}, Dan and {Waters}, Christopher Z. and {Wood-Vasey}, W.~M.},
        title = "{An Overview of the LSST Image Processing Pipelines}",
    booktitle = {Astronomical Data Analysis Software and Systems XXVII},
         year = 2019,
       editor = {{Teuben}, Peter J. and {Pound}, Marc W. and {Thomas}, Brian A. and {Warner}, Elizabeth M.},
       series = {Astronomical Society of the Pacific Conference Series},
       volume = {523},
        month = oct,
        pages = {521},
          doi = {10.48550/arXiv.1812.03248},
archivePrefix = {arXiv},
       eprint = {1812.03248},
 primaryClass = {astro-ph.IM},
       adsurl = {https://ui.adsabs.harvard.edu/abs/2019ASPC..523..521B}
}

@article{collaboration_astropy_2022,
	title = {The {Astropy} {Project}: {Sustaining} and {Growing} a {Community}-oriented {Open}-source {Project} and the {Latest} {Major} {Release} (v5.0) of the {Core} {Package}},
	volume = {935},
	issn = {0004-637X, 1538-4357},
	shorttitle = {The {Astropy} {Project}},
	url = {http://arxiv.org/abs/2206.14220},
	doi = {10.3847/1538-4357/ac7c74},
	number = {2},
	urldate = {2025-03-05},
	journal = {The Astrophysical Journal},
	author = {Price-Whelan, Adrian M. and Lim, Pey Lian and Earl, Nicholas and Starkman, Nathaniel and Bradley, Larry and Shupe, David L. and Patil, Aarya A. and Corrales, Lia and Brasseur, C. E. and Nöthe, Maximilian and Donath, Axel and Tollerud, Erik and Morris, Brett M. and Ginsburg, Adam and Vaher, Eero and Weaver, Benjamin A. and Tocknell, James and Jamieson, William and Kerkwijk, Marten H. van and Robitaille, Thomas P. and Merry, Bruce and Bachetti, Matteo and Günther, H. Moritz and Aldcroft, Thomas L. and Alvarado-Montes, Jaime A. and Archibald, Anne M. and Bódi, Attila and Bapat, Shreyas and Barentsen, Geert and Bazán, Juanjo and Biswas, Manish and Boquien, Médéric and Burke, D. J. and Cara, Daria and Cara, Mihai and Conroy, Kyle E. and Conseil, Simon and Craig, Matthew W. and Cross, Robert M. and Cruz, Kelle L. and D'Eugenio, Francesco and Dencheva, Nadia and Devillepoix, Hadrien A. R. and Dietrich, Jörg P. and Eigenbrot, Arthur Davis and Erben, Thomas and Ferreira, Leonardo and Foreman-Mackey, Daniel and Fox, Ryan and Freij, Nabil and Garg, Suyog and Geda, Robel and Glattly, Lauren and Gondhalekar, Yash and Gordon, Karl D. and Grant, David and Greenfield, Perry and Groener, Austen M. and Guest, Steve and Gurovich, Sebastian and Handberg, Rasmus and Hart, Akeem and Hatfield-Dodds, Zac and Homeier, Derek and Hosseinzadeh, Griffin and Jenness, Tim and Jones, Craig K. and Joseph, Prajwel and Kalmbach, J. Bryce and Karamehmetoglu, Emir and Kałuszyński, Mikołaj and Kelley, Michael S. P. and Kern, Nicholas and Kerzendorf, Wolfgang E. and Koch, Eric W. and Kulumani, Shankar and Lee, Antony and Ly, Chun and Ma, Zhiyuan and MacBride, Conor and Maljaars, Jakob M. and Muna, Demitri and Murphy, N. A. and Norman, Henrik and O'Steen, Richard and Oman, Kyle A. and Pacifici, Camilla and Pascual, Sergio and Pascual-Granado, J. and Patil, Rohit R. and Perren, Gabriel I. and Pickering, Timothy E. and Rastogi, Tanuj and Roulston, Benjamin R. and Ryan, Daniel F. and Rykoff, Eli S. and Sabater, Jose and Sakurikar, Parikshit and Salgado, Jesús and Sanghi, Aniket and Saunders, Nicholas and Savchenko, Volodymyr and Schwardt, Ludwig and Seifert-Eckert, Michael and Shih, Albert Y. and Jain, Anany Shrey and Shukla, Gyanendra and Sick, Jonathan and Simpson, Chris and Singanamalla, Sudheesh and Singer, Leo P. and Singhal, Jaladh and Sinha, Manodeep and Sipőcz, Brigitta M. and Spitler, Lee R. and Stansby, David and Streicher, Ole and Šumak, Jani and Swinbank, John D. and Taranu, Dan S. and Tewary, Nikita and Tremblay, Grant R. and Val-Borro, Miguel de and Kooten, Samuel J. Van and Vasović, Zlatan and Verma, Shresth and Cardoso, José Vinícius de Miranda and Williams, Peter K. G. and Wilson, Tom J. and Winkel, Benjamin and Wood-Vasey, W. M. and Xue, Rui and Yoachim, Peter and ZHANG, Chen and Zonca, Andrea},
	month = aug,
	year = {2022},
	note = {arXiv:2206.14220 [astro-ph]},
	pages = {167},
}

@article{harris_array_2020,
	title = {Array programming with {NumPy}},
	volume = {585},
	copyright = {2020 The Author(s)},
	issn = {1476-4687},
	url = {https://www.nature.com/articles/s41586-020-2649-2},
	doi = {10.1038/s41586-020-2649-2},
	language = {en},
	number = {7825},
	urldate = {2025-04-16},
	journal = {Nature},
	author = {Harris, Charles R. and Millman, K. Jarrod and van der Walt, Stéfan J. and Gommers, Ralf and Virtanen, Pauli and Cournapeau, David and Wieser, Eric and Taylor, Julian and Berg, Sebastian and Smith, Nathaniel J. and Kern, Robert and Picus, Matti and Hoyer, Stephan and van Kerkwijk, Marten H. and Brett, Matthew and Haldane, Allan and del Río, Jaime Fernández and Wiebe, Mark and Peterson, Pearu and Gérard-Marchant, Pierre and Sheppard, Kevin and Reddy, Tyler and Weckesser, Warren and Abbasi, Hameer and Gohlke, Christoph and Oliphant, Travis E.},
	month = sep,
	year = {2020},
	note = {Publisher: Nature Publishing Group},
	pages = {357--362},
}

@article{virtanen_scipy_2020,
	title = {{SciPy} 1.0: fundamental algorithms for scientific computing in {Python}},
	volume = {17},
	copyright = {2020 The Author(s)},
	issn = {1548-7105},
	shorttitle = {{SciPy} 1.0},
	url = {https://www.nature.com/articles/s41592-019-0686-2},
	doi = {10.1038/s41592-019-0686-2},
	language = {en},
	number = {3},
	urldate = {2025-04-16},
	journal = {Nature Methods},
	author = {Virtanen, Pauli and Gommers, Ralf and Oliphant, Travis E. and Haberland, Matt and Reddy, Tyler and Cournapeau, David and Burovski, Evgeni and Peterson, Pearu and Weckesser, Warren and Bright, Jonathan and van der Walt, Stéfan J. and Brett, Matthew and Wilson, Joshua and Millman, K. Jarrod and Mayorov, Nikolay and Nelson, Andrew R. J. and Jones, Eric and Kern, Robert and Larson, Eric and Carey, C. J. and Polat, İlhan and Feng, Yu and Moore, Eric W. and VanderPlas, Jake and Laxalde, Denis and Perktold, Josef and Cimrman, Robert and Henriksen, Ian and Quintero, E. A. and Harris, Charles R. and Archibald, Anne M. and Ribeiro, Antônio H. and Pedregosa, Fabian and van Mulbregt, Paul},
	month = mar,
	year = {2020},
	note = {Publisher: Nature Publishing Group},
	pages = {261--272},
}

@article{hunter_matplotlib_2007,
	title = {Matplotlib: {A} {2D} {Graphics} {Environment}},
	volume = {9},
	issn = {1558-366X},
	shorttitle = {Matplotlib},
	url = {https://ieeexplore.ieee.org/document/4160265},
	doi = {10.1109/MCSE.2007.55},
	number = {3},
	urldate = {2025-04-16},
	journal = {Computing in Science \& Engineering},
	author = {Hunter, John D.},
	month = may,
	year = {2007},
	pages = {90--95},
}

@article{schechter_analytic_1976,
  title = {An analytic expression for the luminosity function for galaxies.},
  volume = {203},
  issn = {0004-637X},
  url = {https://scixplorer.org/abs/1976ApJ...203..297S},
  doi = {10.1086/154079},
  urldate = {2026-12-04},
  journal = {The Astrophysical Journal},
  publisher = {IOP},
  author = {Schechter, P.},
  month = jan,
  year = {1976},
  note = {ADS Bibcode: 1976ApJ...203..297S},
  pages = {297--306},
}
\bibliographystyle{aasjournalv7}



\end{document}